\documentclass[twocolumn]{aastex702}

\usepackage{amsmath,amssymb}
\usepackage{booktabs}
\usepackage{array}
\usepackage{orcidlink}

\makeatletter
\let\mucur@oldparagraph\paragraph
\renewcommand{\paragraph}{\@ifstar{\mucur@parstar}{\mucur@parnostar}}
\newcommand{\mucur@parstar}[1]{\mucur@oldparagraph*{#1\enspace}}
\newcommand{\mucur@parnostar}[1]{\mucur@oldparagraph{#1\enspace}}
\makeatother

\newcommand{\dd}{\mathrm{d}}
\newcommand{\sg}{\sqrt{\gamma}}
\newcommand{\smg}{\sqrt{-g}}
\newcommand{\rp}{r_{+}}
\newcommand{\OmH}{\Omega_{\rm H}}
\newcommand{\OmF}{\Omega_{F}}
\newcommand{\PBZ}{P_{\rm BZ}}
\newcommand{\PEM}{P_{\rm EM}}
\newcommand{\Mdot}{\dot{M}}
\newcommand{\Edot}{\dot{E}}
\newcommand{\Ldot}{\dot{L}}
\newcommand{\PhiH}{\Phi_{\rm H}}
\newcommand{\vt}{\tilde{v}}

\submitjournal{ApJS}
\shorttitle{MUCUR: Meridional-plane Tests and Jets}
\shortauthors{D\"onmez et al.}

\begin{document}

\title{MUCUR GRMHD: Testing the Meridional-Plane Code, and Relativistic Jets from Equatorially Fed Kerr Black Holes}

\author{Orhan D\"onmez\orcidlink{0000-0001-9017-2452}}
\affiliation{College of Engineering and Technology, American University of the Middle East, Egaila 54200, Kuwait}
\email[show]{orhan.donmez@aum.edu.kw}

\author{Ghulam Mustafa}
\affiliation{Department of Physics, Zhejiang Normal University, Jinhua, Zhejiang 321004, China}
\email[show]{gmustafa3828@gmail.com}

\author{Chengxun Yuan}
\affiliation{School of Physics, Harbin Institute of Technology, Harbin 150001, People's Republic of China}
\email[show]{\newline yuancx@hit.edu.cn}

\begin{abstract}
We present the verification and first science application of the meridional-plane code of MUCUR, a family of general-relativistic magnetohydrodynamics (GRMHD) codes. The code evolves the Valencia equations in horizon-penetrating Kerr--Schild coordinates with HLLE fluxes and constrained transport. Tests in the meridional plane reproduce the Blandford--Znajek (BZ) power of split monopoles for $a=0.5$--0.99 to within 2\%--6\%, second-order convergence of Michel accretion through the horizon, mass and energy conservation in Bondi inflow onto a Kerr hole, the absence of the Meissner effect in conducting Wald magnetospheres, and the spin dependence of published magnetized-torus models. We then study a Kerr black hole fed by magnetized gas through an equatorial window, with both poles open, in twelve runs that vary the spin, field strength, feeding geometry and angular momentum of the supply. The inflow drags the vertical field onto the hole, and every spinning hole launches jets with 0.64--0.92 of the BZ power of the instantaneous horizon flux and efficiencies of 0.54, 1.33 and 2.05 for $a=0.5$, 0.9 and 0.99; a non-rotating hole collects the same flux but launches no jet. Without three-dimensional interchange modes, the flux grows beyond the saturation value of magnetically arrested disks until a magnetic eruption expels the gas, at a critical horizon flux that falls with spin and is independent, to within 12\%, of the supply field strength. A wider supply raises the efficiency, and a supply whose angular momentum approaches that of the innermost stable orbit collects in a ring, supported partly by its rotation and mainly by gas pressure, and accretes in bursts.
\end{abstract}


\section{Introduction}\label{sec:intro}
Relativistic jets from accreting black holes are thought to be powered by the rotational energy of the hole, extracted by magnetic fields that thread the event horizon \citep{Blandford:1977ds}. GRMHD simulations have turned this picture into quantitative predictions. When the inflow brings enough coherent magnetic flux, the hole becomes magnetically arrested \citep{Narayan:2003by} and launches jets whose power can exceed the accreted rest-mass energy \citep{Tchekhovskoy:2011zx, McKinney:2012vh}, and such models underpin the interpretation of horizon-scale images of M87* \citep{EventHorizonTelescope:2019dse,EventHorizonTelescope:2019pgp,EventHorizonTelescope:2021srq}; see \citet{Davis:2020wea} for a review.

Most of these simulations start from a rotationally supported torus that holds a finite reservoir of flux. Many black holes, however, are fed from large radii by gas with little angular momentum, in the spirit of \citet{Bondi:1952ni}: stellar winds, the hot gas of galactic nuclei, or the cores of collapsing stars. Such inflow can also build up horizon flux and launch jets \citep{Ressler:2021jjr,Lalakos:2022qhl,Kwan:2022cnw,Galishnikova:2024nsk,Cho:2025lzq}. How these jets depend on where the supply enters, how strongly it is magnetized and how much angular momentum it carries is far less explored than the torus problem. Here we study a supply that enters only through a window around the equator, with both poles open, so that the jets leave the domain without meeting the inflow (Section~\ref{sec:bg_bondi}).

The problem calls for a code that resolves the horizon and the ergosphere, follows strongly magnetized funnels next to dense inflow for thousands of $M$, and has been tested in the regime in which the jets live. Mature GRMHD codes exist \citep{Gammie:2003rj,Mosta:2013gwu,White:2015omx,Porth:2016rfi,Liska:2019uqw}, building on relativistic MHD schemes \citep{Komissarov:1999,Balsara:2001,DelZanna:2002rv}, and their agreement on a common torus problem has been established \citep{EventHorizonTelescope:2019pcy}. MUCUR is a family of GRMHD codes, with meridional, equatorial, three-dimensional and adaptive-mesh members, built on a common metric interface that also handles Boyer--Lindquist coordinates and non-Kerr space-times (Section~\ref{sec:bg_aims}). This paper presents the meridional-plane code. We test it in the plane in which we then use it, and apply it to the equatorially fed jet problem in twelve runs that vary the spin, the field strength, the feeding geometry and the angular momentum of the supply.

Section~\ref{sec:background} summarizes the physical and numerical background. Sections~\ref{sec:equations} and \ref{sec:numerics} give the equations and the numerical methods, Section~\ref{sec:tests} the verification, Section~\ref{sec:setup} the set-up of the jet models and Section~\ref{sec:results} their results. Section~\ref{sec:conclusions} summarizes our conclusions. Appendix~\ref{app:metric} lists the metric derivatives and Appendix~\ref{app:amr} tests the adaptive-mesh version of the code.

\section{Physical and numerical background}\label{sec:background}

\subsection{Black-hole spin energy and the Blandford--Znajek process}
\label{sec:bg_bz}

Relativistic jets are produced by accreting black holes over the full mass range, from X-ray binaries to the most luminous active galactic nuclei, as reviewed by \citet{Blandford:2018iot}. The leading explanation for the most powerful of them is the extraction of the rotational energy of the hole by large-scale magnetic fields that thread the event horizon \citep{Blandford:1977ds}. In the Blandford--Znajek (BZ) picture, field lines anchored in the horizon are forced to rotate by frame dragging. They develop a toroidal component and carry an outward Poynting flux that is ultimately supplied by the spin energy of the hole. For a split monopole and a slowly rotating hole, the field lines rotate at $\OmF\simeq\OmH/2$, where $\OmH=a/(2M\rp)$ is the angular frequency of the horizon. The power depends on the magnetic flux $\Phi$ threading one hemisphere of the horizon:
\begin{equation}
  \PBZ=\kappa\,\Phi^{2}\,\OmH^{2}\,f(\OmH),
  \label{eq:PBZ}
\end{equation}
with $\kappa=1/(6\pi)$ for the monopole geometry in the Heaviside--Lorentz units used in this paper. The high-spin correction $f(\OmH)=1+1.38(M\OmH)^2-9.2(M\OmH)^4$ was obtained by fitting force-free solutions \citep{Tchekhovskoy:2009ba}. Higher-order analytic solutions extend the perturbative result towards maximal spin \citep{Tanabe:2008wm,Pan:2015haa}. A covariant formulation of force-free magnetospheres is given by \citet{Gralla:2014yja}.

Whether the BZ process actually operates was long debated. The most important questions were causality and the role of the horizon as a ``unipolar inductor''. Time-dependent simulations settled much of this debate. Force-free \citep{Komissarov:2001,McKinney:2006sc} and full GRMHD \citep{Komissarov:2004qu,McKinney:2004ka} simulations of monopole magnetospheres relax to a steady state very close to the BZ solution. \citet{Komissarov:2004ms} showed that the energy is extracted in the ergosphere and that the so-called horizon boundary condition is a regularity condition at the fast critical surface. \citet{Komissarov:2007rc} showed that the expulsion of magnetic flux from rapidly rotating holes (the black-hole ``Meissner effect'') does not occur in conducting, plasma-filled magnetospheres. \citet{Komissarov:2005wj} identified the BZ and MHD Penrose processes in simulations of a hole immersed in a uniform field \citep{Wald:1974np}. Jets powered in this way match the membrane-paradigm expectations \citep{Penna:2013rga}.

\subsection{Magnetic flux on the horizon: from tori to magnetically arrested flows}
\label{sec:bg_mad}

Equation~(\ref{eq:PBZ}) shows that the jet power is controlled by the magnetic flux the accretion flow can bring to, and keep on, the horizon. Accretion flows that carry a coherent poloidal field accumulate flux near the hole until magnetic pressure holds back the inflow. This produces a magnetically arrested disk (MAD) \citep{Narayan:2003by,Igumenshchev:2003rt,Igumenshchev:2007bh}. In the MAD state the dimensionless flux $\phi_{\rm BH}=\PhiH/\sqrt{\Mdot}$ saturates. The jet efficiency $\eta=P_{\rm jet}/\Mdot c^2$ can then exceed unity for rapidly spinning holes, so that the hole loses net energy \citep{Tchekhovskoy:2011zx,McKinney:2012vh}. Prograde holes produce more powerful jets than retrograde holes of the same $|a|$ \citep{Tchekhovskoy:2012bg}, and the jet power and geometry have been mapped across spin \citep{Narayan:2021qfw}. The MAD state is variable. Episodic flux eruptions expel flux from the horizon and transport angular momentum \citep{Chatterjee:2022mxg}, and reconnection in the equatorial current sheet forms plasmoids and hot spots \citep{Ripperda:2020bpz,Ripperda:2021zpn}. Event-horizon-scale polarimetric imaging of M87* favors models with dynamically important, ordered fields \citep{EventHorizonTelescope:2021srq}. GRMHD simulations of jet formation are reviewed by \citet{Mizuno:2022vqa}.

Almost all of these studies start from a rotationally supported torus. The total flux available is then fixed by the initial field loop, and the outer boundary plays no role in feeding the hole. By contrast, the problem studied in this paper is one where the gas, and the magnetic flux it carries, is supplied continuously from large radii.

\subsection{Jets from low-angular-momentum and externally fed inflow}
\label{sec:bg_bondi}

Gas reaching a black hole from large radii may carry little angular momentum. Examples include wind-fed sources, the hot interstellar medium of galactic nuclei and the cores of collapsing stars. Two-dimensional hydrodynamic and MHD studies of low-angular-momentum inflow showed how a centrifugally supported torus and a polar funnel form \citep{Proga:2002ey,Proga:2003ap}. \citet{Waters:2019nek} showed that a density enhancement near the equator at the outer boundary turns Bondi-like inflow into an inflow--outflow solution. In a stellar-collapse context, axisymmetric GRMHD simulations showed that the BZ process switches on once the magnetic energy density near the hole exceeds the rest-mass energy density of the infalling gas \citep{Barkov:2007us,Komissarov:2009dn}. Two-dimensional magnetized Bondi--Hoyle accretion in GRMHD was studied by \citet{Penner:2010px}.

Three-dimensional GRMHD simulations have recently shown that magnetized, zero- or low-angular-momentum inflow onto a spinning hole can become magnetically arrested and launch jets \citep{Ressler:2021jjr,Lalakos:2022qhl,Lalakos:2023ean,Kaaz:2022dsa}. Whether such jets survive depends on the angular momentum of the inflow \citep{Kwan:2022cnw} and on the ratio of the Bondi radius to the gravitational radius \citep{Galishnikova:2024nsk}. Multizone simulations now connect the horizon with the Bondi scale. They derive the spin dependence of the accretion rate and the feedback power of magnetized Bondi flows \citep{Cho:2023wqr,Cho:2024wsp,Cho:2025lzq,Cho:2026twg}. A uniform field threading Bondi inflow onto Kerr holes has been studied in two and three dimensions by \citet{James:2024}.

These studies inject gas over the whole outer sphere or over its upstream half. The case studied here differs: gas enters the domain only through a window around the equator, while both polar regions of the outer boundary are outflow boundaries. In the related hydrodynamical problem this geometry represents a supply concentrated towards a plane \citep{Waters:2019nek}. It also represents a supply whose polar part is held off by outflows. In both cases the poles remain open, so a jet along either pole can leave the domain without hitting an injection boundary. The vertical field carried in by the gas threads the inflow perpendicular to its velocity. It is therefore advected towards the hole, rather than lying parallel to the flow as in a wind along the spin axis.

\subsection{Axisymmetric simulations: what they capture and what they miss}
\label{sec:bg_2d}

The jet problem studied here is axisymmetric: the hole, the feeding window and the field are all symmetric about the spin axis. We therefore solve it in the meridional plane, and test the code in the same plane. Axisymmetry suppresses sustained magnetorotational turbulence. It also suppresses the non-axisymmetric (interchange) modes by which gas slips past the magnetic barrier of a MAD in three dimensions \citep{Igumenshchev:2007bh,McKinney:2012vh}. On the other hand, the build-up of horizon flux, the formation of an evacuated, magnetically dominated funnel, equatorial reconnection and flux eruptions all have axisymmetric counterparts. Axisymmetric simulations have long been used to study these processes \citep[e.g.][]{McKinney:2004ka,Komissarov:2004qu,Komissarov:2009dn,Ripperda:2020bpz}. Their much lower cost allows long integrations, resolution studies and wide parameter surveys that would be prohibitive in three dimensions. Resolution requirements for GRMHD accretion simulations are discussed by \citet{Shiokawa:2011ih}, and for MAD simulations by \citet{Salas:2024kyt}. The axisymmetric results presented here should be read with these limitations in mind. We return to them when discussing the science runs, and compare with three-dimensional simulations in Section~\ref{sec:r_3d}. The same set-up can be run with the three-dimensional MUCUR code (Section~\ref{sec:bg_aims}), which is the natural next step.

\subsection{This work}\label{sec:bg_aims}

MUCUR is a family of GRMHD codes written in Fortran~90 with MPI and the block-structured \textsc{paramesh} library \citep{MacNeice:2000}. It has a meridional-plane $(r,\theta)$ code, an equatorial-plane $(r,\phi)$ code, a three-dimensional $(r,\theta,\phi)$ code and an adaptive-mesh version of the meridional code. The three-dimensional code shares the metric module and the cell-level physics of the meridional code; its design, test suite and first runs are described on the author's web page.\footnote{\url{https://orhandonmez.com/mucur-3d.html}}

This paper tests the meridional-plane code of MUCUR and applies it to an axisymmetric jet problem. The code evolves the $(r,\theta)$ plane of a Kerr black hole in horizon-penetrating Kerr--Schild coordinates, with all three components of the velocity and of the magnetic field, including $v^\phi$ and $B^\phi$. Through a general metric interface it also evolves Kerr in Boyer--Lindquist coordinates and a library of stationary, axisymmetric modified-gravity and beyond-Kerr space-times; in this paper all tests and jet models use Kerr--Schild coordinates. Because the jet models are computed in the meridional plane, all tests are carried out in the same plane, with the same numerical scheme; where a test needs other boundaries or floors, this is stated with the test. The tests also fix reference solutions: a three-dimensional run of an axisymmetric problem must reproduce the meridional result. MUCUR descends from the adaptive-mesh general-relativistic hydrodynamics code of \citet{Donmez:2004ss}, which was used for relativistic Bondi--Hoyle accretion by \citet{Donmez:2010sx}; the adaptive-mesh version of the meridional code is tested in Appendix~\ref{app:amr}. We use the code to study how jet formation in equatorially fed accretion depends on black-hole spin, field strength, feeding geometry and the angular momentum of the supply (Table~\ref{tab:models}). All tests of the code are collected in Section~\ref{sec:tests}: split-monopole Blandford--Znajek magnetospheres, Michel and Bondi accretion, the Wald problem and a turbulent magnetized torus.

\section{Ideal GRMHD in horizon-penetrating coordinates}\label{sec:equations}

We use geometrized units $G=c=M=1$, so that lengths and times are measured in units of $M$ (i.e.\ $GM/c^2$ and $GM/c^3$). The metric signature is $(-,+,+,+)$. Greek indices run from 0 to 3 and Latin indices from 1 to 3. Magnetic fields are in Heaviside--Lorentz units with the factor $\sqrt{4\pi}$ absorbed, so that the magnetic pressure is $b^2/2$. A field strength or flux $X$ in these units corresponds to $\sqrt{4\pi}\,X$ in Gaussian units.

\subsection{Kerr metric in Kerr--Schild form and its 3+1 split}
\label{sec:metric}

The Kerr metric \citep{Kerr:1963ud} in ingoing Kerr--Schild (KS) coordinates $(t,r,\theta,\phi)$ reads
\begin{align}
\dd s^{2}=&-(1-z)\,\dd t^{2}+2z\,\dd t\,\dd r-2az\sin^{2}\!\theta\,\dd t\,\dd\phi\nonumber\\
&+(1+z)\,\dd r^{2}\nonumber\\
&-2a(1+z)\sin^{2}\!\theta\,\dd r\,\dd\phi+\Sigma\,\dd\theta^{2}\nonumber\\
&+\left(r^{2}+a^{2}+a^{2}z\sin^{2}\!\theta\right)\sin^{2}\!\theta\,\dd\phi^{2},
\label{eq:ks}
\end{align}
with $\Sigma=r^{2}+a^{2}\cos^{2}\theta$ and $z=2r/\Sigma$ \citep[e.g.][]{McKinney:2004ka}. The metric is regular at the event horizon $\rp=1+\sqrt{1-a^{2}}$. The computational domain can therefore extend inside the horizon, so the ergosphere, where the BZ process operates \citep{Komissarov:2004ms}, lies entirely on the grid. Horizon-adapted coordinates of this kind have been used for relativistic hydrodynamics around black holes since \citet{Papadopoulos:1998up} and \citet{Font:1998sc}.

In the 3+1 split, $\dd s^2=-\alpha^2\dd t^2+\gamma_{ij}(\dd x^i+\beta^i\dd t)(\dd x^j+\beta^j\dd t)$, the lapse, shift and spatial metric of Equation~(\ref{eq:ks}) are
\begin{gather}
\alpha=\frac{1}{\sqrt{1+z}},\qquad
\beta^{r}=\frac{z}{1+z},\qquad \beta^{\theta}=\beta^{\phi}=0,
\label{eq:lapse}\\
\gamma_{rr}=1+z,\quad \gamma_{r\phi}=-a(1+z)\sin^{2}\!\theta,\quad
\gamma_{\theta\theta}=\Sigma,\nonumber\\
\gamma_{\phi\phi}=\left(r^{2}+a^{2}+a^{2}z\sin^{2}\!\theta\right)\sin^{2}\!\theta ,
\end{gather}
and $\smg=\alpha\sg=\Sigma\sin\theta$. Unlike the Boyer--Lindquist form, KS has a non-zero radial shift, $\beta^r/\alpha=z/\sqrt{1+z}$, which is of order unity near the horizon, and a non-zero off-diagonal $\gamma_{r\phi}$. Both enter the definition of zero-angular-momentum and ``no-inflow'' states (Section~\ref{sec:setup}). The derivatives $\partial_r g_{\mu\nu}$ and $\partial_\theta g_{\mu\nu}$ needed in the source terms are evaluated in closed form (Appendix~\ref{app:metric}).

\subsection{Conservation laws in Valencia form}\label{sec:valencia}

The equations of ideal GRMHD are the conservation of rest mass and of energy--momentum and the homogeneous Maxwell equations,
\begin{equation}
\nabla_\mu(\rho u^\mu)=0,\qquad \nabla_\mu T^{\mu\nu}=0,\qquad \nabla_\mu{}^{*}\!F^{\mu\nu}=0 ,
\end{equation}
with the stress--energy tensor of a perfect fluid and a perfectly conducting plasma
\begin{equation}
T^{\mu\nu}=\left(\rho h+b^{2}\right)u^{\mu}u^{\nu}+\left(p+\tfrac{1}{2}b^{2}\right)g^{\mu\nu}-b^{\mu}b^{\nu}.
\label{eq:Tmunu}
\end{equation}
Here $\rho$ is the rest-mass density, $p$ the gas pressure, $h=1+\epsilon+p/\rho$ the specific enthalpy, $u^\mu$ the four-velocity and $b^\mu$ the magnetic four-vector in the fluid frame. The gas obeys an ideal-gas equation of state $p=(\Gamma-1)\rho\epsilon$ with $\Gamma=4/3$.

Following the Valencia formulation \citep{Banyuls:1997,Anton:2005gi,Font:2008fka,Mosta:2013gwu}, we write the system in terms of the Eulerian three-velocity $v^i$ measured by normal observers, the Lorentz factor $W=\alpha u^t=(1-v_iv^i)^{-1/2}$ and the Eulerian magnetic field $B^i={}^{*}\!F^{i\mu}n_\mu$. The comoving field is then
\begin{gather}
b^{0}=\frac{W\,B^{i}v_{i}}{\alpha},\qquad
b^{i}=\frac{B^{i}}{W}+W\,(B^{j}v_{j})\left(v^{i}-\frac{\beta^{i}}{\alpha}\right),\nonumber\\
b^{2}=\frac{B^{i}B_{i}}{W^{2}}+(B^{i}v_{i})^{2}.
\end{gather}
The system then takes the conservation form
\begin{equation}
\partial_t\boldsymbol{U}+\partial_r\boldsymbol{F}^{r}+\partial_\theta\boldsymbol{F}^{\theta}+\partial_\phi\boldsymbol{F}^{\phi}=\boldsymbol{S},
\label{eq:cons3d}
\end{equation}
which is the form solved by the three-dimensional MUCUR code. In the meridional plane, axisymmetry ($\partial_\phi\equiv0$) reduces it to
\begin{equation}
\partial_t\boldsymbol{U}+\partial_r\boldsymbol{F}^{r}+\partial_\theta\boldsymbol{F}^{\theta}=\boldsymbol{S},
\label{eq:cons}
\end{equation}
where all three components of the velocity and of the magnetic field, including $v^\phi$ and $B^\phi$, are still evolved. The densitized conserved variables are
\begin{equation}
\boldsymbol{U}=\begin{pmatrix}D\\ S_j\\ \tau\\ \mathcal{B}^k\end{pmatrix}
=\sg\begin{pmatrix}\rho W\\[2pt] \rho h^{*}W^{2}v_j-\alpha b^{0}b_j\\[2pt]
\rho h^{*}W^{2}-p^{*}-(\alpha b^{0})^{2}-\rho W\\[2pt] B^k\end{pmatrix},
\label{eq:U}
\end{equation}
with $h^{*}=h+b^{2}/\rho$ and $p^{*}=p+b^{2}/2$. With the transport velocity $\vt^{\,i}=v^{i}-\beta^{i}/\alpha$, the fluxes in direction $i\in\{r,\theta,\phi\}$ are
\begin{equation}
\boldsymbol{F}^{i}=\alpha\begin{pmatrix}
D\,\vt^{\,i}\\[2pt]
S_j\vt^{\,i}+\sg\,p^{*}\delta^{i}_{j}-b_j\mathcal{B}^{i}/W\\[2pt]
\tau\,\vt^{\,i}+\sg\,p^{*}v^{i}-\alpha b^{0}\mathcal{B}^{i}/W\\[2pt]
\mathcal{B}^{k}\vt^{\,i}-\mathcal{B}^{i}\vt^{\,k}
\end{pmatrix}.
\label{eq:F}
\end{equation}

\subsection{Geometric source terms in the meridional plane}\label{sec:sources}

The source vector is $\boldsymbol{S}=(0,\,S_{S_j},\,S_\tau,\,0)$. Its momentum and energy components are
\begin{align}
S_{S_j}&=\tfrac{1}{2}\,\smg\;T^{\mu\nu}\,\partial_j g_{\mu\nu},\label{eq:Ssj}\\
S_{\tau}&=\alpha\sg\left(T^{\mu t}\partial_\mu\alpha-\alpha\,T^{\mu\nu}\Gamma^{t}_{\mu\nu}\right).
\label{eq:Stau}
\end{align}
In the meridional plane both $S_{S_r}$ and $S_{S_\theta}$ are non-zero. All factors of $\sin\theta$ enter only through the metric, so the pointwise physics (conversion between primitive and conserved variables, fluxes and Riemann solver) is identical to that of a Cartesian-like code. Because the metrics considered here are axisymmetric, $\partial_\phi g_{\mu\nu}=0$, and the azimuthal momentum source vanishes identically, $S_{S_\phi}=0$, in three dimensions as well as in the meridional plane. The code imposes this exactly, so that the total angular momentum about the spin axis changes only through boundary fluxes and floors. This makes the angular-momentum budget a sharp diagnostic of the code (Section~\ref{sec:t_bondi}).

The induction equation has no source term. The field must also satisfy the solenoidal constraint $\partial_i\mathcal{B}^i=0$, which in axisymmetry reads
\begin{equation}
\partial_r\mathcal{B}^{r}+\partial_\theta\mathcal{B}^{\theta}=0 ,
\label{eq:divB}
\end{equation}
while $\mathcal{B}^\phi$ is then unconstrained.

\subsection{Diagnostics}\label{sec:diagnostics}

The rates of mass, energy and angular-momentum accretion through a sphere of radius $r$ are
\begin{align}
\Mdot(r)&=-2\pi\int_0^\pi\smg\,\rho u^{r}\,\dd\theta,\nonumber\\
\Edot(r)&=2\pi\int_0^\pi\smg\,T^{r}{}_{t}\,\dd\theta,\nonumber\\
\Ldot(r)&=-2\pi\int_0^\pi\smg\,T^{r}{}_{\phi}\,\dd\theta,
\label{eq:fluxes}
\end{align}
all counted positive for transport into the hole. The outflow efficiency is $\eta=1-\langle\Edot\rangle/\langle\Mdot\rangle$, where the brackets denote a time average. Equation~(\ref{eq:Tmunu}) splits into a fluid part and an electromagnetic (EM) part, $T^{r}{}_{t}|_{\rm EM}=b^2u^ru_t-b^rb_t$. The outgoing Poynting power through radius $r$ is
\begin{equation}
\PEM(r)=-2\pi\int_0^\pi\smg\left(b^{2}u^{r}u_{t}-b^{r}b_{t}\right)\dd\theta .
\label{eq:PEM}
\end{equation}
The magnetic flux through one hemisphere and the dimensionless (MAD) flux are
\begin{equation}
\Phi(r)=\frac{1}{2}\,2\pi\int_0^\pi\left|\sg B^{r}\right|\dd\theta,\qquad
\phi_{\rm BH}=\frac{\PhiH}{\sqrt{\Mdot(\rp)}},
\label{eq:Phi}
\end{equation}
with $\PhiH=\Phi(\rp)$. In our units, the value $\phi_{\rm BH}\approx50$ often quoted for saturated MADs in Gaussian units \citep{Tchekhovskoy:2011zx} corresponds to $\phi_{\rm BH}\approx14$ ($50/\sqrt{4\pi}$); we use the round value $\phi_{\rm BH}\approx15$ for the three-dimensional saturation level. The angular velocity of a field line, which is conserved along field lines in a stationary, axisymmetric ideal-MHD flow, is
\begin{equation}
\OmF=\frac{u^{\phi}}{u^{t}}-\frac{B^{\phi}}{B^{r}}\,\frac{u^{r}}{u^{t}} .
\label{eq:OmF}
\end{equation}
The poloidal field lines are the contours of the flux function $\psi(r,\theta)=2\pi\int_0^\theta\sg B^{r}\,\dd\theta'$.

\section{Computational framework}\label{sec:numerics}

\subsection{Grid and parallel framework}\label{sec:grid}

The equations are discretized by a conservative finite-volume method on a logically rectangular grid in $(r,\theta)$. The grid is uniform in $r\in[r_{\min},r_{\max}]$ and $\theta\in[0,\pi]$, with $N_r=512$--2048 radial cells (Tables~\ref{tab:tests} and \ref{tab:models}) and $N_\theta=256$ cells, and is distributed over processors with the block-structured \textsc{paramesh} library \citep{MacNeice:2000}. The code inherits the \textsc{paramesh} framework of \citet{Donmez:2004ss}. All production and test runs in the main text use a single refinement level. The adaptive-mesh version of the meridional code is described in Appendix~\ref{app:amr}, which shows how the scheme carries over to a refined grid and repeats the fiducial run P1 with four levels. With AMR the accretion rate and the horizon flux of P1 change by less than 3\%, while the jet power near the jet base is 20--35\% lower at $t=250\,M$, which we take as an estimate of the resolution uncertainty of the uniform-grid jet power. The radial resolution matters less: P2, which repeats P1 with 2048 instead of 1536 radial cells, changes the accretion rate, jet power and efficiency of the jet phase by less than 10\% (Section~\ref{sec:r_p1}). All runs use $r_{\max}=100\,M$. The inner boundary lies at $r_{\min}=0.70$--$0.79\,\rp$, inside the event horizon and, for the rapidly spinning holes, outside the inner horizon $r_-=1-\sqrt{1-a^2}$ ($r_-=0.86$ for $a=0.99$). The number of cells inside the horizon, $N_{\rm in}$, is 3.7--9 in the science runs (Table~\ref{tab:models}). Early tests with a single cell inside the horizon showed a spurious growth of the density in that cell, so all science runs use about four or more.

\subsection{Reconstruction and approximate Riemann solver}\label{sec:riemann}

The primitive variables $\rho$, $p$, $v^{i}$ and $B^{i}$ are reconstructed to cell faces with a piecewise-linear, minmod-limited scheme \citep{vanLeer:1979}. The metric is evaluated at the face centers, $(r_i\pm\Delta r/2,\theta_j)$ and $(r_i,\theta_j\pm\Delta\theta/2)$. The numerical fluxes are computed with the HLLE solver \citep{Harten:1983,Einfeldt:1988}, as in \citet{Gammie:2003rj} and \citet{Mosta:2013gwu}:
\begin{equation}
\boldsymbol{F}_{\rm HLLE}=\frac{c_{\max}\boldsymbol{F}_{L}-c_{\min}\boldsymbol{F}_{R}
+c_{\max}c_{\min}\left(\boldsymbol{U}_{R}-\boldsymbol{U}_{L}\right)}{c_{\max}-c_{\min}},
\end{equation}
with $c_{\max}=\max(0,\lambda^{+}_{L},\lambda^{+}_{R})$ and $c_{\min}=\min(0,\lambda^{-}_{L},\lambda^{-}_{R})$. The signal speeds are estimated by replacing the sound speed with the fast magnetosonic speed. With $c_s^2=\Gamma p/(\rho h)$, the Alfv\'en speed $v_A^2=b^2/(\rho h+b^2)$ and $\mathcal{V}^2=v_A^2+c_s^2(1-v_A^2)$, the speeds in direction $i$ are
\begin{align}
\lambda^{\pm}=&\frac{\alpha}{1-v^{2}\mathcal{V}^{2}}
\Big\{v^{i}(1-\mathcal{V}^{2})\nonumber\\
&\pm\sqrt{\mathcal{V}^{2}(1-v^{2})\,Q^{i}}\Big\}-\beta^{i},\\
Q^{i}\equiv&\;\gamma^{ii}(1-v^{2}\mathcal{V}^{2})-(v^{i})^{2}(1-\mathcal{V}^{2}).\nonumber
\end{align}
In tests of the pointwise routines, this estimate bounded all seven characteristic speeds of ideal GRMHD.

\subsection{Constrained transport}\label{sec:ct}

The solenoidal constraint~(\ref{eq:divB}) is preserved with the flux-interpolated constrained transport (flux-CT) scheme of \citet{Toth:2000} as adapted to GRMHD by \citet{Gammie:2003rj}. In the meridional plane only the $\phi$-component of the electromotive force enters the update of the poloidal field. It is located at the cell corners and is the average of the four adjacent face fluxes of the induction equation. (The three-dimensional MUCUR code stores all three components of the vector potential on the cell edges.) The update of $\mathcal{B}^r$ and $\mathcal{B}^\theta$ then keeps the corner-centered divergence at round-off. The toroidal component $\mathcal{B}^\phi$ is evolved as an ordinary conserved variable. During the runs the code monitors $\max|\nabla\cdot B|\,\Delta x/|B|$, which remains between $10^{-14}$ and $3\times10^{-12}$ in all tests (Section~\ref{sec:tests}). With AMR the poloidal field is advanced through the vector potential $A_\phi$ at the cell corners, which is equivalent to flux-CT on a uniform grid and keeps the constraint at round-off across refinement boundaries (Appendix~\ref{app:amr}).

\subsection{Treatment of the polar axis}\label{sec:axis}

The axis is treated with reflecting (``polar'') boundary conditions, as in \citet{Gammie:2003rj}. A ghost cell at $(r,-\theta)$ is the same point as $(r,\theta)$ seen across the axis. The $\theta$-components $v^\theta$, $S_\theta$ and $\mathcal{B}^\theta$ change sign, and all other variables are copied. The $\theta$-fluxes through the axis faces are set to zero, since the face area $\smg\propto\sin\theta$ vanishes there; the metric on those faces is evaluated $10^{-3}\Delta\theta$ away from the axis only to keep it finite. The corner EMF on the axis is set to zero, which keeps the divergence at round-off on the axis as well. In tests that start from an equatorially symmetric state ($a=0.9$, vertical field, symmetric perturbation), $\rho$, $v^r$ and $v^\phi$ remain even and $v^\theta$, $\mathcal{B}^r$ and $\mathcal{B}^\phi$ remain odd about the equator to round-off. This checks both axis conditions and every sign convention in $\theta$.

\subsection{Inner boundary inside the horizon}\label{sec:setup_inner}

In all runs the inner boundary lies inside the horizon, where all characteristics point inwards. A zero-gradient (copy) condition is therefore used at $r_{\min}$, with no limiter on the velocity. In KS coordinates the Eulerian $v^r$ is positive even for infalling gas ($\beta^r/\alpha\approx0.9$ at $r_{\min}$), and an earlier limiter $v^r\le0$ created an artificial jump that overheated the first column of cells. In the science runs, which last several thousand $M$, the cells inside $\rp$ are in addition limited with respect to their outer neighbor $i+1$: $\rho_i\le5\rho_{i+1}$, $\Theta_i\le\max(1,\Theta_{i+1})$ and $W_i\le\max(5,W_{i+1})$. This prevents a slow runaway of the strongly magnetized gas that accumulates there. The limiter acts only on cells that cannot affect the exterior. It is also used in the Wald and torus tests, but not in the monopole and Michel tests V1--V6 (Table~\ref{tab:setup}). The safety stop of the code ($\rho>10^6$, $\Theta>100$ or a non-finite value) is applied only outside the horizon.

\subsection{Outer boundary and absorbing layer}\label{sec:outer}

Outside the regions where gas is injected, the outer boundary is a zero-gradient boundary that allows no inflow: variables are copied from the last interior cell, and the radial velocity is limited so that $u^r=W(v^r-\beta^r/\alpha)\ge0$. In all runs except the Wald tests, an absorbing layer occupies $r>90\,M$: there, after every step, $\tilde B^\phi$, $v^\theta$, $v^\phi$ and any inward part of $v^r-\beta^r/\alpha$ are multiplied by $k=\exp(-f\Delta t/\tau_{\rm abs})$, with $f=[(r-r_{\rm a})/(r_{\max}-r_{\rm a})]^2$, $r_{\rm a}=90\,M$ and $\tau_{\rm abs}=0.2\,M$. The density, the pressure and $\tilde B^r$, $\tilde B^\theta$ are kept, so $\nabla\cdot\mathbf{B}$ is not affected, and the conserved variables are rebuilt. Because the damping rises from zero at $r_{\rm a}$, outgoing waves and the head of the jet enter the layer without reflection and are absorbed before they reach $r_{\max}$. No velocity is damped where gas is injected, and the energy removed in the layer is recorded in the floor bookkeeping.

\subsection{Recovery of primitive variables and floors}\label{sec:c2p}

Primitive variables are recovered from $\boldsymbol{U}$ by the one-dimensional ``1D$_W$'' scheme of \citet{Noble:2005gf}. It solves for $Z=\rho hW^2$ with a bracketed Newton--bisection iteration. In tests with 3000 random states ($\sigma\le50$, $v\le0.97$, $1.2\le r\le100$) this solve never failed and was accurate to $10^{-9}$. When no physical root exists, which happens in strongly magnetized cells where truncation errors in $\tau$ dominate the thermal energy, $D$ and $S_i$ are kept and inverted with the entropy of the previous step. This is a standard safeguard in modern GRMHD codes \citep[e.g.][]{Porth:2016rfi}.

Following common practice, the code enforces floors and ceilings: a density floor $\rho\ge\rho_{\rm fl}$, a pressure floor $p\ge p_{\rm fl}$, a magnetization ceiling $\sigma\equiv b^2/\rho\le\sigma_{\max}$, a temperature window $\Theta_{\min}\le\Theta\equiv p/\rho\le\Theta_{\max}$ and a Lorentz-factor ceiling $W\le W_{\max}$. In the science runs and in the Michel tests an entropy floor, $p\ge0.5\,s_\infty\rho^\Gamma$ with $s_\infty=p_\infty/\rho_\infty^\Gamma$ the entropy of the injected gas, keeps the gas from cooling numerically far below its injection entropy. Mass required by the density and magnetization floors is added at rest in the frame of the normal observer. The values differ between the groups of runs. They are listed in Table~\ref{tab:setup} for the science runs and the monopole and Michel tests, and given in Sections~\ref{sec:t_wald_setup} and \ref{sec:t_fm} for the Wald and torus tests. The science runs use $\rho_{\rm fl}=10^{-10}$, $\sigma_{\max}=50$ and $\Theta_{\min}=3.78\times10^{-4}$, i.e.\ one fifth of the injection temperature; the monopole tests, which probe the magnetically dominated regime, use $\rho_{\rm fl}=10^{-12}$, $\sigma_{\max}=100$ and no entropy floor. The code keeps a separate record of the mass, energy and angular momentum added or removed by every floor, ceiling and fallback, in the radial bands $r<2$, $2\le r<10$ and $r\ge10$. This makes it possible to verify that floors do not drive the results.

\begin{table}
\centering
\caption{Numerical scheme, common to all runs. Boundary conditions and floors are listed in Table~\ref{tab:setup}.}
\label{tab:numpar}
\begin{tabular}{lll}
\toprule
Quantity & Symbol & Value\\
\midrule
Geometry & & meridional plane\\
Adiabatic index & $\Gamma$ & $4/3$\\
Courant number & $C$ & $0.3$\\
Reconstruction & & minmod (linear)\\
Riemann solver & & HLLE\\
Divergence control & & flux-CT\\
Time integration & & RK2, Strang split\\
Ghost cells & $n_g$ & $2$\\
\bottomrule
\end{tabular}
\end{table}

\begin{table*}
\centering
\caption{Boundary conditions, floors and output of the paper runs. $\Theta=p/\rho$; $s_\infty=p_\infty/\rho_\infty^\Gamma$ is the entropy of the injected gas. The floors add mass at rest in the normal-observer frame; where the recovery of the primitive variables has no physical root, $D$ and $S_i$ are inverted with the previous entropy. The Wald (W1--W4) and torus (FM1--FM4) tests are described in Sections~\ref{sec:t_wald_setup} and \ref{sec:t_fm}.}
\label{tab:setup}
\footnotesize\setlength{\tabcolsep}{3pt}
\begin{tabular}{>{\raggedright\arraybackslash}p{2.9cm}>{\raggedright\arraybackslash}p{5.7cm}>{\raggedright\arraybackslash}p{3.9cm}>{\raggedright\arraybackslash}p{3.9cm}}
\toprule
 & P1--P12 & V1--V3 & V4--V6 \\
\midrule
Initial gas & injected state (Table~\ref{tab:models}) & atmosphere at rest, $\sigma=50$, $\Theta=10^{-2}$ & Michel state at $r_{\max}$ \\
Initial field & uniform vertical, $\beta_0$ & split monopole & none (V5: split monopole) \\
Outer boundary, inflow & $\rho=1$, $c_s=0.05$, $v_{\rm in}=0.1$, $\ell=0$ (P10--P12: 1.0, 1.8, 2.3), field with $\beta_0$, inside the window (P9: all $\theta$) & none & Michel state, all $\theta$, no field \\
Outer boundary, elsewhere & zero gradient, no inflow & zero gradient, no inflow & --- \\
Absorbing layer & $r>90\,M$, damping time $0.2\,M$ & as P & as P \\
Inner boundary & zero gradient at $r_{\min}=0.70$--$0.79\,r_+$ (inside $r_+$, outside $r_-$) & as P & as P \\
Cells inside $r_+$ & limited: $\rho\le5\rho_{i+1}$, $\Theta\le\max(1,\Theta_{i+1})$, $W\le\max(5,W_{i+1})$ & not limited & not limited \\
$\rho$ floor, $p$ floor & $10^{-10}$, $10^{-14}$ & $10^{-12}$, $10^{-14}$ & $10^{-10}$, $10^{-14}$ \\
$\sigma=b^2/\rho$ ceiling & 50 & 100 & 100 \\
$\Theta$ floor / ceiling & $3.78\times10^{-4}$ / 10 & $10^{-3}$ / 10 & $10^{-3}$ / 10 \\
Entropy floor & $p\ge0.5\,s_\infty\rho^\Gamma$ & off & $p\ge0.5\,s_\infty\rho^\Gamma$ \\
Lorentz factor ceiling & 50 & 50 & 50 \\
Safety stop ($r>r_+$) & $\rho>10^6$ or $\Theta>100$ or NaN & as P & as P \\
Snapshots & every $50\,M$ to $t=2000$, then every $100\,M$ & every $10\,M$ & every $100\,M$ \\
Checkpoints & every $100\,M$ & every $100\,M$ & every $500\,M$ \\
$t_{\rm end}$ & 2119--$5920\,M$ (Section~\ref{sec:runs}) & $80\,M$ & $3000\,M$ \\
\bottomrule
\end{tabular}
\end{table*}

\subsection{Time integration}\label{sec:time}

The flux and source parts of Equation~(\ref{eq:cons}) are integrated with a second-order, Strang-type operator splitting: a half step of the sources with a two-stage Runge--Kutta scheme, a full step of the fluxes with the second-order midpoint Runge--Kutta scheme, and a second source half step. The time step is $\Delta t=C\min_{\rm cells}\left[\Delta r/\max|\lambda^{\pm}_r|,\;\Delta\theta/\max|\lambda^{\pm}_\theta|\right]$ with $C=0.3$.

\section{Verification of the GRMHD code in the meridional plane}\label{sec:tests}

\subsection{Test suite and pass criteria}\label{sec:t_strategy}

\begin{table*}
\centering
\caption{Code tests: initial state. All tests: Kerr--Schild coordinates, $M=1$, $r_{\max}=100\,M$, $N_\theta=256$, $\Gamma=4/3$, CFL $=0.3$. V1--V3: magnetized atmosphere at rest, $\rho=\max(b^2/50,10^{-12})$, $\Theta=p/\rho=10^{-2}$ ($\sigma=50$ everywhere), split monopole $A_\phi=B_m(1-|\cos\theta|)$; no gas or field enters at $r_{\max}$. $B_m=(r_{\min}^2+a^2)\sqrt{2p_0/\beta_{\rm BH}}$ with $\beta_{\rm BH}=3\times10^{-4}$ and $p_0=7.73\times10^{-7}$ (reference atmosphere $\rho=10^{-4}$, $c_s=0.1$); $\Phi=2\pi B_m$ is the flux through one hemisphere. V4--V6: the grid starts with the state of the Michel solution at $r_{\max}$ (sonic radius $r_c=8\,M$): $\rho=1$, $\Theta=4.592\times10^{-2}$ ($c_s=0.2274$), radial infall $u^r=-6.972\times10^{-3}$ ($v_{\rm in}=7.041\times10^{-3}$) for $r\ge3\,M$, at rest for $r<3\,M$; the same unmagnetized state is injected at all $\theta$ ($\dot M_{\rm Michel}=876.13$). V5 adds a split monopole with $\beta_{\rm BH}=0.1$ at $r_{\min}$ ($p_0=0.04592$). W1--W4: Kerr hole in a field uniform at infinity, poloidal part of the Wald vacuum solution (equation~\ref{eq:wald}) with $B_0=1$; magnetized plasma $\rho=b^2/40$, $p=0.2\rho$, static for $r\gtrsim20\,M$ and at rest relative to the normal observer nearer the hole; the outer guard cells keep the Wald field. $\Phi_{\rm W}$: vacuum flux through the upper half of the horizon (equation~\ref{eq:PhiW}). K05: \citet{Komissarov:2005wj}; KM07: \citet{Komissarov:2007rc}. FM1--FM4: torus of \citet{Fishbone:1976apu} with $r_{\rm in}=6\,M$, $r_{\rm pm}=12\,M$ and one poloidal field loop, $p_{\max}/(b^2_{\max}/2)=100$, in an atmosphere $\rho=10^{-5}r^{-3/2}$; absorbing layer for $r\ge90\,M$; details in Table~\ref{tab:fm}. MG04: \citet{McKinney:2004ka}.}
\label{tab:tests}
\footnotesize\resizebox{\textwidth}{!}{%
\begin{tabular}{llccccccll}
\toprule
ID & Test & $a$ & $r_+/M$ & $r_{\min}/M$ & $N_r\times N_\theta$ & $\Delta r/M$ & $t_{\rm end}/M$ & Initial field & Pass criterion \\
\midrule
V1 & BZ power, split monopole & $0.9$ & 1.436 & 1 & $1024\times256$ & 0.0967 & 80 & monopole, $B_m=0.130$, $\Phi=0.816$ & $P_{\rm EM}/P_{\rm BZ}\approx0.9$--1, flat in $r$ \\
V2 & BZ power, split monopole & $0.5$ & 1.866 & 1.31 & $1024\times256$ & 0.0964 & 80 & monopole, $B_m=0.141$, $\Phi=0.887$ & as V1 \\
V3 & BZ power, split monopole & $0.99$ & 1.141 & 0.9 & $2048\times256$ & 0.0484 & 80 & monopole, $B_m=0.129$, $\Phi=0.807$ & as V1 \\
V4a & Michel flow, hydro & $0$ & 2.000 & 1.4 & $512\times256$ & 0.1926 & 3000 & none & $L_1$ error of $\rho$, $u^r$; $\dot M(r)$ flat \\
V4b & Michel flow, hydro & $0$ & 2.000 & 1.4 & $1024\times256$ & 0.0963 & 3000 & none & as V4a; order from V4a--c \\
V4c & Michel flow, hydro & $0$ & 2.000 & 1.4 & $2048\times256$ & 0.0481 & 3000 & none & as V4a \\
V5 & Michel flow + split monopole & $0$ & 2.000 & 1.4 & $1024\times256$ & 0.0963 & 3000 & monopole, $B_m=1.878$, $\Phi=11.802$ & $\rho$, $u^r$ as V4b; flux loss reported \\
V6 & Bondi inflow onto Kerr, hydro & $0.9$ & 1.436 & 1 & $1024\times256$ & 0.0967 & 3000 & none & $\dot M,\dot E$ flat in $r$; $|\dot L/\dot M|\ll\ell_{\rm ISCO}$ \\
\midrule
W1 & Wald field, static hole & $0$ & 2.000 & 1.4 & $1024\times256$ & 0.0963 & 80 & Wald, $\Phi_{\rm W}=12.566$ & $\OmF=B^\phi=0$; far field in place \\
W2 & Wald field, BZ extraction & $0.5$ & 1.866 & 1.31 & $1024\times256$ & 0.0964 & 80 & Wald, $\Phi_{\rm W}=10.883$ & $\PEM\approx\PBZ(\PhiH)$; $\OmF\approx\OmH/2$ \\
W3 & Wald field, BZ extraction & $0.9$ & 1.436 & 1 & $1024\times256$ & 0.0967 & 80 & Wald, $\Phi_{\rm W}=5.478$ & as W2; cf.\ K05 \\
W4 & Wald field, Meissner regime & $0.99$ & 1.141 & 0.9 & $2048\times256$ & 0.0484 & 80 & Wald, $\Phi_{\rm W}=1.773$ & as W2; $\PhiH/\Phi_{\rm W}>1$ (KM07) \\
\midrule
FM1 & magnetized torus, MRI accretion & $0.5$ & 1.866 & 1.31 & $1536\times256$ & 0.0643 & 2000 & loop, $\beta_{\min}=100$ & $\Edot/\Mdot$, $\Ldot/\Mdot$ as MG04 \\
FM2 & magnetized torus, MRI accretion & $0.75$ & 1.661 & 1.16 & $1536\times256$ & 0.0644 & 2000 & loop, $\beta_{\min}=100$ & as FM1 \\
FM3 & magnetized torus, MRI accretion & $0.9$ & 1.436 & 1 & $1536\times256$ & 0.0645 & 2000 & loop, $\beta_{\min}=100$ & as FM1 \\
FM4 & magnetized torus, MRI accretion & $0.9375$ & 1.348 & 0.95 & $1536\times256$ & 0.0645 & 2000 & loop, $\beta_{\min}=100$ & as FM1; $s<0$ over 1000--2000\,$M$ \\
\bottomrule
\end{tabular}}
\end{table*}

All tests are run in the meridional plane, the plane in which the jet models are solved, with the grid and boundary treatment of Section~\ref{sec:numerics} unchanged. Tests that need $\partial_\phi\ne0$ belong to the three-dimensional code and are not repeated here. Only the initial state, the outer boundary and, where stated, the floors differ from the jet models; they are given with each test. The suite (Table~\ref{tab:tests}) is designed so that each test isolates one ingredient of the jet problem and has a quantitative pass criterion. The BZ monopole tests (V1--V3) check the extraction of rotational energy by a magnetic field threading the horizon, in the regime of high magnetization where the jets of the science runs live. They check the coupling of the induction equation to frame dragging, the treatment of the region inside the horizon in KS coordinates, and the robustness of the primitive recovery at $\sigma\sim10^2$. The Michel accretion tests (V4a--c) measure the accuracy and convergence order of the hydrodynamics, including the source terms and the transonic flow through the horizon. V5 adds a force-free field to the same flow: the field must leave the flow unchanged, and the decay of its flux measures the numerical resistivity at an equatorial current sheet, the same structure that forms in the science runs. V6 tests the conservation of $\Mdot$, $\Edot$ and $\Ldot$ in the full Kerr metric, where the exact vanishing of $S_{S_\phi}$, together with an injected gas that carries no angular momentum, requires $\Ldot=0$. The Wald tests W1--W4 (Section~\ref{sec:t_wald}) replace the prescribed monopole by a field that is uniform at infinity, so that the hole itself must bend, twist and accrete the field lines, up to the spin where the vacuum flux is expelled. Finally, the magnetized Fishbone--Moncrief torus (FM1--FM4, Section~\ref{sec:t_fm}) exercises all ingredients together in the standard benchmark of GRMHD accretion codes. These tests follow standard practice for GRMHD codes \citep{Gammie:2003rj,Komissarov:2004qu,McKinney:2004ka,Porth:2016rfi,EventHorizonTelescope:2019pcy}. Before the Fortran implementation was run, all formulae and loops were also checked in an independent Python transcription. These checks covered the metric derivatives against finite differences (agreement to $2\times10^{-10}$), the fluxes against $\smg\,T^{\mu}{}_{\nu}$ (round-off), the primitive recovery, the wave-speed bounds, exact stationary geodesic inflow in KS coordinates, and equatorial symmetry.

\subsection{Blandford--Znajek split-monopole magnetospheres}\label{sec:t_bz}

\subsubsection{Set-up and expected solution}

The field is a split monopole on the hole, generated by the corner vector potential $A_\phi=B_m(1-|\cos\theta|)$. This gives $\mathcal{B}^r=B_m\sin\theta\,{\rm sign}(\cos\theta)$ and $\mathcal{B}^\theta=\mathcal{B}^\phi=0$. The field points out of the northern and into the southern hemisphere, and an equatorial current sheet separates the two. The initial hemispheric flux is $\Phi_0=2\pi B_m$. The hole sits in a static atmosphere with $\rho=\max(b^2/50,10^{-12})$ and $\Theta=10^{-2}$, i.e.\ $\sigma=50$ and $\beta=2\Theta/\sigma=4\times10^{-4}$ everywhere. The atmosphere is at rest relative to the normal observers. The field strength is $B_m=(r_{\min}^2+a^2)\sqrt{2p_0/\beta_{\rm BH}}$ with $\beta_{\rm BH}=3\times10^{-4}$ and the pressure $p_0=7.73\times10^{-7}$ of a reference atmosphere ($\rho=10^{-4}$, $c_s=0.1$); this gives $\Phi_0=0.816$, 0.887 and 0.807 for V1, V2 and V3. No gas or field enters at $r_{\max}$. The problem is scale-free in the field normalization, and we report all powers normalized by $\PBZ$.

All three runs use $r_{\max}=100$ and end at $t=80$. V1 and V2 use $1024\times256$ cells ($\Delta r\simeq0.097$) and have 4.5 and 5.8 cells inside the horizon. For V3 we take $r_{\min}=0.9$, which lies between the inner horizon $r_-=1-\sqrt{1-a^2}=0.859$ and the event horizon, so that the grid does not extend inside the Cauchy horizon. With $2048\times256$ cells ($\Delta r=0.048$) V3 then has five cells inside $\rp$.

Because the atmosphere is magnetically dominated, the solution should relax from the hole outwards towards the force-free BZ monopole \citep{Komissarov:2001,Komissarov:2004qu,McKinney:2004ka}. Behind the outgoing front the expected state has three properties: (i) an outgoing Poynting power equal to $\PBZ(\Phi)$ and independent of $r$; (ii) field lines rotating at $\OmF\simeq\OmH/2$; and (iii) an angular distribution of the energy flux $\dd\PEM/\dd\theta\propto\sin^3\theta$ at leading order in $\OmH$ \citep{Blandford:1977ds}. The three spins span the range where the high-spin factor $f(\OmH)$ of Equation~(\ref{eq:PBZ}) changes from enhancing to suppressing the power: V2 ($a=0.5$: $\rp=1.866$, $\OmH=0.134$, $f=1.022$), V1 ($a=0.9$: $\rp=1.436$, $\OmH=0.313$, $f=1.047$) and V3 ($a=0.99$: $\rp=1.141$, $\OmH=0.434$, $f=0.934$). We compute $\PEM(r)$ directly from Equation~(\ref{eq:PEM}). The EM part of $T^r{}_t$ is obtained by subtracting the fluid part $\rho h u^ru_t$ from the total energy flux written by the code. We compare it with $\PBZ$ evaluated with the flux $\Phi(r)$ on the same sphere.

\begin{figure*}
\centering
\includegraphics[width=\textwidth]{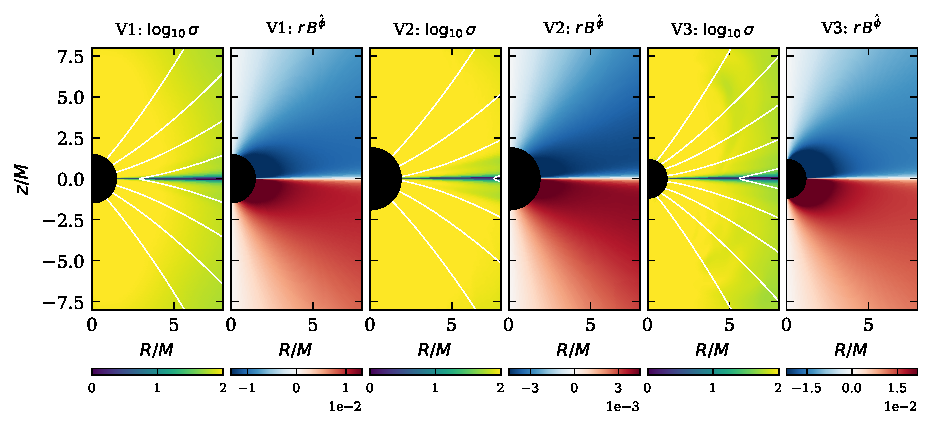}
\caption{Split-monopole tests V1 ($a=0.9$), V2 ($a=0.5$) and V3 ($a=0.99$) at $t=70\,M$. For each run the left panel shows $\log_{10}\sigma$ with poloidal field lines (contours of $\psi$, white); the right panel shows the toroidal field $r\,B^{\hat\phi}$. The black disk marks the horizon. The magnetosphere is at the magnetization ceiling, $\sigma\approx100$, except in the equatorial current sheet. The toroidal field generated by frame dragging has opposite signs in the two hemispheres, as expected for a split monopole, and its strength grows with spin.}
\label{fig:bz_maps}
\end{figure*}

\subsubsection{Electromagnetic power: radially conserved and at the BZ value}

Figure~\ref{fig:bz_maps} shows the three magnetospheres at $t=70$. The field lines remain radial, a toroidal field of opposite sign develops in the two hemispheres, and the magnetosphere is magnetically dominated everywhere except in the equatorial current sheet. The Lorentz factor of the outflow within $r<10$ reaches $W\approx4.2$ in V1 and $W\approx4.3$ in V3.

\begin{figure*}
\centering
\includegraphics[width=\textwidth]{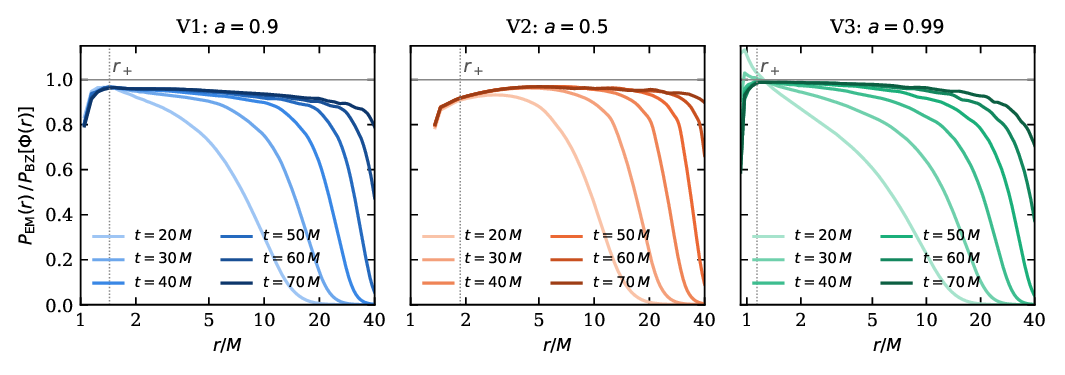}
\caption{Outgoing Poynting power through spheres of radius $r$, normalized by the BZ power for the flux through the same sphere, for V1 ($a=0.9$), V2 ($a=0.5$) and V3 ($a=0.99$) at the snapshot times shown (darker = later). The dotted line marks the horizon. Behind the outgoing front, the power is constant in radius and close to $\PBZ$, both outside and inside the horizon.}
\label{fig:bz_radial}
\end{figure*}

Figure~\ref{fig:bz_radial} shows $\PEM(r)/\PBZ[\Phi(r)]$ at successive times. A front, behind which the ratio is nearly constant in radius, propagates outwards from the hole. This is the outgoing torsional wave through which the magnetosphere is spun up \citep{Komissarov:2001}. Behind it, the ratio is independent of $r$ to within a few percent, both outside the horizon and inside it. The continuity of the Poynting flux through $r=\rp$ is a direct demonstration that the horizon-penetrating formulation treats the interior consistently. Only the two or three cells next to the inner boundary depart from the plateau, by up to $-15$\% in V1 and V2 and up to $+10$\% in V3. These cells lie inside the horizon and cannot affect the exterior.

Averaged over $1.1\rp\le r\le10$ and over the snapshots at $t=40$, 50, 60 and 70, we find $\PEM/\PBZ=0.94$ (range 0.90--0.97) for V1, 0.96 (0.93--0.97) for V2 and 0.95 (0.84--0.99) for V3 (Figure~\ref{fig:bz_time}, right; Table~\ref{tab:bzresults}). In V3 the region beyond $r\approx5$ relaxes more slowly than in the other two runs, and the lower end of its range comes from $r\approx10$ at $t=40$, before the outgoing front has fully passed. The mean ratio at $5\le r\le10$ rises from 0.74 at $t=30$ to 0.88 at $t=40$ and 0.97 at $t=70$, while inside $r=5$ it is already 0.96 at $t=40$ and 0.98 from $t=50$ on. All three spins therefore pass the criterion of Table~\ref{tab:tests}. The small deficit with respect to the force-free value is expected for a GRMHD magnetosphere with finite magnetization, where part of the energy flux is carried by the plasma \citep{Komissarov:2004qu,McKinney:2004ka}. The power is set by the flux on the same sphere because each flux surface carries a power $\propto\Phi^2$ that was fixed when it left the horizon. Normalizing instead by the instantaneous horizon flux gives ratios that rise with $r$, because the horizon flux decreases with time (Section~\ref{sec:t_reconnection}) and the outer field lines left the hole earlier.

\subsubsection{Spin dependence and the high-spin correction}

The three runs allow a test of the spin dependence of the BZ power that does not depend on the scatter of a single run. Over $1.1\rp\le r\le5$ (for $t\ge40$), the measured power divided by the full expression~(\ref{eq:PBZ}) is
\begin{equation}
\frac{\PEM}{\PBZ}=\begin{cases}0.958 & (a=0.5),\\ 0.954 & (a=0.9),\\ 0.975 & (a=0.99).\end{cases}
\end{equation}
If instead the leading-order expression $\kappa\Phi^2\OmH^2$ (i.e.\ $f=1$) is used, the same data give 0.979, 0.998 and 0.910. The leading-order formula therefore overestimates the power of the $a=0.99$ hole by about 10\%, whereas with the high-spin factor of \citet{Tchekhovskoy:2009ba} the three ratios agree to within about 2\%. The code thus reproduces not only the $\Phi^2\OmH^2$ scaling of the BZ power but also its departure from that scaling for nearly maximal spin, which was found in force-free simulations \citep{Tchekhovskoy:2009ba} and in higher-order analytic solutions \citep{Tanabe:2008wm,Pan:2015haa}. The common deficit of 2--5\% is consistent with the plasma inertia discussed above and shows no systematic trend with spin.

\subsubsection{Field-line rotation and angular structure}

\begin{figure*}
\centering
\includegraphics[width=0.95\textwidth]{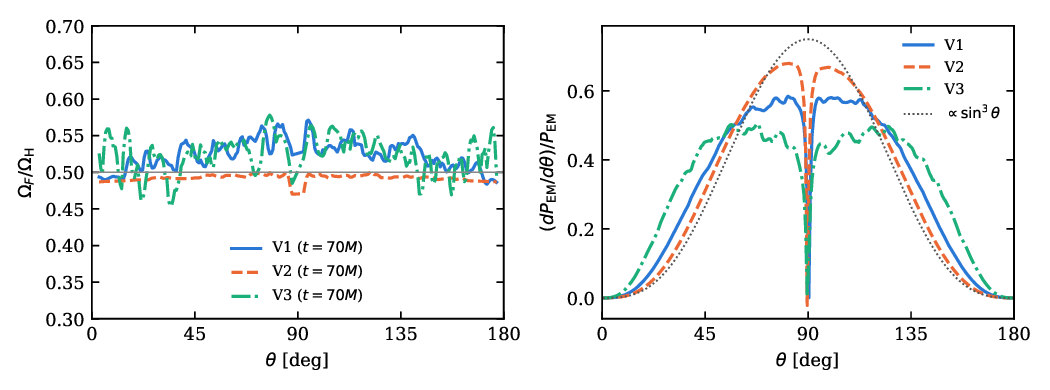}
\caption{Angular structure of the monopole magnetospheres at $r=1.1\,\rp$, at $t=70\,M$. Left: field-line angular velocity in units of $\OmH$ (cells within $3^\circ$ of the axis and $2^\circ$ of the equator omitted). Right: normalized angular distribution of the outgoing Poynting flux, compared with the leading-order BZ law $\propto\sin^3\theta$.}
\label{fig:bz_angular}
\end{figure*}

Figure~\ref{fig:bz_angular} (left) shows $\OmF/\OmH$ just outside the horizon, from Equation~(\ref{eq:OmF}). Excluding the axis and the current sheet, the median over $\theta$ is 0.496 for V2, 0.53 for V1 and 0.55 for V3, close to the value $1/2$ for which the energy extraction is maximal. The profile of V2 is flat to within 1\%; those of V1 and V3 vary by about $\pm5$\% in $\theta$. The small rise of $\OmF/\OmH$ above $1/2$ with increasing spin is at the level expected from higher-order spin corrections \citep{Tanabe:2008wm,Pan:2015haa} and from the inertia of the plasma maintained by the magnetization ceiling.

The angular distribution of the Poynting flux (Figure~\ref{fig:bz_angular}, right) changes systematically with spin. For V2 it follows $\sin^3\theta$ closely and falls to zero only in the two or three cells of the current sheet. For V1 it is broader, with more power at intermediate latitudes. For V3 it is nearly flat between $\theta\approx45^\circ$ and $135^\circ$. The $\sin^3\theta$ law is exact only at leading order in $\OmH$, so departures at high spin are expected. A quantitative comparison with force-free solutions at the same spins is needed before a physical interpretation of this trend is attempted.

\subsubsection{Equatorial current sheet and numerical reconnection}
\label{sec:t_reconnection}

\begin{figure*}
\centering
\includegraphics[width=0.95\textwidth]{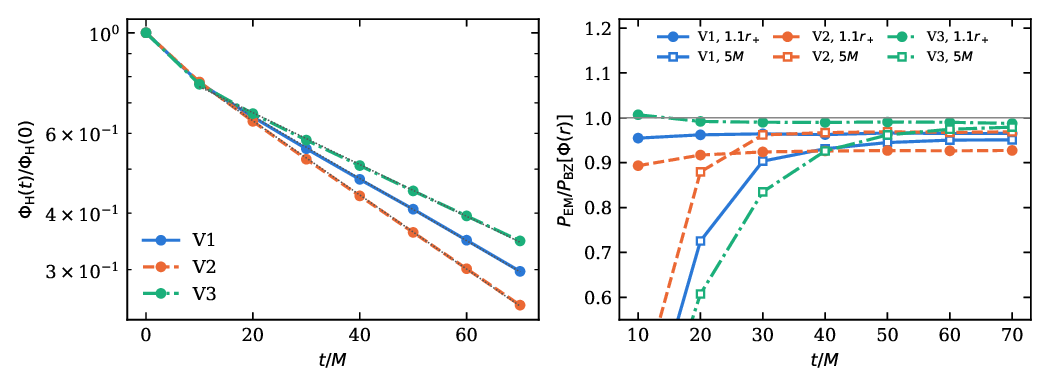}
\caption{Left: decay of the magnetic flux through the horizon in V1, V2 and V3; dotted lines are exponential fits for $t\ge10\,M$ ($\tau_\Phi=63$, $53$ and $76\,M$). Right: $\PEM/\PBZ[\Phi(r)]$ at $r=1.1\,\rp$ (filled symbols) and $r=5\,M$ (open symbols). At $r=5\,M$ the ratio reaches its asymptotic value once the outgoing front has passed ($t\gtrsim30\,M$ for V1 and V2, $t\gtrsim50\,M$ for V3).}
\label{fig:bz_time}
\end{figure*}

The split monopole is not an equilibrium of resistive MHD. Field lines of opposite polarity meet at the equatorial current sheet, and any resistivity, physical or numerical, lets them reconnect. A black hole that is not fed new flux then loses its field \citep{Bransgrove:2021heo}. In ideal GRMHD the reconnection is numerical, so its rate measures the effective resistivity of the scheme at the resolution used. Figure~\ref{fig:bz_time} (left) shows that the horizon flux decays exponentially after an initial adjustment, with e-folding times $\tau_\Phi=53\,M$ (V2), $63\,M$ (V1) and $76\,M$ (V3). By $t=70$, 25, 30 and 35\% of the initial flux remain. The longer decay time of V3 cannot be attributed to spin alone, because V3 also has half the radial cell size of V1 and V2. This decay does not affect the BZ test itself: the power follows $\PBZ[\Phi(t)]$ at every time (Figure~\ref{fig:bz_time}, right). It is, however, a property of the numerical scheme that matters for the jet models, where flux accumulates against an equatorial current sheet. With 256 cells in $\theta$ the sheet is resolved by two to three cells (Figure~\ref{fig:bz_angular}). Test V5 (Section~\ref{sec:t_michel_b}) measures the same decay in an accreting, weakly magnetized flow; how $\tau_\Phi$ scales with the $\theta$ resolution is not tested here.

\subsubsection{Divergence constraint and floor activity}\label{sec:t_bz_div}

The code checks the maximum relative divergence $|\nabla\cdot B|\Delta x/|B|$ on every progress line. It is $1.6$--$1.8\times10^{-14}$ after the first step in all three runs. In V3 it grows linearly, by $4\times10^{-18}$ per step, to $7.9\times10^{-14}$ at $t=70\,M$, the accumulation of round-off over $1.5\times10^4$ steps. For V1 and V2 we quote the corner divergence written with the snapshots, a different diagnostic that exceeds the progress-line value by a factor of about five in V3 (where it reaches $3.9\times10^{-13}$). It stays below $6.3\times10^{-14}$ (V1) and $4.7\times10^{-14}$ (V2) until $t=70\,M$, including the axis cells.

In V3 the primitive recovery never fails. The entropy inversion is used in $3.5\times10^4$ cell-steps in the first $10\,M$ and in at most 87 per $10\,M$ interval after $t=20\,M$, and the Lorentz-factor cap never acts.

The magnetization ceiling is active throughout the magnetosphere ($\sigma\approx100$; Figure~\ref{fig:bz_maps}). In $r<2$ it adds mass at a rate that exceeds the accretion rate through the horizon, so that the inflow at late times consists mostly of floor material. The mass is added at rest in the normal-observer frame and carries no momentum in that frame. Floors, ceilings and the entropy fallback together remove energy. Table~\ref{tab:bzresults} lists the net rate in the band $2\le r<10$, which lies entirely outside the horizon. Not counting the rest mass of the added gas, it amounts to 0.5, 2.9 and 0.3 times $\PEM$ in V1, V2 and V3. The removal does not scale with $\OmH^2$ as the jet power does, which is why it is largest relative to $\PEM$ for the slowly rotating hole and smallest for the fastest one. All cells with $\Theta>5$ between $\rp$ and $r=10$ lie within $1.8^\circ$ (V1, V2) and $2.5^\circ$ (V3) of the equator, close to the temperature ceiling $\Theta_{\max}=10$. The energy is therefore most likely removed in the reconnecting current sheet, where magnetic energy is dissipated into heat. That the Poynting flux remains constant with radius (Figure~\ref{fig:bz_radial}) shows that this removal does not drain the jet field lines. A bookkeeping that separates the sheet from the rest of the magnetosphere would make this statement quantitative.

\subsubsection{Summary of the monopole tests}\label{sec:t_bz_summary}

For all three spins, $a=0.5$, 0.9 and 0.99, the code produces a stationary magnetosphere whose Poynting power is constant in radius, continuous through the horizon, and within 2--6\% of the Blandford--Znajek power with the high-spin correction of \citet{Tchekhovskoy:2009ba} (Table~\ref{tab:bzresults}). The field lines rotate at close to half the angular velocity of the horizon. The agreement holds equally well at all three spins, so the code captures the spin dependence of black-hole energy extraction from slow to nearly maximal rotation, in the magnetically dominated regime where the jets of the science runs are launched.

Comparing the three runs also separates what depends on spin from what depends on the numerics. The quantities fixed by the physics of the magnetosphere follow the expected spin dependence. The power scales with $\Phi^2\OmH^2 f(\OmH)$, the field-line angular velocity stays within 10\% of $\OmH/2$ (0.50, 0.53 and 0.55 for $a=0.5$, 0.9 and 0.99), and the angular distribution of the Poynting flux broadens from $\sin^3\theta$ towards the poles as the spin increases. The quantities set by the numerics are the same in all three runs: the divergence of the field stays at round-off, the current sheet is two to three cells wide, and the horizon flux decays on a time-scale of 50--80~$M$ through numerical reconnection. The ratio $\PEM/\PBZ$ itself does not depend on this decay, because the power always follows the flux that remains.

\begin{table*}
\centering
\caption{Results of the BZ monopole tests. $\langle\PEM/\PBZ\rangle$: mean (range) over $1.1\rp\le r\le10\,M$ and $t\ge40\,M$; the next line gives the mean over $1.1\rp\le r\le5\,M$ with the full and the leading-order ($f=1$) BZ formula. $\OmF$: median over $\theta$ at $r=1.1\rp$. $\tau_\Phi$: e-folding time of the horizon flux. $\dot E_{\rm fl}$: net energy change by floors in $2\le r<10$ for $40\le t\le70\,M$, without the rest mass of the added gas (negative: removed). Divergence: largest value at $t\le70\,M$; for V1 and V2 from the snapshot diagnostic ($^\ast$, see Section~\ref{sec:t_bz_div}), for V3 from the progress lines of the run. $\Phi_0$ in code units.}
\label{tab:bzresults}
\setlength{\tabcolsep}{8pt}
\begin{tabular}{lccc}
\toprule
 & V2 & V1 & V3\\
\midrule
$a$ & 0.5 & 0.9 & 0.99\\
$\rp$ & 1.866 & 1.436 & 1.141\\
$\OmH$ & 0.134 & 0.313 & 0.434\\
$f(\OmH)$ & 1.022 & 1.047 & 0.934\\
$r_{\min}$; $N_r$ & 1.31; 1024 & 1.0; 1024 & 0.9; 2048\\
cells inside $\rp$ & 5.8 & 4.5 & 5.0\\
$\Phi_0$ & 0.887 & 0.816 & 0.807\\
$\langle\PEM/\PBZ\rangle$ & 0.96 (0.93--0.97) & 0.94 (0.90--0.97) & 0.95 (0.84--0.99)\\
$r\le5$: full / $f=1$ & 0.958 / 0.979 & 0.954 / 0.998 & 0.975 / 0.910\\
$\OmF/\OmH$ & 0.496 & 0.53 & 0.55\\
$\tau_\Phi/M$ & 53 & 63 & 76\\
$\dot E_{\rm fl}/\PEM$ & $-2.9$ & $-0.5$ & $-0.3$\\
$\max|\nabla\cdot B|\Delta x/|B|$ & $4.7\times10^{-14\,\ast}$ & $6.3\times10^{-14\,\ast}$ & $7.9\times10^{-14}$\\
last snapshot used$/M$ & 70 & 70 & 70\\
\bottomrule
\end{tabular}
\end{table*}

\subsection{Michel accretion and convergence order}\label{sec:t_michel}

\subsubsection{Set-up and expected solution}

The Michel solution \citep{Michel:1972oeq} describes steady, spherical, adiabatic accretion onto a Schwarzschild black hole through a sonic point. It is a standard test of the hydrodynamics, the geometric source terms and the transonic flow in GR codes \citep[e.g.][]{Hawley:1984,Gammie:2003rj,Porth:2016rfi}. For $\Gamma=4/3$ and sonic radius $r_c=8$, the solution has $\rho=1$, $c_s=0.2274$ and $u^r=-6.972\times10^{-3}$ at $r=100$, and $\Mdot=876.13$. In KS coordinates $u^r$ and $\rho(r)$ are the same as in Schwarzschild coordinates, because the two coordinate systems share $r$. The grid starts with the state of the solution at $r_{\max}$ ($\rho=1$, $\Theta=4.592\times10^{-2}$), falling in at $u^r=-6.972\times10^{-3}$ ($v_{\rm in}=7.041\times10^{-3}$) for $r\ge3$ and at rest at smaller radii. The same unmagnetized state is injected at all $\theta$. The flow relaxes to the steady solution through damped sound waves (one sound crossing of the grid takes $\approx400\,M$). The error is therefore measured from time averages over $2000\le t\le3000$. The pass criteria are an $L_1$ error of $\rho$ and $u^r$ below 1--2\% on $2\le r\le90$, a flat $\Mdot(r)$ equal to the analytic value, and an error that decreases with resolution. We expect second order in smooth parts of the flow and lower order near the sonic point.

The analytic solution is obtained by solving the Bernoulli equation $h^2(1-2/r+u^2)={\rm const}$ together with $\rho u r^2={\rm const}$ for a polytrope, on the subsonic branch outside $r_c$ and the supersonic branch inside it, normalized to $\rho=1$ at $r=100$. It reproduces the boundary state above and $\Mdot=876.128$.

\subsubsection{Results at the lowest resolution (V4a)}

V4a ($512\times256$ cells, $\Delta r=0.193$) was run to $t=3000$. At no time in the run did a density, pressure, entropy, magnetization, temperature or Lorentz-factor floor act, and the primitive recovery never failed or fell back on the entropy inversion. The solution is therefore the unassisted result of the scheme.

Figure~\ref{fig:michel} (right) shows how the flow relaxes. The $L_1$ errors of $\rho$ and $u^r$ on $2\le r\le90$ fall by more than three orders of magnitude. The oscillations superposed on the decay are sound waves that cross the domain while the initial state adjusts. After $t\approx2000$ the instantaneous errors are below $10^{-3}$ for $\rho$ and a few times $10^{-3}$ for $u^r$. Averaged over $2000\le t\le3000$, the numerical profiles lie on top of the analytic solution, as do those of V4b shown in Figure~\ref{fig:michel} (left), with
\begin{equation}
L_1(\rho)=4.3\times10^{-4},\quad L_1(u^r)=7.9\times10^{-4},
\end{equation}
on $2\le r\le90$, i.e.\ 20--40 times below the pass criterion of Table~\ref{tab:tests}.

The radial distribution of the error (Figure~\ref{fig:michel}, middle) shows where the scheme is least accurate. For $10\le r\le90$ the density error stays below $0.05$\%, and the flow passes through the sonic point at $r_c=8$ without any visible feature. The density error grows towards the hole, to 0.4\% at $r=3$ and 0.9\% in the first cell outside the horizon. This is where the profile is steepest and is resolved by the fewest cells at this resolution. The velocity error is below 0.05\% between $\rp$ and $r=50$ and grows to $-0.3$\% in the outer 20~$M$, next to the absorbing layer and the injection boundary. The mass accretion rate is constant to within 0.03\% between $r=10$ and $50$, and within 0.3\% out to $r=90$. Its value at $r=10$, $\Mdot=876.1$, equals the analytic value to $10^{-4}$. Towards the horizon it rises by 0.8\%, following the density error.

Inside the horizon the errors are larger, reaching 9\% in the cell next to the inner boundary. At this resolution the grid has only three cells inside $\rp$. These cells cannot influence the exterior, and the science runs have about four or more (Section~\ref{sec:grid}). The flow also stays spherical: for $r>3$ the density varies across $\theta$ by at most $1.2\times10^{-5}$ of its angular mean, away from the axis. The largest deviation, $1.8\times10^{-3}$, occurs in the cells next to the axis inside the horizon. This confirms that the $\theta$-fluxes, the $\theta$-source terms and the axis treatment do not disturb a flow that has no $\theta$-dependence.

The errors of V4a are concentrated where the solution is steepest, which is where they should decrease fastest with resolution.

\subsubsection{Double resolution (V4b) and order of convergence}

\begin{figure*}
\centering
\includegraphics[width=\textwidth]{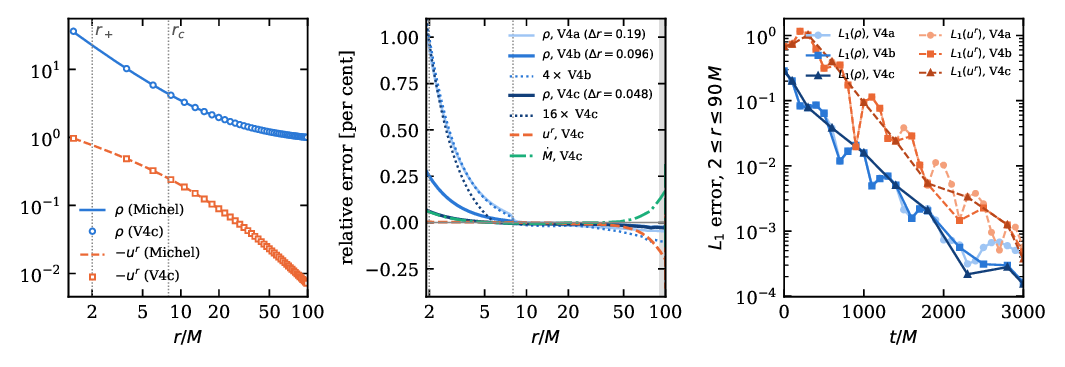}
\caption{Michel accretion onto a Schwarzschild hole, runs V4a ($512\times256$), V4b ($1024\times256$) and V4c ($2048\times256$), all at $t=3000\,M$. Left: angle-averaged density and radial four-velocity of V4c (symbols; every 48th cell), compared with the analytic solution (lines). Dotted lines mark the horizon $r_+$ and the sonic radius $r_c$. Middle: relative error of $\rho$ for the three resolutions, and of $u^r$ and $\Mdot$ for V4c. The dotted curves are four times the V4b and sixteen times the V4c density error (shown for $r\le6\,M$); near the hole they lie on the V4a error, as expected for second-order convergence. The gray band is the absorbing layer. Right: $L_1$ errors on $2\le r\le90\,M$ against time.}
\label{fig:michel}
\end{figure*}

V4b ($1024\times256$ cells, $\Delta r=0.096$) is identical to V4a except for the radial cell size, and it was also run to $t=3000$. As in V4a, no floor or cap acted at any time and the primitive recovery never failed or fell back on the entropy inversion. It relaxes through the same sequence of decaying oscillations (Figure~\ref{fig:michel}, right), and at $t=3000$ its errors on $2\le r\le90$ are $L_1(\rho)=1.6\times10^{-4}$ and $L_1(u^r)=4.7\times10^{-4}$. To compare the two runs we use the snapshots at $t=2200$, 2500, 2800 and 3000, which exist for both. Averaged over these, V4b has $L_1(\rho)=1.3\times10^{-4}$ and $L_1(u^r)=3.2\times10^{-4}$, against $3.9\times10^{-4}$ and $3.7\times10^{-4}$ for V4a.

How fast the error decreases depends on where it is measured, and Figure~\ref{fig:michel} (middle) shows why. Near the hole, where the profile is steep and the truncation error of the scheme dominates, the error falls by a factor of four. On $2\le r\le10$ the convergence order $p=\log_2(E_{\rm V4a}/E_{\rm V4b})$ is 1.96 for $\rho$ and 1.86 for $u^r$ at $t=3000$; it is 1.77 and 1.64 when averaged over the four snapshots, which still contain part of the oscillations. Locally, the density error at $2.1\le r\le5$ decreases by factors of 3.6--4.2 ($p=1.9$--2.1), so that the V4b error multiplied by four lies on the V4a error. This is the second order expected for piecewise-linear reconstruction with second-order time integration. The excess of the accretion rate at the horizon falls from 0.81 to 0.23\% ($p\approx1.8$). In the outer part of the grid the error is no longer set by truncation. The velocity error next to the absorbing layer ($-0.17$\% at $r=90$ at $t=3000$) is the same in both runs, i.e.\ it does not depend on resolution. It comes from the outer boundary and the absorbing layer, and it sets the floor of the global $L_1(u^r)$, which therefore hardly changes between the two runs. The density in the outer region converges at $p\approx1.2$--1.5.

The conserved fluxes are also more accurate. At $r\approx12$ the accretion rate is $\Mdot=876.09$, equal to the analytic value to $5\times10^{-5}$, and the energy accreted per unit rest mass is $\Edot/\Mdot=1.171806$, equal to the Bernoulli constant $-hu_t=1.171804$ to $2\times10^{-6}$. The angular-momentum flux is zero to round-off.

\begin{table*}
\centering
\caption{Results of the Michel tests at $t=3000\,M$. $L_1$ errors relative to the analytic solution on the whole grid ($2\le r\le90\,M$) and near the hole ($2\le r\le10\,M$). $\max|\delta\rho/\rho|$: largest density error outside the horizon (in the first cell). $p$: convergence order on $2\le r\le10\,M$ from the run with half the resolution. V5 includes a split-monopole field. Floors, fallbacks: interventions of the floors and the entropy inversion.}
\label{tab:michelresults}
\setlength{\tabcolsep}{9pt}
\begin{tabular}{lcccc}
\toprule
 & V4a & V4b & V4c & V5\\
\midrule
$N_r\times N_\theta$ & $512\times256$ & $1024\times256$ & $2048\times256$ & $1024\times256$\\
$\Delta r/M$ & 0.193 & 0.096 & 0.048 & 0.096\\
$L_1(\rho)$, $2\le r\le90$ & $4.3\times10^{-4}$ & $1.6\times10^{-4}$ & $1.5\times10^{-4}$ & $1.6\times10^{-4}$\\
$L_1(u^r)$, $2\le r\le90$ & $5.6\times10^{-4}$ & $4.7\times10^{-4}$ & $3.7\times10^{-4}$ & $4.7\times10^{-4}$\\
$L_1(\rho)$, $2\le r\le10$ & $1.7\times10^{-3}$ & $4.3\times10^{-4}$ & $9.7\times10^{-5}$ & $4.3\times10^{-4}$\\
$L_1(u^r)$, $2\le r\le10$ & $2.8\times10^{-4}$ & $7.7\times10^{-5}$ & $1.8\times10^{-5}$ & $8.3\times10^{-5}$\\
$\max|\delta\rho/\rho|$, $r\ge\rp$ & $8.7\times10^{-3}$ & $2.4\times10^{-3}$ & $6.0\times10^{-4}$ & $2.5\times10^{-3}$\\
$p$ ($\rho$ / $u^r$) & -- & 1.96 / 1.86 & 2.15 / 2.11 & --\\
$\Mdot(10\,M)/\Mdot_{\rm Michel}$ & 1.0000 & 1.0000 & 0.9999 & 1.0000\\
$\Mdot(\rp)/\Mdot_{\rm Michel}$ & 1.008 & 1.002 & 1.0006 & 1.002\\
Floors, fallbacks & none & none & none & $t<200\,M$\\
\bottomrule
\end{tabular}
\end{table*}

\subsubsection{Quadruple resolution (V4c): the second order holds}\label{sec:t_v4c}

V4c ($2048\times256$ cells, $\Delta r=0.048$) completes the sequence. It is again identical to V4a except for the radial cell size, and it was run to $t=3000$. Its log and floor bookkeeping show the same clean behavior as the two coarser runs: no floor, entropy floor or cap acted at any time, the primitive recovery never failed or fell back on the entropy inversion, and no mass or energy was added. The flow relaxes through the same decaying oscillations (Figure~\ref{fig:michel}, right): $L_1(u^r)$ falls from $9.4\times10^{-2}$ at $t=1000$ to $5.4\times10^{-3}$ at $t=1800$ and $3.7\times10^{-4}$ at $t=3000$. Because the snapshots of V4c are written at different times from those of V4b, we compare the three runs at $t=3000$, the end of all of them (Table~\ref{tab:michelresults}).

Near the hole the error falls by a factor of four at each doubling of the resolution. On $2\le r\le10$, $L_1(\rho)$ decreases from $1.7\times10^{-3}$ (V4a) to $4.3\times10^{-4}$ (V4b) and $9.7\times10^{-5}$ (V4c), and $L_1(u^r)$ from $2.8\times10^{-4}$ to $7.7\times10^{-5}$ and $1.8\times10^{-5}$. The convergence order between V4b and V4c is $p=2.15$ for $\rho$ and 2.11 for $u^r$, compared with 1.96 and 1.86 between V4a and V4b. Averaged over the snapshots at $t=2800$ and 3000, the orders are 1.75 and 2.02. Locally, the density error at $2.1\le r\le3$ falls from V4b to V4c with $p=2.1$--2.2, and the error in the first cell outside the horizon drops from 0.87\% (V4a) to 0.24 (V4b) and 0.06\% (V4c), i.e.\ by factors of 3.6 and 4.0. The excess of the accretion rate at the horizon behaves in the same way: 0.81, 0.23 and 0.06\%. Sixteen times the V4c density error lies on the V4a error for $r\lesssim3\,M$ (Figure~\ref{fig:michel}, middle). The scheme is therefore second-order accurate in the region where the flow becomes transonic and crosses the horizon, and it stays so down to cells of $0.05\,M$.

Beyond $r\approx10\,M$ the errors stop decreasing after V4b. On $10\le r\le90$, $L_1(\rho)$ is $3.1\times10^{-4}$, $1.4\times10^{-4}$ and $1.6\times10^{-4}$, and the velocity error at $r=90$ is $-0.19$, $-0.17$ and $-0.15$\% in V4a, V4b and V4c. As concluded from V4b, these errors come from the outer boundary and the absorbing layer, not from the truncation error, and they set the floor of the global $L_1$ errors: $L_1(\rho)$ on the whole grid is $1.6\times10^{-4}$ in V4b and $1.5\times10^{-4}$ in V4c. A further increase of the resolution would improve the solution only near the hole.

The conserved fluxes confirm this picture. Averaged over $2000\le t\le3000$, the energy accreted per unit rest mass in V4c is $\Edot/\Mdot=1.171817$ at $r\approx6$, 1.171808 at $r\approx12$ and 1.171803 at $r\approx30$, equal to the Bernoulli constant 1.171804 to $1.3\times10^{-5}$; at $r\approx6$ the deviation is a factor of 3.4 smaller than in V4b (1.171848). The accretion rate at $r\approx12$ is 876.15, equal to the analytic value to $2\times10^{-5}$, and it fluctuates in time by $5\times10^{-4}$, as in V4b.

\subsection{Magnetized Michel flow: numerical resistivity}\label{sec:t_michel_b}

\subsubsection{Set-up}

A split-monopole field exerts no force on a radial, non-rotating flow onto a Schwarzschild hole. Test V5 therefore adds such a field to V4b, with $\beta_{\rm BH}=0.1$ at $r_{\min}$ ($p_0=0.04592$; $B_m=1.878$, $\Phi_0=11.80$). The density and velocity must remain those of the hydrodynamic solution. The decay of the hemispheric flux $\pi\int|\mathcal{B}^r|\,\dd\theta$ then isolates the numerical reconnection at the equatorial current sheet, now in the presence of accretion, as in the science runs.

\subsubsection{Results (V5)}

\begin{figure*}
\centering
\includegraphics[width=\textwidth]{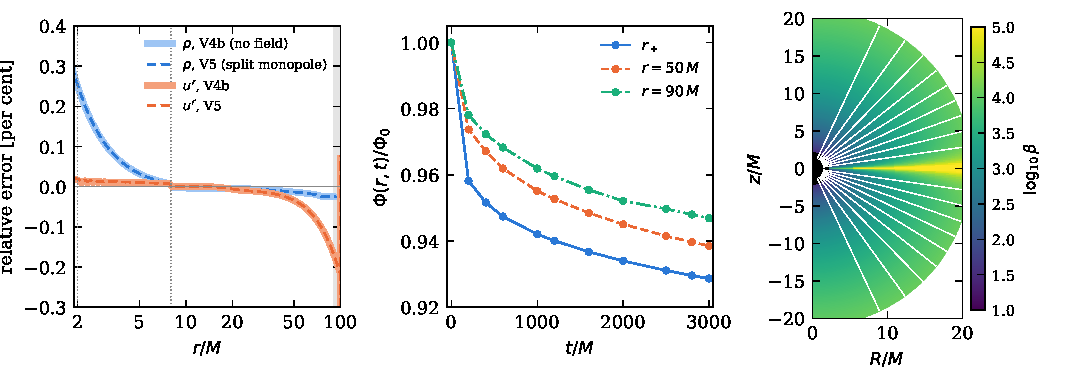}
\caption{Magnetized Michel flow, run V5 ($1024\times256$, $a=0$, split monopole). Left: relative errors of the angle-averaged $\rho$ and $u^r$ at $t=3000\,M$ for V5 (dashed) and for the unmagnetized V4b on the same grid (thick, light); the two coincide to $3\times10^{-5}$. The gray band is the absorbing layer. Middle: hemispheric magnetic flux through spheres at $r=\rp$, $50\,M$ and $90\,M$, normalized to its initial value. Right: $\log_{10}\beta$ and poloidal field lines (white) at $t=3000\,M$; the field stays radial and the equatorial current sheet appears as the band of high $\beta$.}
\label{fig:v5}
\end{figure*}

V5 ($1024\times256$ cells, $\Delta r=0.096$) was run to $t=3000$. The value $\beta_{\rm BH}=0.1$ refers to the pressure of the injected gas. Once the Michel flow is established, the gas pressure near the hole is much higher, and the field becomes dynamically weak. For $t\ge2000$ the plasma beta is $\beta\approx30$ at the horizon, 70 at $r=3$ and $10^3$ at $r=10$, with $\sigma\lesssim3\times10^{-3}$ (Figure~\ref{fig:v5}, right). The test therefore checks that a passive radial field, with an equatorial current sheet, is carried by the flow without disturbing it, and it measures how fast the sheet dissipates the flux in this regime.

\emph{Flow.} Averaged over $2000\le t\le3000$, the errors on $2\le r\le90$ are $L_1(\rho)=2.8\times10^{-4}$ and $L_1(u^r)=2.4\times10^{-3}$; at $t=3000$ alone they are $1.6\times10^{-4}$ and $4.7\times10^{-4}$. The flow relaxes more slowly than in V4a ($L_1(u^r)=1.0\times10^{-2}$ at $t=2000$), so the time average still contains part of the transient. This shows mainly in $u^r$ in the outer part of the grid, where the time-averaged error reaches $-0.6$\% at $r=90$. Near the hole the errors are about four times smaller than in V4a. In the first cell outside the horizon the density error is 0.24\% (V4a: 0.87\%), at $r=3$ it is 0.10\% (0.40\%), and the accretion rate exceeds the analytic value by 0.22\% (0.81\%). The direct comparison is with V4b, which has the same grid and no field. At $t=3000$ the density and velocity of V5 and V4b differ by at most $3\times10^{-5}$ anywhere in $2\le r\le90$, and the two curves coincide in Figure~\ref{fig:v5} (left). The split monopole therefore exerts no measurable force on the flow, as required, and V5 shares the second-order accuracy of V4b near the hole.

\emph{Conservation.} The accretion rate is $\Mdot(10)=876.15$, equal to the analytic value to $2\times10^{-5}$, and is constant to 0.2\% between $r=10$ and 50. The energy accreted per unit rest mass, $\Edot/\Mdot$, equals the Bernoulli constant of the solution, $-hu_t=1.17180$, to $2\times10^{-5}$ for $10\le r\le90$ and to $2\times10^{-4}$ at $r=3$. The angular-momentum flux is zero to round-off at all diagnostic radii.

\emph{Field geometry.} With $a=0$ and no rotation, no toroidal field may develop, and $B^\phi$ indeed remains zero to machine precision. Away from the current sheet ($|\theta-90^\circ|>3^\circ$), $|B^\theta|/|B^r|\le0.04$ for $2\le r\le90$, so the field stays radial. The current sheet barely perturbs the flow: the density in the sheet exceeds that of its surroundings by 0.8\% at $r=3$ and 0.05\% at $r=10$, and the density varies across $\theta$ by at most 0.5\% outside the sheet. The relative divergence $|\nabla\cdot B|\Delta x/|B|$ on the progress lines of the code grows linearly, by $2\times10^{-18}$ per step, from $9.8\times10^{-15}$ after the first step to $5.7\times10^{-13}$ at $t=2800\,M$ ($2.7\times10^5$ steps).

\emph{Floors and fallbacks.} While the flow adjusts to the field during the first $200\,M$, the entropy floor ($p\ge0.5\,s_\infty\rho^\Gamma$, with $s_\infty$ the entropy of the injected gas) raises the pressure in $5.4\times10^5$ cell-steps, and the entropy inversion is used in $3.8\times10^5$ cell-steps. Neither acts again after $t=200\,M$. No density floor, cap or failed primitive recovery occurs at any time, and the floor bookkeeping records no added mass or energy.

\emph{Numerical resistivity.} The hemispheric flux through the horizon decreases by 4.2\% during the first $200\,M$, while the flow adjusts from the initial state (Figure~\ref{fig:v5}, middle). This is the same interval in which the entropy floor and inversion act. Afterwards it decays slowly, by 0.6--0.9\% per $1000\,M$ at all radii after $t\approx1000$, which corresponds to an e-folding time of order $10^5\,M$. This is three orders of magnitude longer than in the monopole tests (53--76~$M$; Section~\ref{sec:t_reconnection}). The difference reflects the magnetization. Reconnection in a current sheet proceeds at a fraction of the Alfv\'en speed, which is $v_A=[b^2/(\rho h+b^2)]^{1/2}\approx0.05$ at $r=3$ in V5, compared with $v_A\approx1$ in V1--V3 ($\sigma\approx100$). The flux is lost first near the hole: at fixed time $\Phi$ increases outwards, from $\PhiH$ to $\Phi(50)$ and $\Phi(90)$. Numerical resistivity is therefore significant mainly in magnetically dominated regions, such as the jet funnel. There the monopole tests give its rate, whereas in the accreting gas it is negligible over the duration of the science runs.

\subsection{Bondi inflow onto a Kerr black hole}\label{sec:t_bondi}

\subsubsection{Set-up and expected behavior}

For $a=0.9$ (V6, hydrodynamics) there is no closed-form solution with the outer state used here. However, a steady flow must have $\Mdot$, $\Edot$ and $\Ldot$ independent of $r$. In a stationary, axisymmetric metric the energy per unit rest mass, $-hu_t$, is conserved along streamlines, so $\Edot/\Mdot$ must equal the Bernoulli constant of the injected gas, $\mathcal{B}=1.171804$, the same as in the Michel tests. Because the injected gas has $u_\phi=0$ and $S_{S_\phi}\equiv0$, the flow should also carry no angular momentum, $\Ldot=0$. The flow must also remain symmetric about the equator. This tests the full KS metric, the frame-dragging terms and the shift correction at the boundary.

\subsubsection{Results (V6)}

V6 ($1024\times256$ cells, $r_{\min}=1.0$) was run to $t=3000$. Snapshots were written every $500\,M$, and we average over those at $t=2000$, 2500 and 3000. The diagnostics at fixed radii are written every few steps and show that the flow is steady: over $2000\le t\le3000$ the accretion rate at $r\approx12$ fluctuates by only $5\times10^{-4}$ of its mean. As in V4a and V4b, no floor, entropy floor or cap acted at any time, and the primitive recovery never failed or fell back on the entropy inversion, although the cells inside the horizon are evolved in the full Kerr metric with $a=0.9$.

\begin{figure*}
\centering
\includegraphics[width=\textwidth]{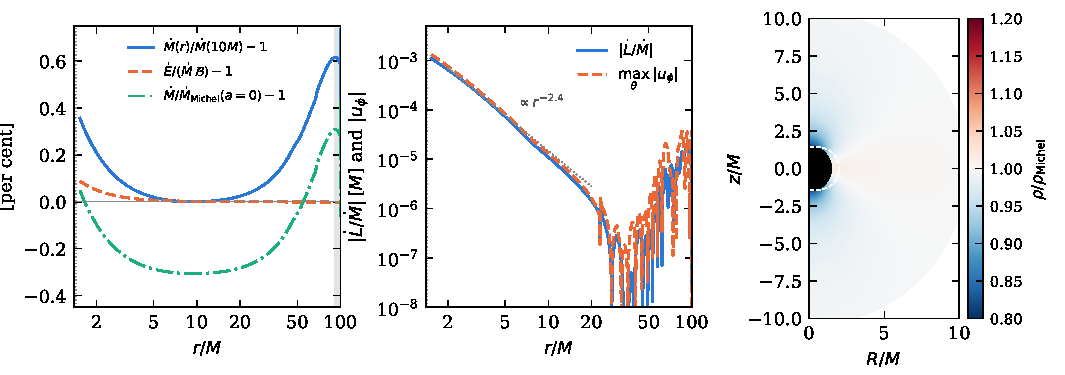}
\caption{Bondi inflow onto a Kerr black hole with $a=0.9$, run V6 ($1024\times256$), averaged over the snapshots at $t=2000$--$3000\,M$. Left: accretion rate relative to its value at $r=10\,M$; energy accreted per unit rest mass relative to the Bernoulli constant $\mathcal{B}$; and accretion rate relative to the Michel rate for $a=0$ with the same outer state. The gray band is the absorbing layer. Middle: specific angular momentum of the accreted gas, $|\dot L/\dot M|$, and the largest $|u_\phi|$ on each sphere, at $t=3000\,M$. Right: density relative to the spherical Michel solution at $t=3000\,M$; the black disk is the horizon and the dashed curve the ergosphere.}
\label{fig:v6}
\end{figure*}

\emph{Mass and energy.} The accretion rate at $r=10$ is $\Mdot=873.4$, 0.31\% below the Michel rate for a non-rotating hole with the same outer state (Figure~\ref{fig:v6}, left). The rate is set near the sonic point at $r_c\approx8$, where the effect of the spin is small. Between $r=2$ and 50, $\Mdot(r)$ is constant to 0.3\%. It rises to 0.6\% in the outer 20~$M$, where the flow still carries residual oscillations (at $r=30$ the rate fluctuates by 0.1\% over $2000\le t\le3000$). The energy flux follows the conservation law closely: $\Edot/\Mdot$ equals $\mathcal{B}$ to $1.6\times10^{-5}$ for $10\le r\le90$. Towards the hole the difference grows to $5\times10^{-4}$ at $r=2$ and $9\times10^{-4}$ in the first cell outside the horizon.

\emph{Angular momentum.} The angular-momentum flux is not zero to round-off. It is steady in time but depends on radius, and corresponds to a specific angular momentum of the accreted gas of $\Ldot/\Mdot=-1.1\times10^{-3}\,M$ in the first cell outside the horizon, $-6\times10^{-4}\,M$ at $r=2$, $-1\times10^{-5}\,M$ at $r=10$ and below $10^{-6}\,M$ beyond $r=20$ (Figure~\ref{fig:v6}, middle). It follows the azimuthal velocity that the gas acquires near the equator, $|u_\phi|\le1.5\times10^{-3}$, which is negative (counter-rotating), decreases as $r^{-2.4}$, and vanishes on the axis.  No source term acts on $S_\phi$; $\dot L$ is computed from the cell-centered primitive variables, and its radial variation reflects the truncation error of this diagnostic. In KS coordinates $\gamma_{r\phi}\ne0$, so zero angular momentum ($u_\phi=0$) requires a non-zero contravariant $v^\phi$ that exactly compensates $v^r$, and separately reconstructed velocity components do not preserve this balance exactly. The effect is largest where frame dragging is strongest. For comparison, the specific angular momentum $\ell=-u_\phi/u_t$ of a circular orbit at the innermost stable orbit of an $a=0.9$ hole is $\ell_{\rm ISCO}\approx2.49\,M$ ($u_\phi\approx2.10\,M$), so the spurious angular momentum is $4\times10^{-4}$ of that of a rotating inflow. It is therefore negligible for P10--P12, whose supply carries $\ell=1.0$--2.3. V4b, with $a=0$, has $\Ldot=0$ exactly.

\emph{Effect of the spin on the flow.} Near the hole the flow is no longer spherical (Figure~\ref{fig:v6}, right). At the horizon the density on the equator exceeds the Michel value by 1.8\%, and the density at the poles is 19\% below it. The ratio of equatorial to polar density is 1.26 at the horizon, 1.14 at $r=2$, 1.07 at $r=3$ and 1.006 at $r=10$. The flow remains exactly symmetric about the equator: $\rho$ is symmetric to round-off, and $v^\theta$ is antisymmetric to $2\times10^{-9}$ of its maximum.

\subsection{A Kerr black hole in a uniform magnetic field: the Wald problem}\label{sec:t_wald}

The monopole tests (V1--V3) prescribe the field geometry that maximizes the Blandford--Znajek power. In nature, and in the jet models of Section~\ref{sec:setup}, the field that reaches the hole is brought in from large distances and has no reason to be radial. The Wald tests W1--W4 check how the code handles such a field. A Kerr hole is placed in a field that is uniform at infinity and aligned with the spin axis. The hole has to bend the field lines, twist them and pull them through the horizon by itself. This is the classical problem of \citet{Wald:1974np} in vacuum and of \citet{Komissarov:2005wj} and \citet{Komissarov:2007rc} in a conducting magnetosphere.

\subsubsection{Set-up and expected behavior}\label{sec:t_wald_setup}

The vacuum solution of \citet{Wald:1974np} for a field $B_0$ that is uniform at infinity is $A_\mu=\tfrac12B_0\,(g_{\mu\phi}+2a\,g_{\mu t})$. In Kerr--Schild coordinates its $\phi$ component is
\begin{equation}
A_\phi=\frac{B_0}{2}\,\sin^2\theta\left[r^2+a^2-\frac{2Ma^2r\,(1+\cos^2\theta)}{\Sigma}\right],
\label{eq:wald}
\end{equation}
and its $r$ component, $A_r=\tfrac12B_0a\left[2z-(1+z)\sin^2\theta\right]$, gives a toroidal field $\sg B^\phi=-\partial_\theta A_r$ that exists only together with the vacuum electric field. We follow \citet{Komissarov:2005wj} and start from the poloidal part~(\ref{eq:wald}) alone. It is evaluated at the cell corners and differenced as in Section~\ref{sec:ct}, so that $\nabla\cdot\mathbf{B}=0$ to round-off from the start. The toroidal field is then built up by the rotation of the hole. The vacuum toroidal field is strongest between the two horizons, where it reaches 45\% of $b^2$ for $a=0.99$. A tenuous plasma cannot hold it in balance there. In our transcription of the code (Section~\ref{sec:t_strategy}), including the toroidal part drove the cells inside the horizon to the caps on $W$ and $\Theta$ within $0.26\,M$ for $a\ge0.9$, where the primitive variables could no longer be recovered. With the poloidal part alone the same cells stay at $W\le2.8$ and $\Theta\le1$.

Because $A_\phi(\theta=0)=0$, the flux of the vacuum field through the upper half of the horizon is
\begin{align}
\Phi_{\rm W}&=2\pi A_\phi(\rp,\pi/2)
=\pi B_0\rp^2\left(1-\frac{a^4}{\rp^4}\right)\nonumber\\
&=4\pi B_0M^2\sqrt{1-a^2/M^2},
\label{eq:PhiW}
\end{align}
in the normalization of Equation~(\ref{eq:Phi}). It vanishes for $a\to M$: the vacuum field is expelled from an extreme hole, the black-hole ``Meissner effect'' \citep{Komissarov:2007rc}. $A_\phi$ carries all of the flux, so $\Phi_{\rm W}$ is the same whether or not the toroidal part is included.

The field is placed in a magnetically dominated plasma with $\rho=b^2/40$ and $p=0.2\rho$, the plasma of \citet{Komissarov:2005wj} ($\rho=0.05\,p_m$, $p=0.01\,p_m$, $p_m=b^2/2$), with $B_0=1$. Gas at rest with respect to the normal observer falls inward in KS coordinates with $u^r\simeq-\beta^r$ ($-0.02$ at $r=100\,M$) and would drag the field with it. The atmosphere is therefore started static, $u^r=0$, for $r\gtrsim20\,M$, and at rest with respect to the normal observer nearer the hole. No gas is injected.

The outer boundary differs from that of Section~\ref{sec:outer}, because the field lines cross $r_{\max}$ obliquely at latitudes between 45 and $135^\circ$. The guard cells keep the Wald field~(\ref{eq:wald}). For that fixed field to be a steady ideal-MHD state, the electric field must vanish at the boundary face, so the gas there may move only along the field. The guard-cell velocity is set to $v^i=\beta^i/\alpha+w_\parallel^i$, where $w_\parallel^i$ is the component of $v^i-\beta^i/\alpha$ parallel to $B^i$, and $w_\parallel=0$ when it points inward. A test of the outer region alone in the Python transcription ($85\le r\le100$, $a=0$, to $t=16\,M$) gives $\Theta\le0.23$ and $W\le1.002$ in the last cells, and the field changes by less than 0.4\%. The cells inside the horizon are limited as in the jet models (Section~\ref{sec:setup_inner}). Next to the axis the cell-centered $B^\theta$ is made consistent with the axis condition (Section~\ref{sec:axis}), so the strong field that crosses the axis exerts no spurious force there. No absorbing layer is used in these runs. The floors are those of the monopole tests: $\rho\ge10^{-12}$, $10^{-3}\le\Theta\le10$ and $\sigma\le100$, with the mass added at rest in the normal-observer frame.

Table~\ref{tab:tests} lists the four runs with the other tests. They span the range from a static problem to the regime where the vacuum flux is almost expelled.
\begin{itemize}
\item W1 ($a=0$). The Wald field reduces to the uniform field $A_\phi=\tfrac12B_0r^2\sin^2\theta$. This is an exact static solution of the Schwarzschild problem, both in vacuum and in force-free electrodynamics. The field lines must stay where they are, and no power may flow out. The gas can only slide along the field lines, towards the equator and into the hole.
\item W2 and W3 ($a=0.5$ and 0.9, $M\OmH=0.134$ and 0.313). The hole drags the field lines threading the horizon and launches a Poynting flux along them. For a force-free magnetosphere one expects $\OmF\simeq\OmH/2$ on these lines, and a power close to Equation~(\ref{eq:PBZ}) evaluated with the measured flux $\PhiH$. W3 has the spin of the simulations of \citet{Komissarov:2005wj}. In those simulations the field lines are pulled towards the hole, the steady state has $\OmF\simeq0.5\,\OmH$ for $r<20\,M$, and energy is extracted by the Blandford--Znajek mechanism.
\item W4 ($a=0.99$, $M\OmH=0.434$). Here the vacuum flux is only 0.14 times that of a non-rotating hole. \citet{Komissarov:2007rc} showed that in a conducting magnetosphere this Meissner effect is absent: the field is pulled into the horizon and the jet power keeps growing with spin. The run must therefore give $\PhiH/\Phi_{\rm W}>1$.
\end{itemize}
The constant $\kappa$ in Equation~(\ref{eq:PBZ}) depends on the field geometry. Collimated field lines give values up to $\approx20$\% below the monopole value \citep{Tchekhovskoy:2009ba}. We quote $\PEM/\PBZ$ with the monopole $\kappa$, as in V1--V3, so values somewhat below unity are expected.

\subsubsection{Diagnostics and pass criteria}

For every snapshot we measure the horizon flux $\PhiH$ and compare it with $\Phi_{\rm W}$. We also measure the largest deviation of the flux function $\psi$ from its Wald value, $2\pi A_\phi$, and the Poynting power $\PEM$~(\ref{eq:PEM}) at $r=2\rp$, 5, 10 and $20\,M$. From these we form $\PEM/\PBZ$ with the measured $\PhiH$ and the ratio $\OmF/\OmH$ from Equation~(\ref{eq:OmF}). The pass criteria are:
\begin{itemize}
\item W1: away from the hole the field lines stay where they are, i.e. $\psi$ keeps its initial value to a small fraction of itself; no toroidal field and no rotation are generated ($B^\phi=0$, $\OmF=0$), and there is no outgoing Poynting flux; $\PhiH$ is measured against $\Phi_{\rm W}=4\pi B_0M^2$.
\item W2: $\PEM>0$ and independent of $r$; $\PEM$ close to $\PBZ$ with the measured $\PhiH$; $\OmF\approx\OmH/2$ on the field lines that thread the horizon.
\item W3: as W2, and $\OmF\simeq0.5\,\OmH$ for $r<20\,M$ as found by \citet{Komissarov:2005wj}.
\item W4: as W2, and $\PhiH/\Phi_{\rm W}>1$.
\end{itemize}
In all four runs, the relative divergence of $\mathbf{B}$ must stay at the round-off level ($\lesssim10^{-12}$), the primitive recovery must not fail, and the fluxes through the two hemispheres must agree.

\subsubsection{Results (W1--W4)}\label{sec:t_wald_results}

\begin{figure*}
\centering
\includegraphics[width=0.92\textwidth]{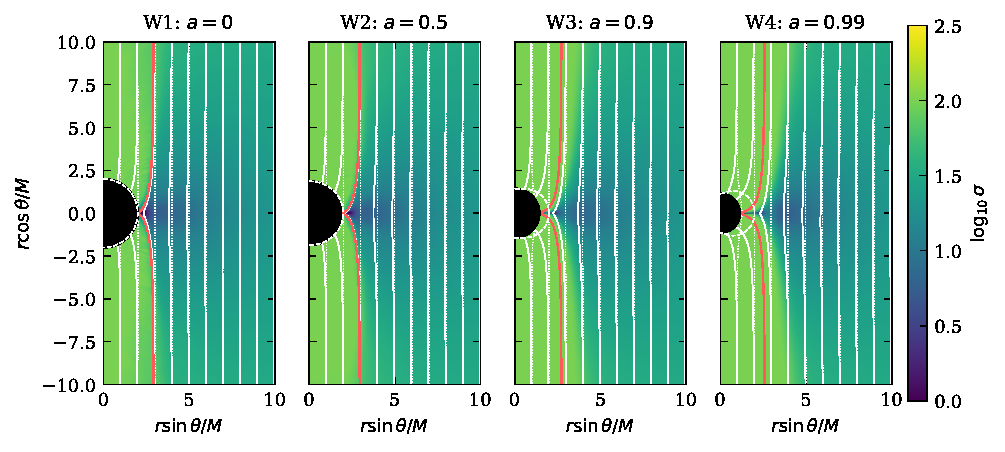}
\caption{Wald tests W1--W4 at $t=80\,M$: magnetization $\log_{10}\sigma$ with the poloidal field lines (contours of $\psi$ at $\pi R^2B_0$ for $R=1,\dots,11\,M$; solid white) and the same contours at $t=0$ (dotted white). The red curve is the last field line that threads the horizon, $\psi=\PhiH$. Black disk: horizon; dashed curve: ergosphere.}
\label{fig:wald_maps}
\end{figure*}

\begin{figure*}
\centering
\includegraphics[width=\textwidth]{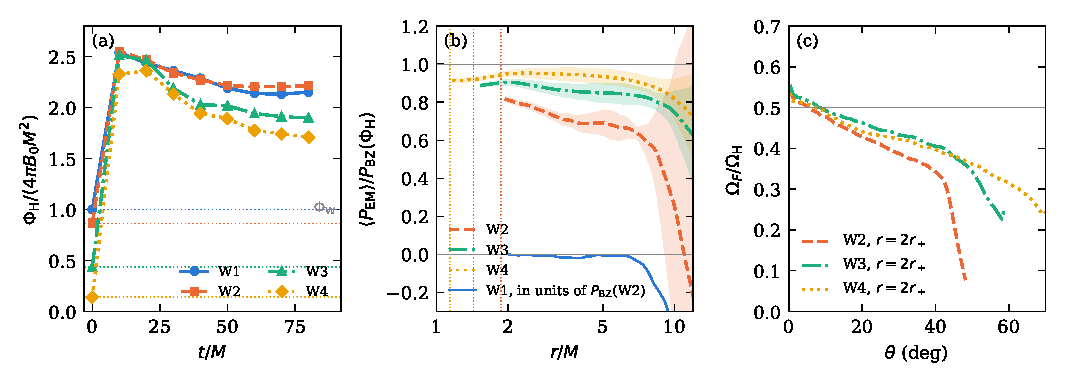}
\caption{Wald tests. (a) Horizon flux in units of $4\pi B_0M^2$ (the vacuum value for $a=0$); the dotted lines are the vacuum values $\Phi_{\rm W}$ for each spin. (b) Poynting power relative to the BZ power with the measured $\PhiH$, averaged over $t=60$--$80\,M$ (bands: standard deviation); W1 in units of $\PBZ$ of W2. The vertical dotted lines mark $\rp$. (c) Field-line angular velocity at $r=2\rp$ on the field lines that thread the horizon (northern hemisphere), averaged over $t=60$--$80\,M$.}
\label{fig:wald_diag}
\end{figure*}

All four runs were run to $t=80\,M$. Figure~\ref{fig:wald_maps} shows the field lines and the magnetization at the end of the runs, and Figure~\ref{fig:wald_diag} the horizon flux, the Poynting power and the field-line rotation. Table~\ref{tab:waldresults} lists averages over the snapshots at $t=60$, 70 and $80\,M$.

\paragraph*{Initial transient and horizon flux.} In all four runs the gas inside $r\approx20\,M$ starts at rest relative to the normal observer, and so falls inward in KS coordinates (Section~\ref{sec:t_wald_setup}). This velocity is not along the field, so the gas drags the field lines with it. During the first $10\,M$ the flux through the horizon rises to 2.3--2.5 times $4\pi B_0M^2$ for every spin (Figure~\ref{fig:wald_diag}a). It then relaxes. Between $t=60$ and $80\,M$ it changes by about 1\% in W1 and W2, by 2\% in W3 and by 4\% in W4. In W1 the final flux, $\PhiH=26.9$, equals the flux of the uniform field through a cylinder of radius $2.9\,M$ instead of the horizon radius $2\,M$. The red curves in Figure~\ref{fig:wald_maps} mark the last field line that threads the horizon. Far from the hole this line lies at a cylindrical radius of 2.6--$3.0\,M$ for all four spins. The excess flux is therefore set by the initial state, not by the spin.

Away from the hole the field does not move. On the field lines outside a cylindrical radius of $20\,M$, $\psi$ differs from its initial value by at most 0.3\% at $t=80\,M$ (median 0.1--0.16\%), and the four runs agree. However, the disturbance launched by the initial infall is still crossing the region $r\gtrsim6\,M$ at $t=80\,M$: the energy fluxes through $r=12$ and $30\,M$ still oscillate. We therefore compare with the expected solutions only for $r\le5\,M$. There the standard deviation of the Poynting power over the last three snapshots is below 10\%.

\paragraph*{W1: a static, non-rotating magnetosphere.} For $a=0$ the problem is symmetric under $\phi\to-\phi$. The code keeps $B^\phi=0$ and $u^\phi=0$, and hence $\OmF=0$, exactly: no toroidal field and no rotation are generated. The remaining Poynting power fluctuates about zero: averaged over $t=60$--$80\,M$ it is $-0.015\pm0.040$ at $r=2\rp$ and $-0.004\pm0.063$ at $5\,M$ (mean and standard deviation). This is the energy of the poloidal field carried by the inflow that is still relaxing. It is at most 12\% of the power of W2 at the same radii (Figure~\ref{fig:wald_diag}b). On the equator at $r=5\,M$, where the field is vertical and the gas can only move across it, $|u^r|$ has fallen to $7\times10^{-4}$. The gas no longer crosses the field lines there.

\paragraph*{W2--W4: Blandford--Znajek energy extraction.} A rotating hole twists the field lines that thread the horizon. At $r=1.2\rp$ the median of $|B^{\hat\phi}|/|B^{\hat p}|$ is 0.21 in W2, 0.75 in W3 and 1.8 in W4, and an outgoing Poynting flux runs along these lines. It grows with spin, from $\PEM=0.52$ (W2) to 2.8 (W3) and 4.3 (W4) at $r=2\rp$. Between $1.1\rp$ and $5\,M$ the time-averaged ratio $\PEM/\PBZ$, with $\PBZ$ evaluated with the measured $\PhiH$, lies between 0.69 and 0.81 for W2, between 0.85 and 0.90 for W3 and between 0.91 and 0.95 for W4 (Figure~\ref{fig:wald_diag}b). All values are below unity, as expected for the collimated geometry (Section~\ref{sec:t_wald_setup}). W3 and W4 lie within the expected range, and W2 somewhat below it. The ratio rises together with the magnetization near the hole, whose median between $\rp$ and $10\,M$ is 32, 62 and 85 in W2, W3 and W4. In W3 and W4 the total energy flux, electromagnetic plus fluid and without the rest mass, is constant between $\rp$ and $6\,M$ to 4 and 5\%, at 0.80--0.83 and 0.88--0.93~$\PBZ$. The slight change of $\PEM$ with radius is therefore an exchange with the gas. In W2 the jet power is four times smaller than in W3 ($\PBZ=0.75$ against 3.17), and the energy carried inward by the hot, still-relaxing inflow is comparable to it. This explains the lower and less flat ratio.

\paragraph*{Field-line rotation.} In a stationary, axisymmetric ideal-MHD flow $\OmF$ is constant along each field line. The median of $\OmF/\OmH$ over the field lines that thread the horizon, at $r=1.2\rp$, $2\rp$, 5 and $10\,M$, is 0.397--0.410 in W2, 0.434--0.444 in W3 and 0.414--0.434 in W4. It is conserved along the field lines to 3--5\%. $\OmF/\OmH$ falls with latitude (Figure~\ref{fig:wald_diag}c), from 0.53--0.56 on the axis to 0.33 at $40^\circ$ (W2) and 0.36--0.37 at $45^\circ$ (W3, W4), and further on the last field lines that reach the horizon near its equator. For $a=0.9$, \citet{Komissarov:2005wj} found $\OmF$ close to $\OmH/2$. Our value on the axis agrees with this; the median over the horizon is 12\% lower. The deficit costs little power, because $4\OmF(\OmH-\OmF)/\OmH^2=0.96$ for $\OmF=0.4\,\OmH$.

\paragraph*{Spin dependence of the horizon flux: no Meissner effect.} Relative to the vacuum value, the horizon flux is $\PhiH/\Phi_{\rm W}=2.14$, 2.55, 4.40 and 12.4 for W1--W4. W4 therefore passes its criterion $\PhiH/\Phi_{\rm W}>1$ by an order of magnitude. Because the initial inflow raises the flux in all runs, the effect of spin is best measured against W1, which starts from the same state. This gives $\PhiH/\PhiH({\rm W1})=1.03$, 0.90 and 0.81 for W2, W3 and W4. The vacuum solution~(\ref{eq:PhiW}) would give 0.87, 0.44 and 0.14. Between $a=0$ and 0.99 the conducting magnetosphere loses only 19\% of the horizon flux, where the vacuum field would lose 86\%. This is the result of \citet{Komissarov:2007rc}: the black-hole Meissner effect of the vacuum solution does not operate in a conducting plasma. The flux of W4 is still decreasing slowly at $t=80\,M$, so the ratio 0.81 is an upper limit for this set-up.

\paragraph*{Divergence, symmetry and robustness.} The code checks the relative divergence $|\nabla\cdot B|\Delta x/|B|$ on every progress line. In all four runs it is $3.0\times10^{-14}$ after the first step. It then grows linearly, by $(2$--$6)\times10^{-17}$ per step, to $6.5$, $3.3$, $8.0$ and $9.7\times10^{-13}$ at $t=70\,M$, the last progress line, in W1--W4. This is the accumulation of round-off over $(1.3$--$1.7)\times10^4$ steps. The magnetic fluxes through the two hemispheres agree to $10^{-4}$. $\Mdot$ and $\PEM$ through each hemisphere agree to 2\% at $r\le5\,M$. Locally the density differs between the hemispheres by a median of 0.2--0.6\%, most of all in the equatorial current sheet, where the field lines are pulled in near the hole. Unlike the hydrodynamic Bondi test (V6), the solution is therefore not mirror-symmetric to round-off: small asymmetries grow in the current sheet. In that sheet, inside $r\approx2.8\,M$ and within $2.5^\circ$ (W2) to $19^\circ$ (W3) of the equator, the temperature reaches the ceiling $\Theta_{\max}=10$. Between $\rp$ and $10\,M$, $\sigma$ lies between 10 and 100 (5th to 95th percentile), with medians of 28, 32, 62 and 85 for W1--W4. The magnetization ceiling $\sigma=100$ is active in 11, 21, 36 and 39\% of these cells, as in the monopole tests. At $t=80\,M$ the Lorentz factor outside the horizon is $W\le2.3$ in W1--W3 and $W\le3.1$ in W4.

The run logs record every intervention of the code. The primitive recovery never fails in any of the four runs: the reset to the previous state is used in no cell at any time. The entropy inversion replaces the energy equation mainly during the initial infall, in up to 4300 cell-steps per $10\,M$ interval in W1--W3 and up to 20\,000 in W4. After the infall ($t\gtrsim20$--$30\,M$) it is used in at most 450 cell-steps per interval in W1, 6 in W2, none in W3 and 47 in W4. The Lorentz-factor cap acts only in W3, in the first $10\,M$, and in W4, up to $t=30\,M$; afterwards it never acts. In W4 the limit $W=5$ is reached from $t=10\,M$ on, but only in cells inside the horizon ($r\le1.12\,M<\rp$ at $t=80\,M$). The limiter of Section~\ref{sec:setup_inner} acts inside the horizon in $2\times10^4$ (W2) to $6\times10^5$ (W4) cell-steps per interval, most often for the fastest spin, as intended.

The floor bookkeeping shows where the floors matter. Averaged over $60\le t\le80\,M$, the density floor adds mass at 0.29, 0.44, 0.79 and 1.83 per unit time in $r<2\,M$, and at 0.14, 0.18, 0.25 and $0.31$ in $2\le r<10\,M$ (W1--W4). In W1 the accretion rate is the same at the horizon and at $5\,M$ (0.44). In the rotating runs it rises inward, from 0.33, 0.20 and 0.16 at $5\,M$ to 0.43, 0.48 and 0.78 at $1.05\,\rp$. As in the monopole tests, much of the gas that reaches the hole along the rotating field lines is floor material. Not counting the rest mass of the added gas, the floors remove energy at 3.7, 5.0, 11 and 43 per unit time in $r<2\,M$. Between $1.05\,\rp$ and $2\,M$, however, the total energy flux changes by at most 0.07 in every run, so this removal takes place inside the horizon, where it cannot affect the outflow. In $2\le r<10\,M$ the floors remove negligible energy in W1 and W2. In W3 and W4 they remove 0.9 and 0.7 per unit time, i.e. 32 and 16\% of $\PEM$. This is consistent with the drop of the total energy flux between $7$ and $10\,M$ (by 0.37 and 0.32). It is, together with the transient, a second reason to compare with the BZ power only within $5\,M$. Beyond $10\,M$ the floors are inactive in W1 and W2. In W3 they start at $t\approx66\,M$ and stay below 0.06 per unit time. In W4 they act from $t\approx60\,M$ on, first at $r\approx10\,M$ and then further out (median radius $12.6\,M$ of the capped cells at $t=80\,M$). There the gas drains along the field lines towards the hole and $\sigma$ reaches the ceiling. Over $60\le t\le80\,M$ they add mass at 14 and energy at 42 per unit time there, and these rates are still rising at $t=80\,M$. This lies outside the region used for the comparison, but it limits how much longer W4 could be run with this atmosphere. All four runs reached $t=80\,M$ without a safety stop.

\begin{table}
\centering
\caption{Results of the Wald tests, averaged over $t=60$, 70 and $80\,M$ ($\sigma$: median between $\rp$ and $10\,M$ at $t=80\,M$). $\PhiH/\Phi_{\rm W}$: horizon flux relative to the vacuum value~(\ref{eq:PhiW}); $\PhiH/\PhiH^{\rm W1}$: relative to W1, with the vacuum ratio $\Phi_{\rm W}(a)/\Phi_{\rm W}(0)$ in brackets. $\PEM/\PBZ$: range over $1.1\rp\le r\le5\,M$, with $\PBZ$ evaluated with the measured $\PhiH$. $\OmF/\OmH$: median over the field lines that thread the horizon, at $1.2\rp\le r\le10\,M$. W1 has $\PEM=-0.015\pm0.040$ at $r=2\rp$.}
\label{tab:waldresults}
\setlength{\tabcolsep}{2.4pt}
\footnotesize
\begin{tabular}{lccccccc}
\toprule
ID & $\PhiH$ & $\PhiH/\Phi_{\rm W}$ & $\PhiH/\PhiH^{\rm W1}$ & $\PBZ$ & $\PEM/\PBZ$ & $\OmF/\OmH$ & $\sigma$\\
\midrule
W1 & 26.9 & 2.14 & 1 (1)          & 0    & --        & 0         & 28\\
W2 & 27.8 & 2.55 & 1.03 (0.87)    & 0.75 & 0.69--0.81 & 0.40--0.41 & 32\\
W3 & 24.1 & 4.40 & 0.90 (0.44)    & 3.17 & 0.85--0.90 & 0.43--0.44 & 62\\
W4 & 21.9 & 12.4 & 0.81 (0.14)    & 4.47 & 0.91--0.95 & 0.41--0.43 & 85\\
\bottomrule
\end{tabular}
\end{table}

\subsection{A turbulent magnetized torus: the Fishbone--Moncrief benchmark}\label{sec:t_fm}

\begin{table*}
\centering
\caption{Magnetized torus tests (Section~\ref{sec:t_fm}). All runs: Kerr--Schild coordinates, $M=1$, $r_{\max}=100\,M$, $N_r\times N_\theta=1536\times256$, $\Gamma=4/3$, $t_{\rm end}=2000\,M$. Torus of \citet{Fishbone:1976apu} with $r_{\rm in}=6\,M$, $r_{\rm pm}=12\,M$, $\rho_{\max}=1$, $\pm2$\% pressure noise; one poloidal loop with $p_{\max}/(b^2_{\max}/2)=100$. $K$: polytropic constant; $r_{\rm out}$: outer edge of the torus on the equator; $P_{\rm orb}=2\pi(r_{\rm pm}^{3/2}+a)$: orbital period at $r_{\rm pm}$; $N_{\rm in}$: radial cells inside $\rp$. Last three columns: time-averaged horizon values of the 2D runs of \citet{McKinney:2004ka} (their $a=0.938$ for FM4); $s$ is their published spin-up parameter in the sign convention of Equation~(\ref{eq:spinup}), and the value in brackets is Equation~(\ref{eq:spinup}) with their tabulated fluxes.}
\label{tab:fm}
\footnotesize
\begin{tabular}{lcccccccccc}
\toprule
ID & $a$ & $\rp/M$ & $r_{\min}/M$ & $N_{\rm in}$ & $\ell$ & $K$ & $r_{\rm out}/M$ & $P_{\rm orb}/M$ & \multicolumn{2}{c}{\citet{McKinney:2004ka}}\\
 & & & & & & & & & $\Edot/\Mdot$ \quad $\Ldot/\Mdot$ & $s$\\
\midrule
FM1 & 0.5    & 1.866 & 1.31 & 9 & 4.4280 & $2.556\times10^{-3}$ & 29.4 & 264 & 0.933 \quad 2.583 & $+1.65$\\
FM2 & 0.75   & 1.661 & 1.16 & 8 & 4.3419 & $3.571\times10^{-3}$ & 36.4 & 266 & 0.908 \quad 2.150 & $+0.79$\\
FM3 & 0.9    & 1.436 & 1    & 7 & 4.2932 & $4.120\times10^{-3}$ & 40.9 & 267 & 0.882 \quad 1.674 & $+0.09$\\
FM4 & 0.9375 & 1.348 & 0.95 & 6 & 4.2813 & $4.250\times10^{-3}$ & 42.0 & 267 & 0.856 \quad 1.396 & $-0.21$\\
\bottomrule
\end{tabular}
\end{table*}

A weakly magnetized torus in hydrostatic equilibrium around a Kerr hole is the standard benchmark of GRMHD accretion codes \citep{Gammie:2003rj,McKinney:2004ka,EventHorizonTelescope:2019pcy}. The magnetorotational instability (MRI) \citep{Balbus:1991ay} grows in the torus, the turbulence transports angular momentum outwards and the gas accretes onto the hole. The test therefore exercises all parts of the code at once: the hydrodynamics of a rotating flow in the Kerr metric, the magnetic field, the floors in the evacuated funnels and the flow through the horizon. It complements the tests above, each of which isolates one ingredient. The four runs FM1--FM4 form a spin series that can be compared with the published two-dimensional runs.

\subsubsection{Initial torus}

The torus of \citet{Fishbone:1976apu} has constant $\ell=u_\phi u^t$. We use the formulae of \citet{Gammie:2003rj}. $\ell$ is fixed by the circular Keplerian orbit at the pressure maximum $r_{\rm pm}$, and the inner edge of the torus on the equator is at $r_{\rm in}$. With the Boyer--Lindquist quantities $\Delta=r^2-2Mr+a^2$, $\Sigma=r^2+a^2\cos^2\theta$ and $\mathcal{A}=(r^2+a^2)^2-\Delta a^2\sin^2\theta$, and with $X=1+4\ell^2\Sigma^2\Delta/(\mathcal{A}^2\sin^2\theta)$, the specific enthalpy $h$ follows from
\begin{equation}
\ln h=\frac12\ln\frac{1+\sqrt{X}}{\Sigma\Delta/\mathcal{A}}
-\frac12\sqrt{X}-\frac{2Mar\ell}{\mathcal{A}}
-\left[\ldots\right]_{r_{\rm in},\,\pi/2},
\label{eq:fm_h}
\end{equation}
where the last term is the same expression evaluated at $(r_{\rm in},\pi/2)$. Inside the torus ($\ln h>0$, $r\ge r_{\rm in}$),
\begin{equation}
\rho=\left[\frac{(h-1)(\Gamma-1)}{K\Gamma}\right]^{1/(\Gamma-1)},\quad
p=K\rho^\Gamma,
\label{eq:fm_rho}
\end{equation}
with $K=(h_{\max}-1)(\Gamma-1)/\Gamma$, so that $\rho_{\max}=1$ at $r_{\rm pm}$. The gas moves on circles, $u^r=u^\theta=0$. The code velocity is $v^i=u^i/W+\beta^i/\alpha$ with $W=\alpha u^t$, which in KS coordinates gives $v^r=\beta^r/\alpha$. The pressure is perturbed by white noise of $\pm2$\%. The noise comes from a reproducible generator that depends only on the cell position, so the initial state does not depend on the number of processes. Outside the torus the atmosphere is $\rho=10^{-5}r^{-3/2}$, $p=\tfrac13\times10^{-7}r^{-5/2}$, at rest with respect to the normal observer.

The field is a single poloidal loop, $A_\phi\propto\max(\rho/\rho_{\max}-0.2,0)$, built at the cell corners as the other potentials. It is normalized so that $p_{\max}/(b^2_{\max}/2)=100$, where the two maxima are taken over the whole grid and $b^2$ is computed with the velocity of the torus, as in \citet{EventHorizonTelescope:2019pcy}.

We checked the initial data with an independent Python transcription of the torus routines. The Euler equation of the circular flow, $\partial_ip=\tfrac12\rho h\,(\partial_ig_{\mu\nu})u^\mu u^\nu$ ($i=r,\theta$), holds to $3\times10^{-8}$ of the pressure gradient. $\ell$ is constant to $3\times10^{-14}$, and $u\cdot u=-1$ to $10^{-15}$. For $a=0.9375$ the check gives $\ell=4.2813$ and an outer edge at $r=42.0\,M$, the values of HARM. The code accepts a torus only if it is closed: $\ln h>0$ on the equator between $r_{\rm in}$ and $r_{\rm pm}$, and $\ln h<0$ between the horizon and $r_{\rm in}$. With $r_{\rm in}=6\,M$ and $r_{\rm pm}=12\,M$ this holds for all four spins.

\subsubsection{Models and diagnostics}

Table~\ref{tab:fm} lists the runs. FM1 is the model of \citet{Gammie:2003rj}, FM4 that of the code comparison of \citet{EventHorizonTelescope:2019pcy}, and FM2 and FM3 complete a spin series in which the inner edge and the pressure maximum of the torus are the same at every spin, as in \citet{Gammie:2003qi}. The reference values in Table~\ref{tab:fm} are those of \citet{McKinney:2004ka}. Their fiducial run ($a=0.938$) has the torus of FM4. In the other runs of their spin study the radius of the pressure maximum is adjusted to keep $H/R$ roughly constant and is not listed, so the reference tori of FM1--FM3 may differ from ours. All runs use $1536\times256$ cells for $r\le100\,M$ ($\Delta r\approx0.064\,M$) and are run to $t=2000\,M$, i.e. 7.5 orbits at $r_{\rm pm}$. The floors are $\rho\ge10^{-8}$ and $\Theta\ge10^{-6}$, because the outer layers of the torus and the atmosphere are colder than the default $\Theta$ floor. The magnetization is limited by $b^2/\rho\le50$. The cells inside the horizon are limited as in Section~\ref{sec:setup_inner}, and the absorbing layer occupies the outer 10\% of the grid.

We measure $\Mdot$, $\Edot/\Mdot$, $\Ldot/\Mdot$ at $r=2\,M$ and the efficiency $\eta=1-\Edot/\Mdot$. All are averaged over $1000\le t\le2000\,M$ and over $500\le t\le2000\,M$. We also measure the spin-up parameter
\begin{equation}
s=\frac{\Ldot}{\Mdot}-2a\,\frac{\Edot}{\Mdot},\qquad
\frac{\dd a}{\dd t}=s\,\frac{\Mdot}{M},
\label{eq:spinup}
\end{equation}
which changes sign at the equilibrium spin $a\approx0.92$ \citep{Gammie:2003qi}. The remaining diagnostics are $\PhiH$ and $\phi_{\rm BH}$~(\ref{eq:Phi}), the mass of the torus and its mass-weighted plasma $\beta$, and the mass added by the floors relative to $\Mdot$.

\subsubsection{Pass criteria}

In two dimensions the MRI cannot be sustained, by Cowling's anti-dynamo theorem. The turbulence decays at late times, and $\Mdot$ and $\phi_{\rm BH}$ depend on resolution: in the 2D runs of \citet{Porth:2016rfi} they grow by factors of about 1.9 and 1.4 per doubling. We therefore compare the ratios $\Edot/\Mdot$ and $\Ldot/\Mdot$, which depend less on resolution, and not $\Mdot$ itself. \citet{McKinney:2004ka} average their fiducial run over $500<t<2000\,M$; they do not state the window of their spin study. We therefore quote averages over $500\le t\le2000\,M$ and also over the later window $1000\le t\le2000\,M$, which excludes the initial burst of accretion. The criteria are:
\begin{itemize}
\item all runs: the torus keeps its shape and $\rho_{\max}$ until the MRI has grown at the inner edge; accretion starts within a few orbits of the inner edge and continues to $t=2000\,M$;
\item FM1--FM4: $\Edot/\Mdot$ and $\Ldot/\Mdot$ at the horizon close to the values of Table~\ref{tab:fm}; $\eta\approx0.07$ for FM1 and $\approx0.14$ for FM4;
\item spin series: $\Edot/\Mdot$, $\Ldot/\Mdot$ and $s$ fall with spin, and, over $1000\le t\le2000\,M$, $s$ changes sign between FM3 and FM4; $\phi_{\rm BH}$ stays well below the MAD value $\approx15$, as expected for a weakly magnetized (SANE) disk.
\end{itemize}
In all four runs, the relative divergence of $\mathbf{B}$ must stay at the round-off level of the initial field, the primitive recovery must not fail, the mass added by the floors must be a small fraction of $\Mdot$, and the north and south hemispheres must agree on average.

\subsubsection{Results (FM1--FM4)}\label{sec:t_fm_results}

\begin{figure*}
\centering
\includegraphics[width=\textwidth,height=0.86\textheight,keepaspectratio]{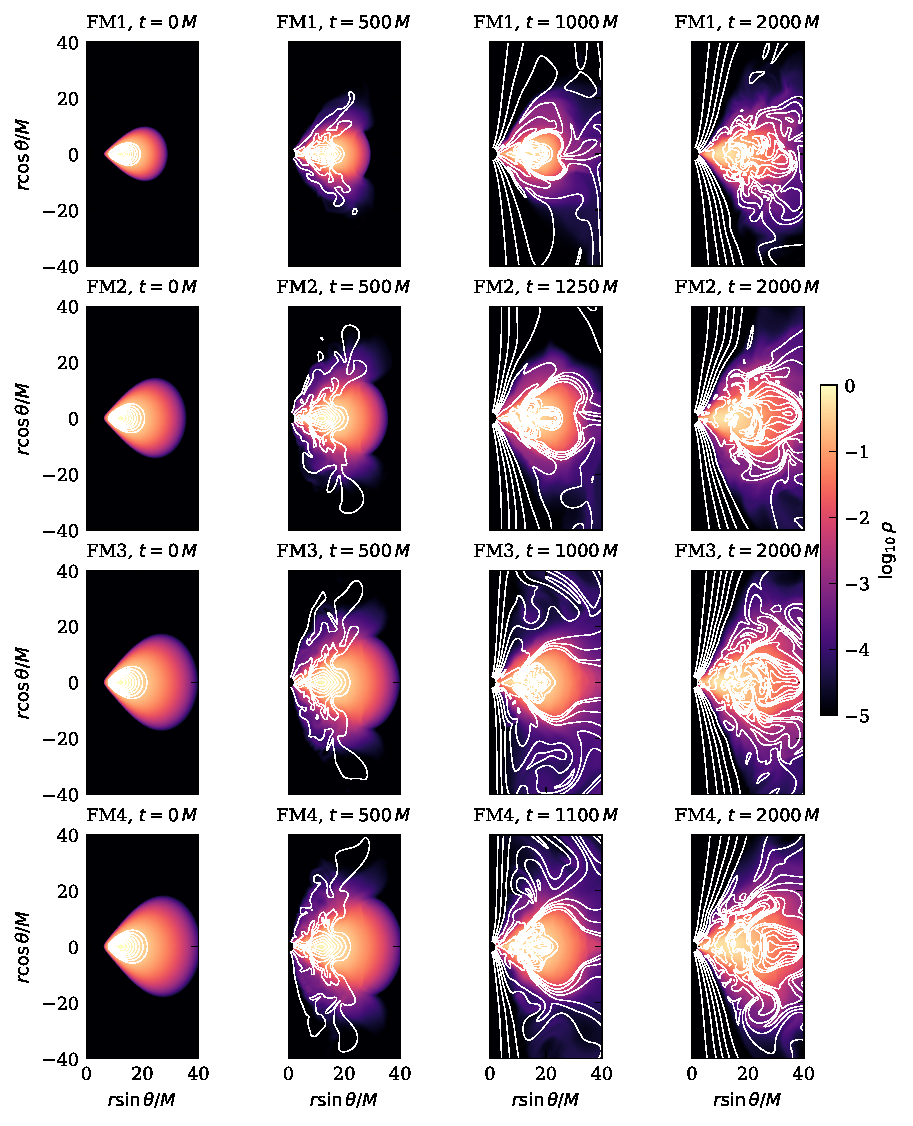}
\caption{Magnetized tori FM1 ($a=0.5$), FM2 ($a=0.75$), FM3 ($a=0.9$) and FM4 ($a=0.9375$), from top to bottom: density (color) and poloidal field lines (contours of $\psi$ at fixed fractions of its initial maximum) at $t=0$, 500, 1000 (FM2: 1250; FM4: 1100) and $2000\,M$.}
\label{fig:fm_maps}
\end{figure*}

\begin{figure*}
\centering
\includegraphics[width=\textwidth]{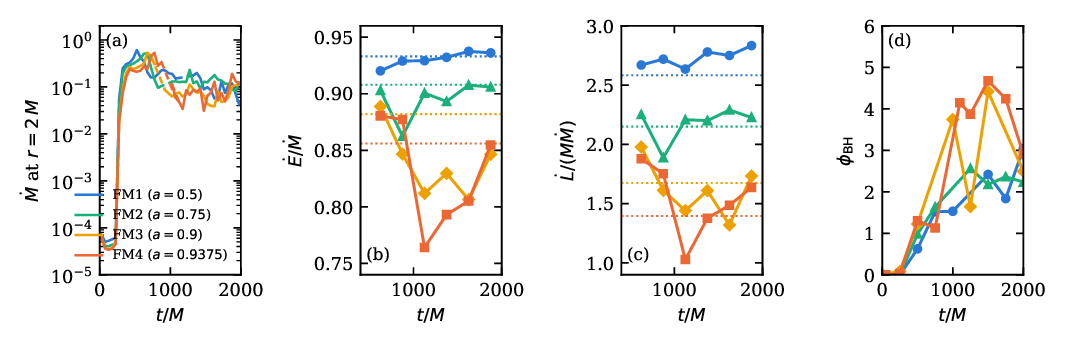}
\caption{Magnetized tori FM1 (blue, circles), FM2 (green, triangles), FM3 (yellow, diamonds) and FM4 (orange, squares). (a) Accretion rate through $r=2\,M$ in 50-$M$ means (dashed: linear interpolation). (b), (c) Energy and angular momentum accreted per unit rest mass in 250-$M$ blocks; dotted: values of \citet{McKinney:2004ka}. (d) Dimensionless horizon flux $\phi_{\rm BH}$ at the snapshots.}
\label{fig:fm_time}
\end{figure*}

All four runs, FM1 ($a=0.5$), FM2 ($a=0.75$), FM3 ($a=0.9$) and FM4 ($a=0.9375$), have been run to $t=2000\,M$. Figure~\ref{fig:fm_maps} shows the density and the poloidal field lines, Figure~\ref{fig:fm_time} the fluxes through $r=2\,M$, and Table~\ref{tab:fmresults} the time averages.

\paragraph*{Equilibrium and onset of accretion.} Before the MRI grows, the tori stay in equilibrium. At $t=50\,M$ the maximum density is 1.009 (FM1) and 1.012 (FM4) and lies at $r=11.9\,M$, and up to $t=250\,M$ the mass of each torus changes by less than $5\times10^{-4}$. Meanwhile the field is amplified: the inverse of the mass-weighted mean of $1/\beta$ in the torus falls from 354, 501, 597 and 622 (FM1--FM4) at $t=0$ to 6, 9, 11 and 11 at $t=250\,M$. Accretion through $r=2\,M$ starts at $t\approx265$, 253, 255 and $254\,M$, i.e.\ after about one orbit at $r_{\rm pm}$ and three orbits at the inner edge. The rate rises from the atmospheric value $1.2\times10^{-4}$ to peaks of 0.5--0.6 (50-$M$ means) at $t\approx500$--$800\,M$ (Figure~\ref{fig:fm_time}a). The turbulent tori then spread outwards and lose mass to the hole and to an outflow along their surfaces; by $t=2000\,M$ the mass within $60\,M$ has decreased by 7, 5, 4 and 4\%. As expected in two dimensions, the turbulence is not sustained. The field in the tori weakens again after $t\approx1000\,M$ (torus $\beta$ rising from 2--5 to 9--15). The accretion rate of FM1 decreases by a factor of two between $t\approx1050$ and $1900\,M$ and that of FM2 stays at 0.11--0.15. In the two rapidly rotating runs the rate drops by a factor of five to six, between $t\approx650$ and $1000\,M$ in FM3 and near $t\approx900\,M$ in FM4, and then stays at 0.05--0.11.

\paragraph*{Energy and angular momentum per accreted mass.} For FM1, averaged over $1000\le t\le2000\,M$, the energy accreted per unit rest mass is $\Edot/\Mdot=0.932$, so the efficiency is $\eta=0.068$. \citet{McKinney:2004ka} found 0.933 at the same spin. Over $500\le t\le2000\,M$ we obtain 0.928. The ratio varies between 0.929 and 0.937 among the four 250-$M$ blocks of the averaging interval (Figure~\ref{fig:fm_time}b), much less than $\Mdot$, which changes by a factor of two. The angular momentum accreted per unit rest mass is $\Ldot/\Mdot=2.74\,M$ (2.71 over $500\le t\le2000\,M$), 5--6\% above the reference value 2.58, with a spread of 2.64--2.83 among the blocks (Figure~\ref{fig:fm_time}c). The spin-up parameter is therefore $s=+1.80$, against the published $+1.67$: a hole with $a=0.5$ is spun up by this flow, as expected.

FM2 behaves in the same way. Its energy per unit rest mass is $\Edot/\Mdot=0.902$ over $1000\le t\le2000\,M$ and 0.899 over $500\le t\le2000\,M$, i.e.\ $\eta=0.098$--0.101, within 0.7--1.0\% of the reference value 0.908. Among the four blocks of the later interval it varies between 0.893 and 0.908. The angular momentum per unit rest mass is 2.23 (2.22), 4\% above the reference value 2.150, with a spread of 2.20--2.29 among the blocks, so that $s=+0.88$ against the published $+0.81$. The hole is still spun up, but less than at $a=0.5$.

For FM3 and FM4 the ratios depend more on the averaging window. For FM4, over $500\le t\le2000\,M$ we obtain $\Edot/\Mdot=0.851$, i.e.\ $\eta=0.149$, within 0.6\% of the reference value 0.856 ($\eta=0.144$). Over $1000\le t\le2000\,M$ the ratio is 0.813 ($\eta=0.187$), and among the 250-$M$ blocks it ranges from 0.88 before the drop of $\Mdot$ to 0.76 just after it. The reason is visible in Figure~\ref{fig:fm_time}(d). After $t\approx900\,M$ the accretion rate falls by a factor of five, but the magnetic flux on the horizon remains, so that $\phi_{\rm BH}$ rises from about 1.2 to 4--4.7. The Poynting flux extracted from the rapidly rotating hole, $\PEM\approx0.006$ at $r=2\,M$ in the snapshots after $t=1250\,M$, then amounts to 9\% of $\Mdot$ and lowers $\Edot/\Mdot$. In FM1 and FM2, with slower holes and $\phi_{\rm BH}\le3.1$, this contribution is small. The angular momentum per unit rest mass of FM4 is $\Ldot/\Mdot=1.44\,M$ over $1000\le t\le2000\,M$, 3\% above the reference value 1.396, and $1.65\,M$ over $500\le t\le2000\,M$, 18\% above it. The fiducial run of \citet{McKinney:2004ka}, which has the same torus, a resolution of $456^2$ and the averaging window $500<t<2000\,M$, gives $\Edot/\Mdot\approx0.87$ and $\Ldot/\Mdot\approx1.46\,M$; over the same window our values are 2\% lower and 13\% higher. The spin-up parameter is close to zero: $s=-0.09$ over $1000\le t\le2000\,M$ and $+0.05$ over $500\le t\le2000\,M$, against the published $-0.07$ (Equation~(\ref{eq:spinup}) with their tabulated fluxes gives $-0.21$). This places $a=0.9375$ close to the equilibrium spin $a\approx0.92$ of \citet{Gammie:2003qi}, on the spin-down side for the later window.

FM3 ($a=0.9$) shows the same behavior. Over $500\le t\le2000\,M$ we obtain $\Edot/\Mdot=0.859$ ($\eta=0.141$), 2.6\% below the reference value 0.882 ($\eta=0.118$); over $1000\le t\le2000\,M$, after the drop of $\Mdot$ at $t\approx650$--$1000\,M$, the ratio is 0.827 ($\eta=0.173$), and among the blocks it ranges from 0.89 to 0.81. Here too $\phi_{\rm BH}$ rises, to 3.7--4.4, and the Poynting flux of the hole, $\PEM\approx0.005$ at $r\approx2\,M$ in the snapshots after $t=1000\,M$, amounts to about 7\% of $\Mdot$. Because the drop of $\Mdot$ occurs earlier than in FM4, the later phase weighs more in the longer window, so that FM3 departs more from the reference than FM4. The angular momentum per unit rest mass is 1.76 over $500\le t\le2000\,M$ and 1.56 over $1000\le t\le2000\,M$, bracketing the reference value 1.674, and $s=+0.21$ and $+0.07$, against the published $+0.12$.

Across the spin series, $\Edot/\Mdot$ falls monotonically with spin in both windows: 0.928, 0.899, 0.859 and 0.851 over $500\le t\le2000\,M$, and 0.932, 0.902, 0.827 and 0.813 over $1000\le t\le2000\,M$ (FM1--FM4). $\Ldot/\Mdot$ falls from 2.74 to 2.23, 1.56 and 1.44, and the spin-up parameter from $+1.80$ to $+0.88$, $+0.07$ and $-0.09$ over the later window. Over this window it therefore changes sign between $a=0.9$ and 0.9375; over $500\le t\le2000\,M$ it is still slightly positive at $a=0.9375$ ($+0.05$). The sign change brackets the equilibrium spin $a\approx0.92$ of \citet{Gammie:2003qi}. These trends follow those of \citet{McKinney:2004ka}. In all runs the magnetic flux on the horizon stays well below the MAD value: $\phi_{\rm BH}=1.5$--3.1 (FM1), 1.6--2.6 (FM2), 1.6--4.4 (FM3) and 2.9--4.7 (FM4) after $t\approx750$--$1100\,M$. The flows are SANEs, as intended.

The MRI is only marginally resolved in this two-dimensional set-up. The wavelength of the fastest-growing mode, $\lambda_{\rm MRI}=2\pi v_{\rm A}^{\hat\theta}/\Omega$, is covered by 2--6 cells in $\theta$ in the mass-weighted mean over the torus ($6\le r\le25\,M$) in all runs. This is one reason why the accretion rate, unlike the ratios $\Edot/\Mdot$ and $\Ldot/\Mdot$, is expected to depend on resolution \citep{Porth:2016rfi}.

\paragraph*{Divergence, symmetry and robustness.} The relative divergence on the progress lines is between $4.4\times10^{-13}$ (FM3) and $1.9\times10^{-12}$ (FM1) after the first step, set by the round-off of the weak loop field. It stays between $0.15$ and $3.0\times10^{-12}$ in all runs and does not grow. Averaged over the snapshots after $t=500\,M$, the accretion rates through the northern and southern halves of the sphere $r=2\,M$ agree to 3\% in FM1, 4\% in FM2 and 30\% in FM3 and FM4; instantaneously they differ by up to a factor of four, as expected for turbulent accretion, so that longer averages are needed at high spin. The primitive recovery never fails in any run. The entropy inversion is used sporadically, in at most $1.3\times10^4$ (FM1), $6.7\times10^4$ (FM2), $5.9\times10^4$ (FM3) and $1.4\times10^5$ (FM4) cell-steps per $50\,M$ interval. The Lorentz-factor cap acts on at most 860 cell-steps per interval, and the temperature ceiling never acts.

The density floor acts mainly in the evacuated funnels and the atmosphere. Averaged over $1000\le t\le2000\,M$, it adds mass within $2\le r<10\,M$ at 0.2 (FM1), 0.4 (FM2), 0.9 (FM3) and 0.9\% (FM4) of $\Mdot$. In FM4 the limiter inside the horizon (Section~\ref{sec:setup_inner}) also removes mass and energy in $r<2\,M$, energy at a rate comparable to $\Edot$. The energy flux without the rest mass, $\Mdot-\Edot$, is constant to 10\% between $1.37$ and $6\,M$ in the late snapshots, so this removal takes place inside the horizon and does not affect the measured fluxes. Beyond $10\,M$ the bookkeeping shows a net removal of angular momentum at 0.06, 0.21, 0.38 and 0.46 per unit time, which amounts to 0.3, 0.7, 0.9 and 1.1\% of the angular momentum of the torus over $1000\,M$. FM1 and FM2 thus pass all criteria: $\Edot/\Mdot$ agrees with the reference to 1\% ($\eta$ to 1.5\% and 6.5\%), and $\Ldot/\Mdot$ to 3--6\%. Over $500\le t\le2000\,M$, FM3 agrees with the reference to 2.6\% in $\Edot/\Mdot$ and 5\% in $\Ldot/\Mdot$. FM4 agrees to 0.6\% in $\Edot/\Mdot$, but its $\Ldot/\Mdot$ is 18\% too high over this window and 3\% too high over the later one, so we count it as a partial pass. The late-time efficiencies of FM3 and FM4 are higher because the holes extract energy from the field they have accumulated. The spin series reproduces the published trends, including, over the later window, the change of sign of $s$ near $a\approx0.92$.

\begin{table}
\centering
\caption{Results of the magnetized torus tests at $r=2\,M$, averaged over $1000\le t\le2000\,M$ (in brackets: $500\le t\le2000\,M$). MG04: \citet{McKinney:2004ka}, with their published $s$ in our sign convention. $\phi_{\rm BH}$: range over the snapshots after the initial rise. Floors: mass added within $2\le r<10\,M$ relative to $\Mdot$.}
\label{tab:fmresults}
\setlength{\tabcolsep}{2.5pt}
\footnotesize
\resizebox{\columnwidth}{!}{%
\begin{tabular}{lcccccc}
\toprule
ID & $\langle\Mdot\rangle$ & $\Edot/\Mdot$ & $\Ldot/(M\Mdot)$ & $s$ & $\phi_{\rm BH}$ & Floors\\
\midrule
FM1 & 0.121 & 0.932 (0.928) & 2.74 (2.71) & $+1.80$ ($+1.78$) & 1.5--3.1 & 0.2\%\\
\quad MG04 & -- & 0.933 & 2.583 & $+1.67$ & -- & --\\
FM2 & 0.131 & 0.902 (0.899) & 2.23 (2.22) & $+0.88$ ($+0.87$) & 1.6--2.6 & 0.4\%\\
\quad MG04 & -- & 0.908 & 2.150 & $+0.81$ & -- & --\\
FM3 & 0.073 & 0.827 (0.859) & 1.56 (1.76) & $+0.07$ ($+0.21$) & 1.6--4.4 & 0.9\%\\
\quad MG04 & -- & 0.882 & 1.674 & $+0.12$ & -- & --\\
FM4 & 0.083 & 0.813 (0.851) & 1.44 (1.65) & $-0.09$ ($+0.05$) & 2.9--4.7 & 0.9\%\\
\quad MG04 & -- & 0.856 & 1.396 & $-0.07$ & -- & --\\
\bottomrule
\end{tabular}}
\end{table}

\subsection{Summary of the verification}\label{sec:t_summary}

Table~\ref{tab:vsummary} collects the status of the verification suite. All tests were run in the meridional plane, with the numerical scheme of the jet models, and they cover the two regimes that matter for those models. The monopole tests show that the code extracts the rotational energy of the hole at the Blandford--Znajek rate for spins from 0.5 to 0.99, with the correct high-spin correction, in a magnetosphere with $\sigma\approx100$. The Michel test shows that the hydrodynamics, the source terms and the transonic inflow through the horizon are reproduced to better than 0.1\% in $L_1$ at the lowest resolution, with no help from floors, and that each doubling of the resolution (V4a$\to$V4b$\to$V4c) reduces the error near the hole by a factor of four ($p=1.96$ and 2.15 for the density), i.e.\ the scheme converges at second order where the truncation error dominates. The magnetized Michel test adds that a passive field with an equatorial current sheet leaves the flow unchanged, conserves mass and energy to $2\times10^{-5}$ away from the hole, and loses flux to numerical reconnection only on a time-scale of $\sim10^5\,M$ when the magnetization is low; in strongly magnetized regions the monopole tests give the much shorter time-scale of 50--80~$M$. Finally, the Kerr Bondi test shows that in the full Kerr metric with $a=0.9$ the accretion rate is constant to 0.3\% and the energy per unit rest mass is conserved to $2\times10^{-5}$ away from the hole. The only departure from the expected flow is a spurious specific angular momentum of at most $10^{-3}\,M$ in the gas next to the horizon, a truncation effect of the KS discretization. The run logs show that the primitive recovery never failed in V3--V6, W1--W4 and FM1--FM4. The hydrodynamic tests V4a, V4b, V4c and V6 needed no floor or fallback at all, and V5 needed them only during its first $200\,M$. In the magnetically dominated tests the magnetization and temperature ceilings act, mainly in the current sheet and inside the horizon. The Wald tests W1--W4 (Section~\ref{sec:t_wald}) show that the code handles a field that the hole must bend and accrete by itself. For $a=0$ the code generates no rotation and no toroidal field, and the far field stays in place to 0.3\%. For $a=0.5$--0.99 it extracts energy at 0.85--0.95 of the BZ rate for $a=0.9$ and 0.99 and at 0.69--0.81 for the weakly magnetized $a=0.5$ case, with the ratio rising with spin and magnetization, and with field lines that rotate at 0.40--0.44~$\OmH$, conserved along the field lines to 3--5\%. The horizon flux at $a=0.99$ is 81\% of that at $a=0$, instead of the 14\% of the vacuum solution: there is no Meissner effect. In the magnetized tori (Section~\ref{sec:t_fm}) the energy accreted per unit rest mass agrees with the published values to $10^{-3}$ (FM1, $a=0.5$), $7\times10^{-3}$ (FM2, $a=0.75$), $3\times10^{-2}$ (FM3, $a=0.9$) and $6\times10^{-3}$ (FM4, $a=0.9375$; FM3 and FM4 over $500\le t\le2000\,M$). Over the same windows $\Ldot/\Mdot$ agrees to 4--6\% for FM1--FM3 and is 18\% too high for FM4. $\Edot/\Mdot$, $\Ldot/\Mdot$ and the spin-up parameter fall with spin as in the published runs, and over $1000\le t\le2000\,M$, $s$ changes sign between $a=0.9$ and 0.9375; at late times the efficiencies of the rapidly rotating runs rise as the holes extract energy from the accumulated field. Appendix~\ref{app:amr} adds a test of the adaptive mesh: the fiducial jet run P1, repeated with four refinement levels, keeps $\nabla\cdot B$ at round-off through 737 changes of the grid, has no failures of the primitive recovery, and reproduces the accretion rate and horizon flux of the uniform grid to 3\%.

\begin{table}
\centering
\caption{Summary of the verification suite. $^{a}$W2 lies below the force-free expectation because its jet is weak ($\PBZ=0.75$) and the hot, relaxing inflow carries a comparable energy flux inwards (Section~\ref{sec:t_wald_results}); the rotation of its field lines on the axis, 0.53--0.56\,$\OmH$, agrees with W3 and W4. $^{b}$The median over the horizon is 12\% below $\OmH/2$; the value on the axis, 0.53--0.56\,$\OmH$, agrees with \citet{Komissarov:2005wj}. $^{c}$Over $500\le t\le2000\,M$ / over $1000\le t\le2000\,M$; after the accretion rate drops, the Poynting flux of the hole lowers $\Edot/\Mdot$ in the later window (Section~\ref{sec:t_fm_results}); the status refers to the first window. $^{d}$Mean over $2000\le t\le3000\,M$. $^{e}$18\% above MG04 over the first window and 3\% above it over the second. $^{f}$Over $1000\le t\le2000\,M$. MG04: \citet{McKinney:2004ka}. P1-AMR: Appendix~\ref{app:amr}.}
\label{tab:vsummary}
\setlength{\tabcolsep}{3pt}
\footnotesize
\resizebox{\columnwidth}{!}{%
\begin{tabular}{llll}
\toprule
ID & Quantity tested & Result & Status\\
\midrule
V1 & $\PEM/\PBZ$, $a=0.9$ & 0.94 (0.90--0.97) & pass\\
V2 & $\PEM/\PBZ$, $a=0.5$ & 0.96 (0.93--0.97) & pass\\
V3 & $\PEM/\PBZ$, $a=0.99$ & 0.95 (0.84--0.99) & pass\\
V1--V3 & spin dependence of $\PBZ$ & 0.954--0.975 with $f(\OmH)$ & pass\\
V4a & Michel, $L_1(\rho)$, $L_1(u^r)$$^{d}$ & $4.3\times10^{-4}$, $7.9\times10^{-4}$ & pass\\
V4b & convergence, V4a$\to$V4b & $p\approx2$ ($r\le10\,M$) & pass\\
V4c & convergence, V4b$\to$V4c & $p=2.15$ / 2.11 ($r\le10\,M$) & pass\\
V5 & flow + field; flux loss & $\Delta\le3\times10^{-5}$; $\tau_\Phi\sim10^5\,M$ & pass\\
V6 & $\Mdot$, $\Edot$, $\Ldot$ in Kerr & $\Mdot$: 0.3\%; $\Ldot/\Mdot\le10^{-3}\,M$ & pass\\
W1 & $\OmF$, $B^\phi$; far $\psi$ & 0, 0; $\le0.3\%$ & pass\\
W2 & $\PEM/\PBZ$; $\OmF/\OmH$ & 0.69--0.81; 0.40 & partial$^{a}$\\
W3 & $\PEM/\PBZ$; $\OmF/\OmH$ & 0.85--0.90; 0.44 & pass$^{b}$\\
W4 & $\PEM/\PBZ$; $\OmF/\OmH$ & 0.91--0.95; 0.42 & pass\\
W2--W4 & $\PhiH/\PhiH^{\rm W1}$ & 1.03, 0.90, 0.81 & pass\\
W4 & $\PhiH/\Phi_{\rm W}>1$ & 12.4 & pass\\
FM1 & torus: $\Edot/\Mdot$ & 0.932 (MG04: 0.933) & pass\\
FM1 & torus: $\Ldot/\Mdot$ & 2.74 (MG04: 2.58) & pass\\
FM2 & torus: $\Edot/\Mdot$ & 0.902 (MG04: 0.908) & pass\\
FM3 & torus: $\Edot/\Mdot$ & 0.859 / 0.827 (MG04: 0.882) & pass$^{c}$\\
FM4 & torus: $\Edot/\Mdot$ & 0.851 / 0.813 (MG04: 0.856) & pass$^{c}$\\ 
FM2 & torus: $\Ldot/\Mdot$ & 2.23 (MG04: 2.15) & pass\\
FM3 & torus: $\Ldot/\Mdot$ & 1.76 / 1.56 (MG04: 1.67) & pass$^{c}$\\
FM4 & torus: $\Ldot/\Mdot$ & 1.65 / 1.44 (MG04: 1.40) & partial$^{e}$\\
FM1--4 & torus: sign of $s$ & changes at $0.9<a<0.94$ & pass$^{f}$\\
P1-AMR & AMR vs uniform: $\Mdot$, $\PhiH$ & $-2.8\%$, $+0.7\%$ & pass\\
\bottomrule
\end{tabular}}
\end{table}

\section{Equatorially fed jet models: initial and boundary conditions}\label{sec:setup}

\begin{figure*}
\centering
\includegraphics[width=\textwidth]{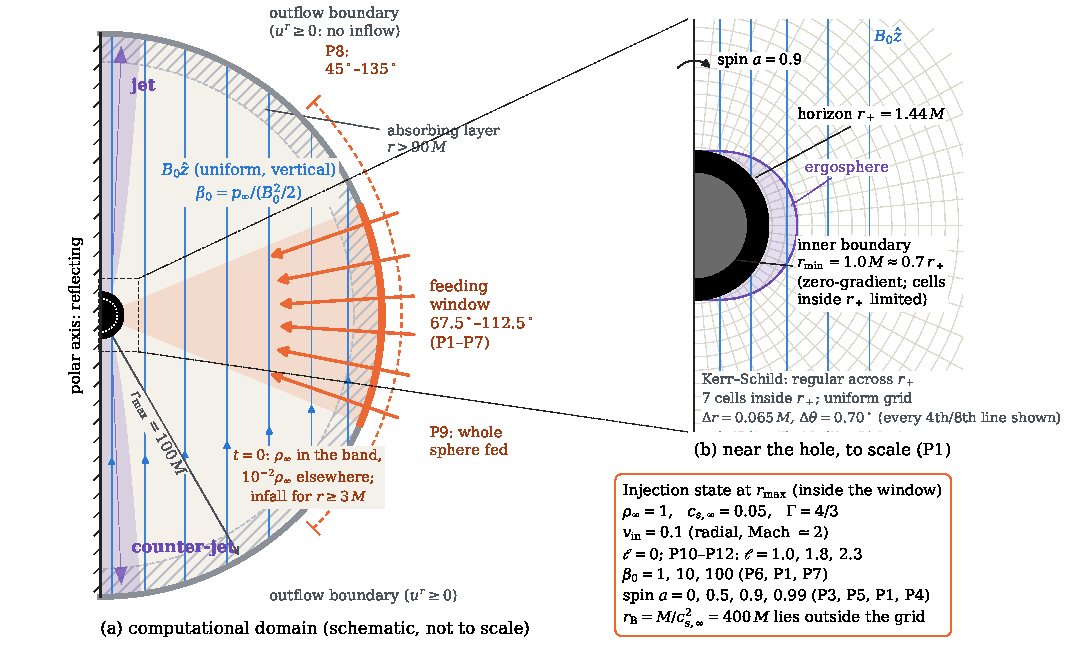}
\caption{Set-up of the jet models. (a) The computational domain in the meridional plane (schematic, not to scale). Gas with the injection state (box, lower right) enters radially through the feeding window at $r_{\max}=100\,M$ (solid orange arc; $67.5^\circ$--$112.5^\circ$ in P1--P7 and P10--P12; dashed bracket: $45^\circ$--$135^\circ$ in P8; the whole sphere in P9). The rest of the outer boundary (gray) is an outflow boundary that allows no inflow, so jets along either pole (purple) can leave the grid. The polar axis is a reflecting boundary. A uniform vertical field $B_0\hat z$ (blue), set by $\beta_0$, threads the grid at $t=0$ and is carried in by the injected gas. (b) The region around the hole, to scale for P1 ($a=0.9$): the event horizon (black), the ergosphere (purple), the inner boundary inside the horizon (gray disk) and a sample of the uniform grid lines. The hatched band in (a) marks the absorbing layer at $r>90\,M$.}
\label{fig:setup}
\end{figure*}

\subsection{Equatorially fed magnetized inflow}\label{sec:setup_feed}

Figure~\ref{fig:setup} summarizes the set-up. In the science runs (Table~\ref{tab:models}) gas is supplied at the outer boundary $r_{\max}=100$ only inside a feeding window $\theta_1\le\theta\le\theta_2$ that is symmetric about the equator. In the fiducial window, $\theta_{1,2}=90^\circ\mp22.5^\circ$. Inside the window, the guard cells beyond $r_{\max}$ and the last interior cells ($r\ge r_{\max}-0.1$) are reset at every step to the injection state:
\begin{equation}
\rho=\rho_\infty=1,\qquad c_{s}=c_{s,\infty}=0.05,\qquad
v_{\rm in}=0.1 .
\end{equation}
In P1--P9 the gas falls in radially and has zero angular momentum. In KS coordinates $\gamma_{r\phi}\neq0$, so $v^\phi=0$ does \emph{not} imply zero angular momentum. We therefore prescribe the covariant components, $v_r=-v_{\rm in}/\sqrt{\gamma^{rr}}$, $v_\theta=0$ and $v_\phi=0$ (so that $u_\phi=Wv_\phi=0$), and raise the index with $\gamma^{ij}$. The injected radial velocity is corrected for the radial shift, so that $u^r$ is the same as for the corresponding Boyer--Lindquist state. The sound speed fixes the pressure, $p_\infty=\rho_\infty c_{s,\infty}^2(\Gamma-1)/[\Gamma(\Gamma-1)-\Gamma c_{s,\infty}^2]=1.889\times10^{-3}$, i.e.\ $\Theta_\infty=p_\infty/\rho_\infty=1.889\times10^{-3}$. The corresponding Bondi radius $r_{\rm B}=M/c_{s,\infty}^2=400$ lies outside the domain, and the gas enters supersonically (Mach number $\simeq2$). In P10--P12 the injected gas also rotates: it enters with $u_\phi\simeq\ell\sin^2\theta$, where $\ell=-u_\phi/u_t$ on the equator is 1.0, 1.8 and 2.3.

Outside the window, the outer boundary is an outflow boundary: variables are copied from the last interior cell, and the radial velocity is limited so that $u^r=W(v^r-\beta^r/\alpha)\ge0$. Gas therefore cannot enter through the polar parts of the outer boundary, and jets propagating along either pole can leave the domain; the absorbing layer at $r>90\,M$ (Section~\ref{sec:outer}) prevents their reflection. Both poles are treated identically, so the set-up is mirror-symmetric about the equator. Equality of the northern and southern jet powers is therefore a further check on every run.

\subsection{Magnetic field}\label{sec:setup_field}

The field is a uniform vertical field, parallel to the spin axis, defined by the vector potential
\begin{equation}
A_\phi=\tfrac{1}{2}B_0\,r^{2}\sin^{2}\theta ,
\label{eq:Aphi}
\end{equation}
evaluated at cell corners. The face fields $\mathcal{B}^r=\partial_\theta A_\phi$ and $\mathcal{B}^\theta=-\partial_rA_\phi$ are obtained by differencing the corner values, so the initial field is divergence-free to round-off. The strength is set by the plasma beta of the injected gas, $\beta_0=p_\infty/(B_0^2/2)$, i.e.\ $B_0=\sqrt{2p_\infty/\beta_0}$. This gives $B_0=0.0615$, 0.0194 and 0.0061 for $\beta_0=1$ (P6), 10 (fiducial) and 100 (P7). The same field is imposed in the injection guard cells, so the inflowing gas carries vertical flux into the domain. Because the field is perpendicular to the radial inflow near the equator, it is advected inwards and accumulates near the hole. An optional toroidal component is available but is not used.

\subsection{Initial state}\label{sec:setup_init}

The grid is initially filled with the injection state: $\rho=\rho_\infty$ and $p=p_\infty$ inside the window, and $10^{-2}\rho_\infty$ and $10^{-2}p_\infty$ (the same temperature) outside it. The gas falls in radially at $v_{\rm in}$ for $r\ge3$ and is at rest relative to the normal observers at smaller radii. The vertical field of Equation~(\ref{eq:Aphi}) threads the whole grid. In the window the gas has $\beta=\beta_0$ and $\sigma_0=b^2/\rho=2\Theta_\infty/\beta_0$, i.e.\ $3.8\times10^{-4}$ for the fiducial $\beta_0=10$. Outside it, where the density is a hundred times lower, $\beta=\beta_0\rho_{\rm out}$ and $\sigma=\sigma_0/\rho_{\rm out}$ ($3.8\times10^{-2}$ for $\beta_0=10$). In P9 the whole grid has the window state. Starting from the injection state rather than from a tenuous static atmosphere avoids a highly magnetized initial transient. In a test with a static atmosphere of density $\rho=10^{-4}$ threaded by a field of comparable strength ($\sigma\approx15$ at $t=0$), the strongly magnetized initial transient could not be followed reliably with the present floors.

\subsection{Run catalogue}\label{sec:runs}

Table~\ref{tab:models} lists the science runs. P1 is the fiducial model ($a=0.9$, $\beta_0=10$). P2 repeats it at higher radial resolution ($\Delta r=0.048\,M$ instead of $0.064\,M$), and P1-AMR (Appendix~\ref{app:amr}, not listed in Table~\ref{tab:models}) repeats it to $t=250\,M$ with four levels of AMR, with cells up to 2.7 times smaller in $r$ and 2 times smaller in $\theta$. P3--P5 vary the spin ($a=0$, 0.99 and 0.5), so that with P1 the series covers $a=0$, 0.5, 0.9 and 0.99. P6 and P7 vary the field strength by two orders of magnitude in $\beta_0$. P8 and P9 vary the feeding geometry: a wider window, and injection over the whole sphere as a control. P10--P12 repeat P1 with a rotating supply, $\ell=1.0$, 1.8 and 2.3, and together with P1 ($\ell=0$) test how the angular momentum of the inflow affects flux accumulation and jet launching \citep[cf.][]{Kwan:2022cnw}. The inner boundary lies at $r_{\min}/\rp=0.70$--0.79, with 3.7 (P4) to 9 (P2, P3, P5) cells inside the horizon; for P4 ($a=0.99$), $r_{\min}=0.9$ lies between the inner horizon ($r_-=0.86$) and the event horizon ($\rp=1.14$). Snapshots are written every $50\,M$ up to $t=2000\,M$ and every $100\,M$ thereafter (Table~\ref{tab:setup}). The runs were evolved to $t=5140$ (P1), 3715 (P2), 5920 (P3), 5219 (P5), 4870 (P6), 5000 (P7), 5040 (P8), 2119 (P9), 4350 (P10), 4420 (P11) and $4170\,M$ (P12); P4 is analyzed up to $t=3800\,M$. P10--P12 also use the axis-consistent cell-centered $B^\theta$ of the Wald tests (Section~\ref{sec:t_wald_setup}).

\begin{table*}
\centering
\caption{Science runs: parameters that differ between the runs and the initial state that follows from them. All runs: Kerr--Schild coordinates, $M=1$, $r_{\max}=100\,M$, $\theta=0$--$\pi$, $N_\theta=256$, $\Gamma=4/3$, CFL $=0.3$. At $t=0$ the grid is filled with the injected gas: $\rho=1$ inside the feeding window and $\rho_{\rm out}=10^{-2}$ outside it (P9: $\rho=1$ everywhere), all at $\Theta_\infty=p/\rho=1.889\times10^{-3}$ ($c_{s,\infty}=0.05$); radial infall with $v_{\rm in}=0.1$ for $r\ge3\,M$, at rest relative to the normal observer for $r<3\,M$; angular momentum $u_\phi\simeq\ell\sin^2\theta$ ($\ell=0$ except P10--P12). The field is uniform and vertical, $A_\phi=\frac{1}{2}B_0r^2\sin^2\theta$, with $B_0=\sqrt{2p_\infty/\beta_0}$, so that $\beta=\beta_0$ and $\sigma_0=b^2/\rho=2\Theta_\infty/\beta_0$ in the window, and $\beta=\beta_0\rho_{\rm out}$, $\sigma=\sigma_0/\rho_{\rm out}$ outside it. During the evolution the density floor keeps $\sigma=b^2/\rho\le50$. The inner boundary lies inside the horizon at $r_{\min}\simeq0.7\,r_+$ (P4: $r_{\min}=0.9\,M=0.79\,r_+$, which keeps it outside the inner horizon $r_-=0.86\,M$), so that every run has a similar number of cells inside $r_+$; the accretion rate and energy flux at the hole are measured at $r\simeq1.1\,r_+$ (1.10--1.13\,$r_+$), the horizon flux just outside $r_+$. $r_+$: event horizon; $\Delta r=(r_{\max}-r_{\min})/N_r$; $N_{\rm in}$: number of cells inside $r_+$.}
\label{tab:models}
\footnotesize\resizebox{\textwidth}{!}{%
\begin{tabular}{llccccccccccc}
\toprule
ID & Purpose & $a$ & $r_+/M$ & $r_{\min}/M$ & $N_r\times N_\theta$ & $\Delta r/M$ & $N_{\rm in}$ & Feeding window & $\ell$ & $\beta_0$ & $B_0$ & $\sigma_0$ (window / outside) \\
\midrule
P1 & Fiducial & $0.9$ & 1.436 & 1 & $1536\times256$ & 0.0645 & 7 & $67.5^\circ$--$112.5^\circ$ & 0 & 10 & 0.0194 & $3.8\times10^{-4}$ / $3.8\times10^{-2}$ \\
P2 & Resolution & $0.9$ & 1.436 & 1 & $2048\times256$ & 0.0483 & 9 & $67.5^\circ$--$112.5^\circ$ & 0 & 10 & 0.0194 & $3.8\times10^{-4}$ / $3.8\times10^{-2}$ \\
P3 & Spin & $0$ & 2.000 & 1.4 & $1536\times256$ & 0.0642 & 9 & $67.5^\circ$--$112.5^\circ$ & 0 & 10 & 0.0194 & $3.8\times10^{-4}$ / $3.8\times10^{-2}$ \\
P4 & Spin & $0.99$ & 1.141 & 0.9 & $1536\times256$ & 0.0645 & 4 & $67.5^\circ$--$112.5^\circ$ & 0 & 10 & 0.0194 & $3.8\times10^{-4}$ / $3.8\times10^{-2}$ \\
P5 & Spin & $0.5$ & 1.866 & 1.31 & $1536\times256$ & 0.0643 & 9 & $67.5^\circ$--$112.5^\circ$ & 0 & 10 & 0.0194 & $3.8\times10^{-4}$ / $3.8\times10^{-2}$ \\
P6 & Field strength & $0.9$ & 1.436 & 1 & $1536\times256$ & 0.0645 & 7 & $67.5^\circ$--$112.5^\circ$ & 0 & 1 & 0.0615 & $3.8\times10^{-3}$ / $3.8\times10^{-1}$ \\
P7 & Field strength & $0.9$ & 1.436 & 1 & $1536\times256$ & 0.0645 & 7 & $67.5^\circ$--$112.5^\circ$ & 0 & 100 & 0.0061 & $3.8\times10^{-5}$ / $3.8\times10^{-3}$ \\
P8 & Feeding geometry & $0.9$ & 1.436 & 1 & $1536\times256$ & 0.0645 & 7 & $45^\circ$--$135^\circ$ & 0 & 10 & 0.0194 & $3.8\times10^{-4}$ / $3.8\times10^{-2}$ \\
P9 & Feeding geometry (control) & $0.9$ & 1.436 & 1 & $1536\times256$ & 0.0645 & 7 & all $\theta$ (spherical) & 0 & 10 & 0.0194 & $3.8\times10^{-4}$ / --- \\
P10 & Angular momentum & $0.9$ & 1.436 & 1 & $1536\times256$ & 0.0645 & 7 & $67.5^\circ$--$112.5^\circ$ & 1.0 & 10 & 0.0194 & $3.8\times10^{-4}$ / $3.8\times10^{-2}$ \\
P11 & Angular momentum & $0.9$ & 1.436 & 1 & $1536\times256$ & 0.0645 & 7 & $67.5^\circ$--$112.5^\circ$ & 1.8 & 10 & 0.0194 & $3.8\times10^{-4}$ / $3.8\times10^{-2}$ \\
P12 & Angular momentum & $0.9$ & 1.436 & 1 & $1536\times256$ & 0.0645 & 7 & $67.5^\circ$--$112.5^\circ$ & 2.3 & 10 & 0.0194 & $3.8\times10^{-4}$ / $3.8\times10^{-2}$ \\
\bottomrule
\end{tabular}}
\end{table*}

\section{Results}\label{sec:results}
 
Section~\ref{sec:r_p1} describes the fiducial run P1 and the resolution run P2. Sections~\ref{sec:r_spin} and \ref{sec:r_stall} compare the spins and describe the stall that ends the jet phase in every run, and Sections~\ref{sec:r_beta}, \ref{sec:r_feed} and \ref{sec:r_ell} vary the field strength, the feeding geometry and the angular momentum of the supply. Table~\ref{tab:psummary} collects the jet-phase averages of all runs. Throughout, $\Mdot_{\rm H}$ and $\Mdot_6$ are the accretion rates at $1.1\,\rp$ and $6\,M$, and $P_r=\langle\Mdot-\Edot\rangle$ is the outgoing power, without the rest mass, through the sphere of radius $r$ ($P_{30}$ at $30\,M$). The efficiencies are $\eta_6=\langle\Mdot-\Edot\rangle/\langle\Mdot\rangle$ at $6\,M$ and $\eta_{\rm H}=1-\langle\Edot\rangle/\langle\Mdot\rangle$ at $1.1\,\rp$, and $\PBZ$ is Equation~(\ref{eq:PBZ}) with the instantaneous horizon flux. The jet phase of a run is an interval of quasi-steady jets after $\phi_{\rm BH}$ has reached $\approx10$ and before the eruption (windows in Table~\ref{tab:psummary}); $t_{\rm stall}$ is the first time after the jet-phase window at which $\Mdot_{\rm H}$, in running means over $20\,M$, falls below half its jet-phase average (in P7 two dips of less than $20\,M$, at $t\approx3430$ and $3470\,M$, precede it). Because the floors add mass and energy inside $2\,M$, we quote rates, powers and efficiencies at $r\ge6\,M$ (Section~\ref{sec:r_stall}); the powers and efficiencies carry the 20--35\% resolution uncertainty of Appendix~\ref{app:amr}.

\subsection{The fiducial run P1}\label{sec:r_p1}

P1 ($a=0.9$, $\beta_0=10$, no angular momentum) is fed through the equatorial window $67.5^\circ\le\theta\le112.5^\circ$ at $\Mdot_{\rm inj}=4.77\times10^3$ and was evolved to $t=5140\,M$. Its first $250\,M$ are the uniform-grid run of the AMR test in Appendix~\ref{app:amr}. Figure~\ref{fig:p1_maps} shows the flow, Figure~\ref{fig:spin_time} (orange) its fluxes, and Table~\ref{tab:psummary} the averages over the jet phase. The evolution has four stages, which the other equatorially fed runs share (Sections~\ref{sec:r_spin} and \ref{sec:r_stall}).

\begin{figure*}[!t]
\centering
\includegraphics[width=\textwidth]{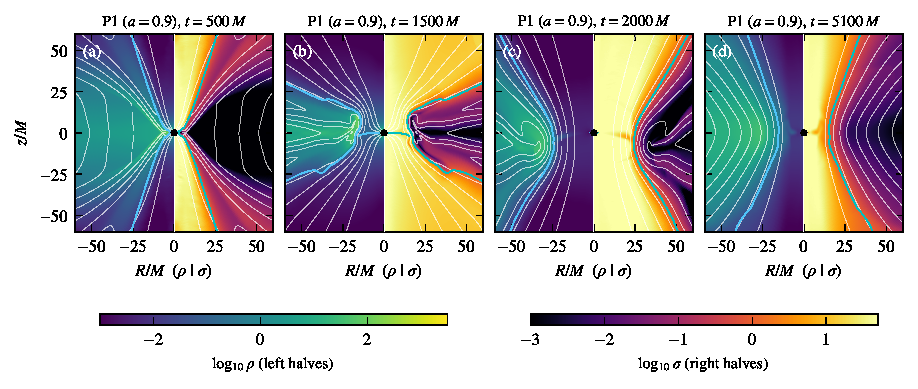}
\caption{The fiducial run P1 ($a=0.9$, equatorial feeding) at (a)~$t=500\,M$ (jets forming), (b)~$1500\,M$ (eruption), (c)~$2000\,M$ (evacuated magnetosphere) and (d)~$5100\,M$, for $r\le60\,M$. Each panel shows $\log_{10}\rho$ in its left half and $\log_{10}\sigma$ in its right half; the flow is axisymmetric, so the two halves are the same meridional plane. White lines: poloidal field lines (contours of $A_\phi$); blue/cyan line: $\sigma=1$; black disk: horizon.}
\label{fig:p1_maps}
\end{figure*}

\paragraph*{Filling ($t\lesssim700\,M$).} The window gas falls onto the hole along the equator and drags the vertical field with it. The accretion rate at $6\,M$ rises to $3.6\times10^3$ at $t=500\,M$, and the horizon flux to $\PhiH=427$. Magnetically dominated funnels form along both poles (Figure~\ref{fig:p1_maps}a) and already carry jets: at $t=500\,M$ the outgoing power at $30\,M$ is 460, 0.46 of $\PBZ$. $\phi_{\rm BH}$ reaches 10 at $t=700\,M$.

\paragraph*{Jets ($700\lesssim t\lesssim1400\,M$).} The gas reaches the hole through an equatorial belt, two thirds of the supply arriving at $6\,M$. The horizon flux grows at 0.91 per unit time, from 717 at $t=800\,M$ to 1170 at $1300\,M$, and $\phi_{\rm BH}$ from 12 to 17. The jet power grows with it, from $2.1\times10^3$ to $6.4\times10^3$ at $30\,M$, at 0.75--0.86 of $\PBZ$. Averaged over $800\le t\le1300\,M$, $\Mdot=3.13\times10^3$ at $6\,M$ and the outgoing power is 4147, 4041 and 3836 at $r=6$, 12 and $30\,M$, so 93\% of it reaches $30\,M$ and $\eta_6=1.33$.

\paragraph*{Eruption ($1400\lesssim t\lesssim2000\,M$).} The horizon flux peaks at $\PhiH=1202$ ($\phi_{\rm BH}=19.5$) at $t=1350\,M$. The accretion rate at the hole falls below half its jet-phase value at $t=1429\,M$, the gas near the hole is expelled ($\Mdot=-7.0\times10^3$ at $12\,M$ and $-5.3\times10^3$ at $30\,M$), and the jet power peaks at $7.6\times10^3$ at $6\,M$ before it collapses. During the eruption the two hemispheres differ (Figure~\ref{fig:p1_maps}b; the jet powers at $30\,M$ differ by 20\% at $t=1500\,M$). The horizon loses its flux, to $\PhiH\approx12$ at $t=2000\,M$.

\paragraph*{Evacuated magnetosphere ($t\gtrsim2000\,M$).} For the remaining $3100\,M$ the hole sits in a magnetically dominated region. Its equatorial edge ($\beta<1$) lies at $53\,M$ at $t=2000\,M$ and recedes to $21$--$27\,M$ after $t=3000\,M$, where the injected gas collects ($\rho\approx16$--33 at $30\,M$). The gas does not reach the hole: the accretion rate there is 0.2--1.2, of the order of the floor mass added inside $10\,M$, the horizon flux stays at $\PhiH\approx9$--23, and there is no jet.

\begin{figure}[!t]
\centering
\includegraphics[width=\columnwidth]{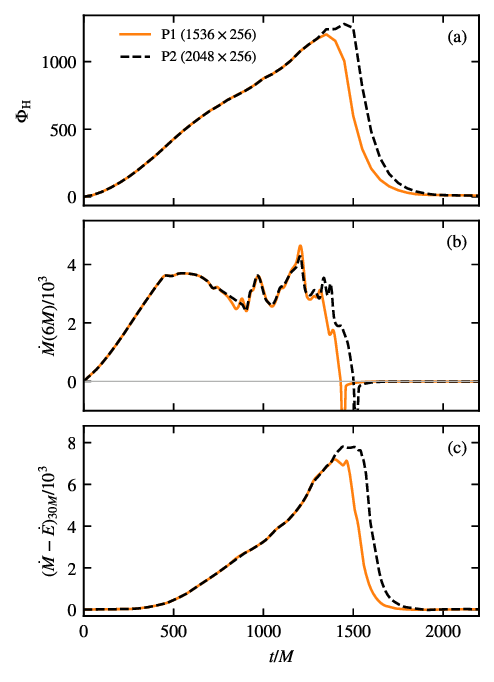}
\caption{Radial resolution: P1 ($1536\times256$, orange) and P2 ($2048\times256$, dashed). (a)~Horizon flux; (b)~accretion rate at $6\,M$; (c)~outgoing power at $30\,M$. Running means over $20\,M$.}
\label{fig:p1p2}
\end{figure}

\paragraph*{Radial resolution (P2).} P2 repeats P1 with 2048 instead of 1536 radial cells ($\Delta r=0.048\,M$ instead of $0.064\,M$) and was evolved to $t=3715\,M$ (Figure~\ref{fig:p1p2}). Up to $t=1250\,M$ the horizon flux of the two runs agrees to 0.2\% and the accretion rate at $10\,M$ to 6\% at every output. Averaged over the jet phase, $800\le t\le1300\,M$, P2 gives $\Mdot=3.22\times10^3$ at $6\,M$ (3\% above P1), an outgoing power of 4480, 4365 and 4145 at $r=6$, 12 and $30\,M$ (8\% above P1), $\eta_6=1.39$ (P1: 1.33), and $P_{30}/\PBZ=0.76$--0.85 (P1: 0.75--0.86); the horizon flux grows at nearly the same rate, 0.91 per unit time (Table~\ref{tab:psummary}). The eruption comes slightly later and at a slightly higher flux in P2: $\PhiH$ peaks at 1279 at $t=1450\,M$ (P1: 1202 at $1350\,M$), and $t_{\rm stall}=1509\,M$ (P1: $1429\,M$). After the eruption P2 also ends in an evacuated magnetosphere, with $\PhiH\approx7$--16 and an accretion rate at the hole of 0.1--0.6. The jet-phase quantities of P1 are thus converged in the radial direction to better than 10\%, and the timing of the eruption to about 6\%. The resolution across the jet matters more: the AMR run of Appendix~\ref{app:amr}, which refines both directions near the hole, gives a 20--35\% lower jet power near the jet base. In P2 the relative divergence stays below $1.2\times10^{-12}$ and the primitive recovery never fails.

\subsection{Equatorial feeding and black-hole spin: runs P3, P5, P1 and P4}\label{sec:r_spin}

\begin{figure*}[!t]
\centering
\includegraphics[width=\textwidth]{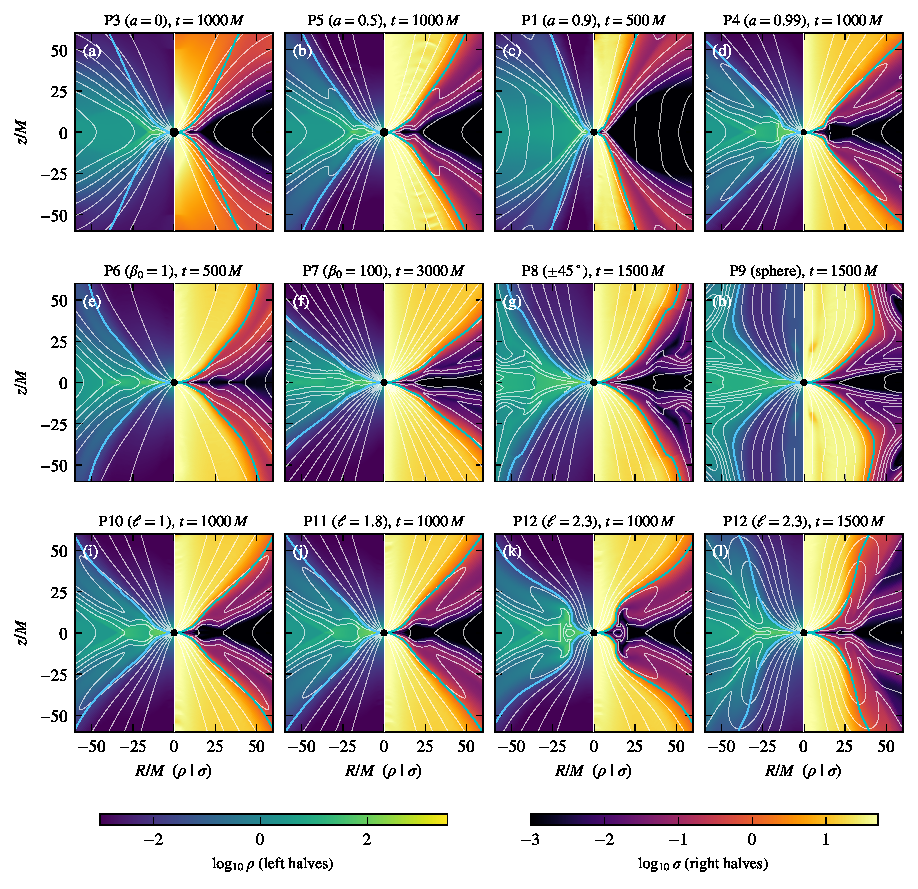}
\caption{All science runs in the jet phase (P1 at the onset of its jets), for $r\le60\,M$. (a)--(d)~Spin series P3, P5, P1 and P4; (e),~(f)~field strength, P6 and P7; (g),~(h)~feeding geometry, P8 and P9; (i)--(l)~angular momentum of the supply, P10, P11 and P12 in its first jet phase (k) and after the burst (l). P1 is shown at $t=500\,M$, when its jets are forming. Halves and lines as in Figure~\ref{fig:p1_maps}.}
\label{fig:jet_gallery}
\end{figure*}

\begin{figure*}[!t]
\centering
\includegraphics[width=\textwidth]{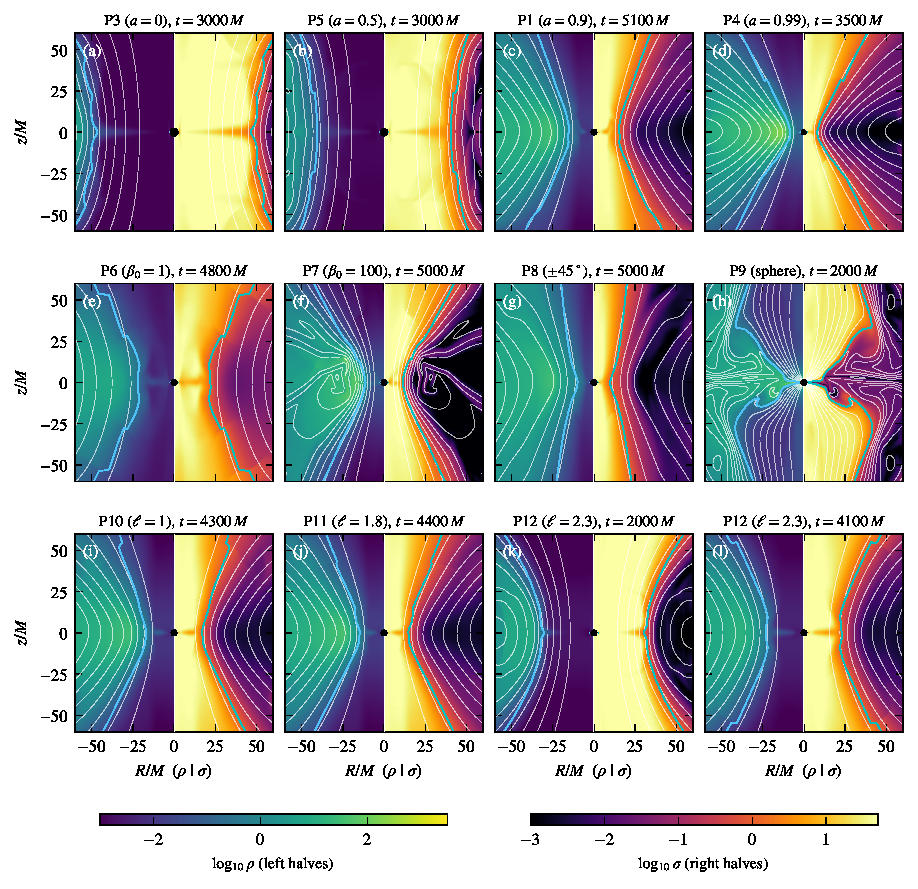}
\caption{All science runs after the eruption, for $r\le60\,M$. (a)--(d)~P3 and P5 at $t=3000\,M$, P1 at $5100\,M$ and P4 at $3500\,M$ (refilling); (e)--(h)~P6 at $4800\,M$, P7 at $5000\,M$ (refilling), P8 at $5000\,M$, and P9 at $2000\,M$, during its eruption; (i)--(l)~P10 at $4300\,M$, P11 at $4400\,M$, and P12 at 2000 and $4100\,M$. Halves and lines as in Figure~\ref{fig:p1_maps}.}
\label{fig:post_gallery}
\end{figure*}

\begin{figure}[!t]
\centering
\includegraphics[width=\columnwidth]{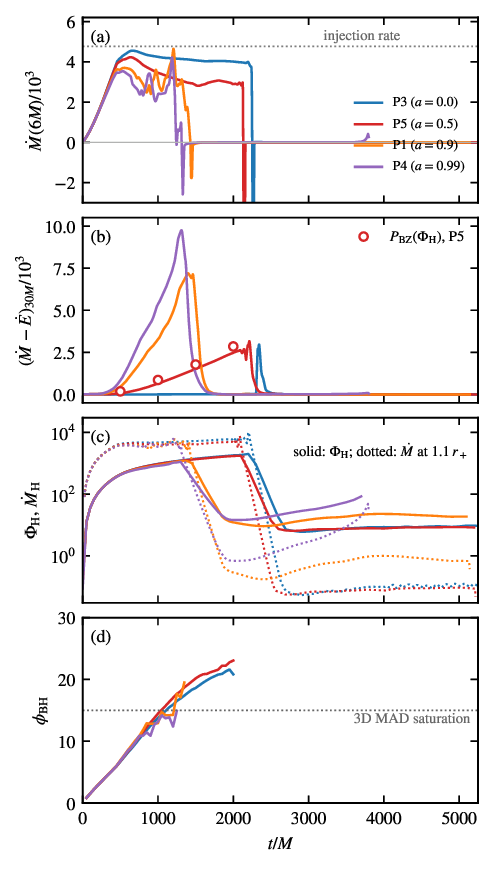}
\caption{P3 ($a=0$, blue), P5 ($a=0.5$, red), P1 ($a=0.9$, orange) and P4 ($a=0.99$, purple; shown to $t=3800\,M$). (a)~Accretion rate at $6\,M$; the dotted line is the injection rate, and the outflows during the eruptions are off scale. (b)~Outgoing power $\Mdot-\Edot$ at $30\,M$, with $\PBZ$ from the horizon flux of P5 (circles). (c)~Horizon flux (solid) and accretion rate at $1.1\,\rp$ (dotted). (d)~$\phi_{\rm BH}$ up to the eruption; the dotted line is the three-dimensional MAD value. Time series are running means over $20\,M$.}
\label{fig:spin_time}
\end{figure}

P3 ($a=0$), P5 ($a=0.5$), P1 ($a=0.9$) and P4 ($a=0.99$) share the feeding of P1 and differ only in the spin of the hole. P3 was evolved to $t=5920\,M$ and P5 to $t=5219\,M$; we analyze P4 up to $t=3800\,M$. Figure~\ref{fig:jet_gallery}(a--d) shows the four runs in the jet phase and Figure~\ref{fig:post_gallery}(a--d) after the eruption, Figure~\ref{fig:spin_time} the fluxes of all four runs, and Table~\ref{tab:psummary} the jet-phase averages. All four pass through the stages of P1; here we compare the first two.

\paragraph*{Filling.} At $t=500\,M$ the accretion rate at $6\,M$ is $4.2\times10^3$ (P3), $4.0\times10^3$ (P5), $3.6\times10^3$ (P1) and $3.5\times10^3$ (P4), and $\phi_{\rm BH}$ reaches 10 at $t\approx700$--$750\,M$ in all four runs. The faster the hole spins, the earlier the jets switch on: at $t=500\,M$ the outgoing power at $30\,M$ is 0, 66, 460 and 830.

\paragraph*{Flux accumulation.} Magnetically dominated funnels fill the polar regions; at $r=20\,M$ and $t=1000\,M$ they reach $54^\circ$ (P3), $62^\circ$ (P5) and $54^\circ$ (P4) from the axis, and in P3 and P5 $69^\circ$ and $75^\circ$ at $t=2000\,M$ (Figure~\ref{fig:jet_gallery}a,b,d). The horizon flux grows almost linearly, at 0.85 (P3), 0.78 (P5), 0.90 (P1) and 0.91 (P4) per unit time. At $t=1000\,M$ it is $\PhiH=956$, 941, 876 and 823; in P3 and P5 it reaches 1813 and 1716 at $t=2000\,M$, and $\phi_{\rm BH}$ rises from 14 to 21 and 23, well beyond the three-dimensional saturation value $\approx15$ (Figure~\ref{fig:spin_time}c,d). The flux on the hole is thus set mainly by the field brought in by the supply; at a given time it differs by less than 15\% between the four spins.

\begin{figure*}[!t]
\centering
\includegraphics[width=\textwidth]{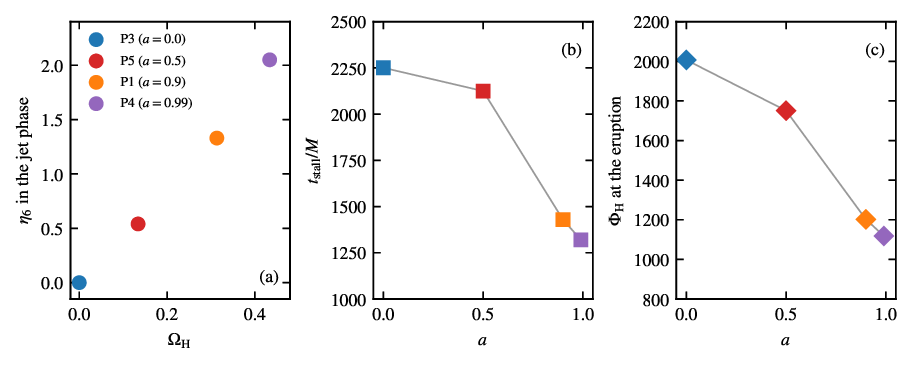}
\caption{Spin trends of the equatorially fed runs. (a)~Jet efficiency $\eta_6$ in the jet phase against $\OmH$. (b)~Time at which the accretion rate at the hole falls below half its jet-phase value. (c)~Horizon flux at the onset of the eruption.}
\label{fig:spin_trends}
\end{figure*}

The spin decides whether this flux produces a jet. In P3 the funnels carry no energy. Averaged over $1000\le t\le2000\,M$, the outgoing power at $30\,M$ is 1.4, i.e.\ $3\times10^{-4}$ of $\Mdot$ at $6\,M$; the field lines of a non-rotating hole are not wound up, and the magnetically dominated funnels are static. The small outgoing fluxes measured closer to the hole (67 at $6\,M$, 26 at $12\,M$) decrease outwards and are not carried to large radii. In P5, P1 and P4 the funnels are jets, and their power grows with the horizon flux (Figure~\ref{fig:spin_time}b). In P5 the power at $30\,M$ is 650, 1520 and 2480 at $t=1000$, 1500 and $2000\,M$; averaged over $1000\le t\le2000\,M$ it is 1642, 1589 and 1529 at $r=6$, 12 and $30\,M$, and $\eta_6=0.54$. In P4 the power at $30\,M$ rises from $3.1\times10^3$ at $t=750\,M$ to $5.4\times10^3$ at $1000\,M$ and $9.7\times10^3$ at $1300\,M$; averaged over $800\le t\le1200\,M$ it is 5684, 5545 and 5333 at $r=6$, 12 and $30\,M$, and $\eta_6=2.05$: the jets carry twice the rest-mass energy accreted at $6\,M$. In every spinning run 93--94\% of the power at $6\,M$ reaches $30\,M$, and during the jet phase the northern and southern jet powers agree to better than $2\times10^{-3}$. The efficiency rises steeply with the spin: $\eta_6=0.02$ (not carried to large radii), 0.54, 1.33 and 2.05 for $a=0$, 0.5, 0.9 and 0.99 (Figure~\ref{fig:spin_trends}a). The jets also lower the accretion rate at $6\,M$, from $4.10\times10^3$ in P3 to $3.05\times10^3$, $3.13\times10^3$ and $2.77\times10^3$ in P5, P1 and P4.

\begin{figure*}[!t]
\centering
\includegraphics[width=0.92\textwidth]{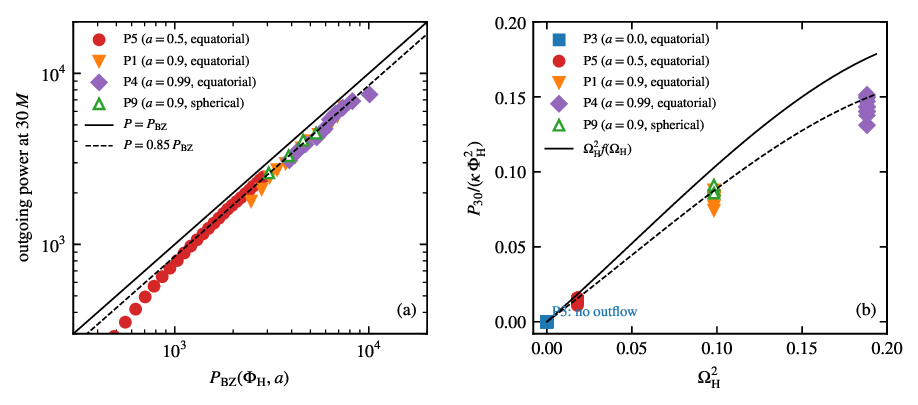}
\caption{Jet power and spin. (a)~Outgoing power at $30\,M$ against $\PBZ$ from the horizon flux and spin, every $50\,M$ during the jet phase of P5 ($750\le t\le2050\,M$), P1 ($750\le t\le1350\,M$) and P4 ($750\le t\le1250\,M$), and at the output times $900\le t\le1800\,M$ of P9 (P3 has no outflow). Solid: $P=\PBZ$; dashed: $P=0.85\,\PBZ$. (b)~The same power divided by $\kappa\PhiH^2$, against $\OmH^2$, for all five runs; the lines are $\OmH^2f(\OmH)$ and 0.85 times it.}
\label{fig:spin_bz}
\end{figure*}

\paragraph*{Spin dependence of the jet power.} Figure~\ref{fig:spin_bz} combines the four equatorially fed runs with the spherically fed P9 ($a=0.9$, Section~\ref{sec:r_p9}). In all of them, the power that reaches $30\,M$ follows Equation~(\ref{eq:PBZ}) with the instantaneous horizon flux. Once the jets are established, $P_{30}/\PBZ$ is 0.75--0.87 for P5, 0.75--0.86 for P1 and P4, and 0.84--0.89 for P9, and the power vanishes at $\OmH=0$. At a given flux the power scales as $\OmH^2f(\OmH)$: by a factor 5.6 from $a=0.5$ to 0.9 and 9.6 from $a=0.5$ to 0.99, and the spherically fed P9 lies on the same relation as the equatorially fed runs. The feeding geometry sets how much flux the hole collects and how much gas it accretes; the spin sets how that flux is turned into jet power.

\subsection{The stall: magnetic eruption and an evacuated magnetosphere}\label{sec:r_stall}

\paragraph*{Eruption.} The flux accumulation ends abruptly in all four runs. The horizon flux peaks at $\PhiH=2007$ at $t=2200\,M$ (P3), 1751 at $t=2100\,M$ (P5), 1202 at $t=1350\,M$ (P1) and 1118 at $t=1300\,M$ (P4). The accretion rate at the hole then falls below half its jet-phase value, at $t=2251$, 2125, 1429 and $1320\,M$, and the gas near the hole is expelled. The accretion rate becomes strongly negative: at $12\,M$ it reaches $-2.0\times10^4$ (P3), $-1.7\times10^4$ (P5), $-7.0\times10^3$ (P1) and $-7.8\times10^3$ (P4). In P3 and P5 the expelled gas carries an outgoing energy flux of up to $4.7\times10^3$ and $5.3\times10^3$ at $12\,M$. In P3, which has no spin, this energy can only come from the magnetic energy stored in the compressed field near the hole. The horizon then loses its flux: $\PhiH$ falls by about two orders of magnitude within 400--700$\,M$, to 6--23 (Figure~\ref{fig:spin_time}c).

The eruption comes earlier and at a lower flux the faster the hole spins (Figure~\ref{fig:spin_trends}b,c): $\PhiH$ at the onset is 2007, 1751, 1202 and 1118, and $\phi_{\rm BH}$ about 21--23, 23--26, 19.5 and 15, for $a=0$, 0.5, 0.9 and 0.99. P9 ($a=0.9$, spherical feeding) erupts at $\PhiH=1016$ (Section~\ref{sec:r_p9}). The inflow is stopped by the pressure of the field near the hole; in the spinning runs the jets add the pressure of their wound-up field, which grows as $\OmH^2\PhiH^2$, so the inflow is stopped at a smaller flux.

\paragraph*{Evacuated magnetosphere.} After the eruption the hole sits in a magnetically dominated region that the gas does not enter, and its size also falls with the spin. In P3 and P5 it is a cavity of radius $\approx45$--$60\,M$ (Figure~\ref{fig:post_gallery}a,b). On the equator the density is $\rho\approx10^{-3}$--$10^{-1}$ and $\beta\approx10^{-3}$--0.04 between 10 and $40\,M$, and $\sigma>1$ at all angles at $20\,M$; the injected gas collects outside, at $\rho\approx5$--8 between 60 and $70\,M$. The horizon keeps a small flux, $\PhiH\approx6$--10, and the accretion rate at the hole is $\approx0.06$--0.15, five orders of magnitude below its value in the jet phase and equal to the mass added by the floors inside $10\,M$ ($\approx0.12$ per unit time): no injected gas reaches the hole. This state lasts until the end of both runs, for $3400\,M$ (P3) and $2700\,M$ (P5). In P1 the equatorial edge of the evacuated region recedes from $53\,M$ to 21--$27\,M$, but the gas still does not reach the hole in the remaining $3100\,M$ (Section~\ref{sec:r_p1}).

In P4 the evacuated region is smaller and conical, and it refills (Figure~\ref{fig:post_gallery}d). The equatorial region with $\beta<1$ reaches $37\,M$ at $t=2000\,M$, but the expelled gas stays in a thick equatorial body beyond $\approx20\,M$ ($\rho\approx33$ at $30\,M$). This gas then moves back in: the edge of the $\beta<1$ region recedes to $17\,M$ at $t=3000\,M$ and $12\,M$ at $3500\,M$, the equatorial density at $10\,M$ rises from 0.02 to 0.7 and 34, and the accretion rate at $10\,M$ from zero to $1.1\times10^2$ at $t=3500\,M$ and $1.5\times10^3$ at $3700\,M$. The horizon collects flux again, from $\PhiH=15$ at $t=2000\,M$ to 55 at $3500\,M$ and 85 at $3700\,M$. In P4 the stall is therefore temporary: about $2000\,M$ after the eruption the gas refills the magnetosphere and the accretion resumes.

\paragraph*{Comparison with spherical feeding.} P9 enters the same sequence at $t\approx2000\,M$ (Section~\ref{sec:r_p9}, phase IV): its accretion rate at the hole falls below half its phase-III value at $t=2004\,M$, the equatorial magnetosphere expands to $49\,M$, and the horizon loses 72\% of its flux before the run ends. A stall thus follows the flux accumulation in every run: for all spins, both radial resolutions (P2 erupts $80\,M$ later than P1, Section~\ref{sec:r_p1}), all three field strengths (P6 and P7, Section~\ref{sec:r_beta}), all three feeding geometries (P8 and P9, Section~\ref{sec:r_feed}) and all four angular momenta of the supply (P10--P12, Section~\ref{sec:r_ell}). In P12, whose supply carries 92\% of the angular momentum of the innermost stable orbit, the rotation of the gas, which carries part of its weight, causes a first, earlier stall at a lower flux.

\paragraph*{Why the hole stalls.} In three dimensions, flux that exceeds the MAD value escapes through non-axisymmetric interchange modes and flux eruptions, and the accretion continues at $\phi_{\rm BH}\approx15$ \citep{Tchekhovskoy:2011zx,McKinney:2012vh,Chatterjee:2022mxg}. In axisymmetry the gas can reach the hole only by pushing the field ahead of it, so the flux keeps growing until the magnetic pressure, and in the spinning runs the jet pressure, stops the inflow. The stored flux is then released at once, the gas near the hole is expelled, and the field relaxes into a region that the inflow cannot enter for a long time. The stall is thus a property of the axisymmetric problem. The jet properties we quote are those of the jet phase, before the stall; the three-dimensional MUCUR code can test whether the eruption becomes a sequence of smaller, non-axisymmetric flux eruptions. Section~\ref{sec:r_3d} compares the jet phases with three-dimensional simulations.

\paragraph*{Numerical quality.} The relative divergence stays below $2.6\times10^{-13}$ (P3), $5.0\times10^{-13}$ (P5), $2.8\times10^{-13}$ (P1) and $1.1\times10^{-13}$ (P4), and the primitive recovery never fails. As in P9, the magnetization ceiling acts near the hole once the funnels form. In the jet phase the floors add mass at $2.5\times10^3$ (P3), $2.9\times10^3$ (P5), $2.6\times10^3$ (P1) and $3.8\times10^3$ (P4) per unit time inside $2\,M$, so part of $\Mdot$ at $1.1\,\rp$ is floor material: it exceeds $\Mdot$ at $6\,M$ by $1.0$--$1.3\times10^3$ in all four runs. Inside $2\,M$ the floors also change the energy, by an amount larger than the jet power in P4. We therefore quote accretion rates, powers and efficiencies at $r\ge6\,M$, where the power is conserved to within 6--7\% between 6 and $30\,M$. Between 2 and $10\,M$ the floors change the energy flux by less than 1\% of the jet power. Beyond $10\,M$ the floor bookkeeping records an energy loss of 80 (P5), 74 (P1) and 76\% (P4) of the jet power at $30\,M$, but only 1.7 per unit time in P3, which has no jet: this term is the jet energy removed at the outer boundary. During the eruptions the temperature ceiling ($\Theta\le10$) acts in the expelled gas.

\begin{table*}
\centering
\caption{Summary of the P runs. Averages over the jet-phase window given; $\Mdot_{\rm H}$ and $\Mdot_6$: accretion rates at $1.1\,\rp$ and $6\,M$; $\PhiH$ and $\phi_{\rm BH}=\PhiH/\sqrt{\Mdot_{\rm H}}$ at the start and end of the window; $P_{30}$: outgoing power $\langle\Mdot-\Edot\rangle$ at $30\,M$; $\eta_6=\langle\Mdot-\Edot\rangle/\langle\Mdot\rangle$ at $6\,M$; $\eta_{\rm H}=1-\langle\Edot\rangle/\langle\Mdot\rangle$ at $1.1\,\rp$; $P_{30}/\PBZ$ during the window; $t_{\rm stall}$: first time after the window at which $\Mdot_{\rm H}$ falls below half its average in the window. P2 is P1 at higher radial resolution; P6 and P7 have $\beta_0=1$ and 100; P8 is fed through $45^\circ\le\theta\le135^\circ$ instead of $67.5^\circ\le\theta\le112.5^\circ$, P9 through the whole outer boundary. P10, P11 and P12 have a rotating supply with $\ell=1.0$, 1.8 and 2.3; for P12 the window is its first jet phase. $^{a}$Outgoing flux at $6\,M$ that is not carried to large radii; $P_{30}/\Mdot_6=3\times10^{-4}$.}
\label{tab:psummary}
\footnotesize
\begin{tabular}{lcccrrccrrrcc}
\toprule
Run & $a$ & feeding & window ($M$) & $\Mdot_{\rm H}$ & $\Mdot_6$ & $\PhiH$ & $\phi_{\rm BH}$ & $P_{30}$ & $\eta_6$ & $\eta_{\rm H}$ & $P_{30}/\PBZ$ & $t_{\rm stall}/M$\\
\midrule
P3 & 0    & equatorial & 1000--2000 & 5295 & 4101 & 956--1813 & 13.8--20.8 & 1.4  & $0.016^{a}$ & --- & --- & 2251\\
P5 & 0.5  & equatorial & 1000--2000 & 4333 & 3051 & 941--1716 & 14.5--23.1 & 1529 & 0.54 & 0.48 & 0.75--0.87 & 2125\\
P1 & 0.9  & equatorial & 800--1300  & 4114 & 3129 & 717--1170 & 11.8--17.1 & 3836 & 1.33 & 1.13 & 0.75--0.86 & 1429\\
P2 & 0.9  & equatorial & 800--1300  & 4337 & 3221 & 716--1172 & 11.7--16.1 & 4145 & 1.39 & 1.17 & 0.76--0.85 & 1509\\
P6 & 0.9  & equatorial & 400--700   & 2424 & 1432 & 735--1077 & 15.0--23.4 & 4151 & 3.21 & 2.16 & 0.68--0.91 & 728\\
P7 & 0.9  & equatorial & 2000--3500 & 3794 & 2856 & 652--1079 & 10.2--19.0 & 3750 & 1.34 & 1.08 & 0.77--0.89 & 3571\\
P4 & 0.99 & equatorial & 800--1200  & 3981 & 2773 & 678--1041 & 10.9--12.4 & 5333 & 2.05 & 1.62 & 0.75--0.86 & 1320\\
P10 & 0.9 & equatorial, $\ell=1$ & 800--1300 & 4045 & 3102 & 696--1172 & 12.3--15.9 & 3853 & 1.35 & 1.16 & 0.80--0.86 & 1480\\
P11 & 0.9 & equatorial, $\ell=1.8$ & 800--1300 & 3953 & 2990 & 668--1146 & 11.4--18.2 & 3748 & 1.36 & 1.16 & 0.81--0.89 & 1411\\
P12 & 0.9 & equatorial, $\ell=2.3$ & 700--1000 & 2317 & 1598 & 561--718 & 10.0--18.2 & 2036 & 1.37 & 1.05 & 0.82--0.89 & 1050\\
P8 & 0.9  & wide equatorial & 800--1600 & 4010 & 2759 & 718--1241 & 10.2--19.0 & 4680 & 1.78 & 1.35 & 0.64--0.89 & 1883\\
P9 & 0.9  & spherical  & 1000--1750 & 2543 & 1639 & 748--991  & 14.1--19.0 & 3654 & 2.28 & 1.59 & 0.84--0.89 & 2004\\
\bottomrule
\end{tabular}
\end{table*}

\subsection{Field strength: runs P6 and P7}\label{sec:r_beta}

\begin{figure}[!t]
\centering
\includegraphics[width=\columnwidth]{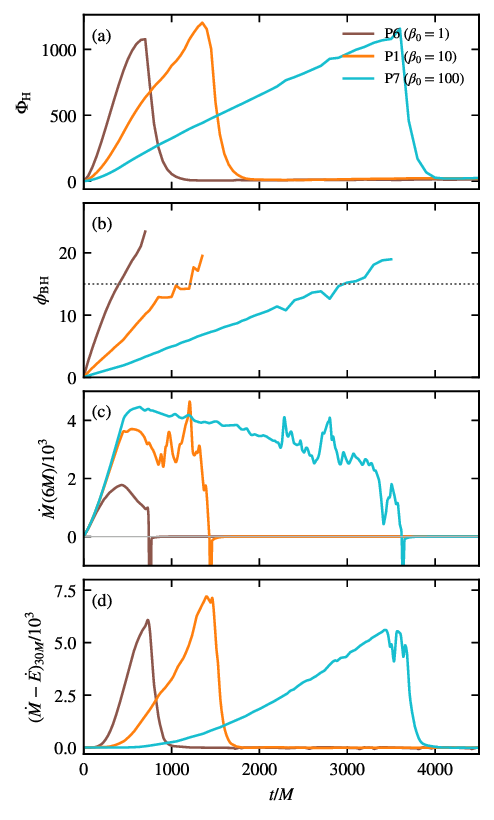}
\caption{Field strength: P6 ($\beta_0=1$, brown), P1 ($\beta_0=10$, orange) and P7 ($\beta_0=100$, cyan). (a)~Horizon flux; (b)~$\phi_{\rm BH}$ up to the eruption, with the three-dimensional MAD value (dotted); (c)~accretion rate at $6\,M$; (d)~outgoing power at $30\,M$. Running means over $20\,M$.}
\label{fig:beta_time}
\end{figure}

\begin{figure*}[!t]
\centering
\includegraphics[width=\textwidth]{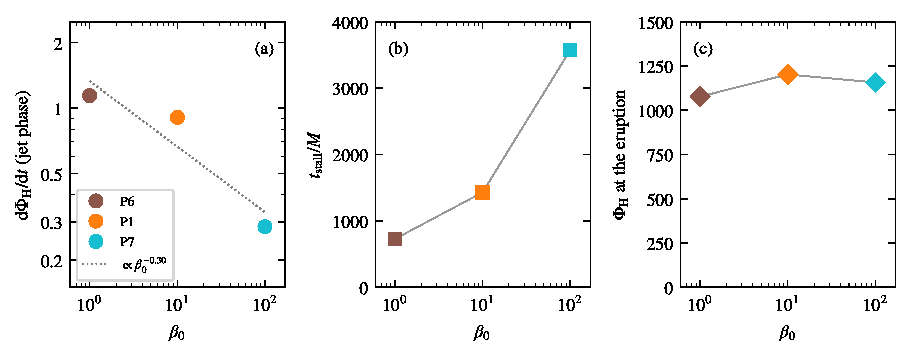}
\caption{Field-strength trends for $a=0.9$ (P6, P1, P7). (a)~Growth rate of the horizon flux over the jet-phase windows of Table~\ref{tab:psummary}, with a power-law fit (dotted, $\propto\beta_0^{-0.30}$); (b)~time at which the accretion rate at the hole falls below half its jet-phase value; (c)~horizon flux at the onset of the eruption.}
\label{fig:beta_trends}
\end{figure*}

P6 and P7 repeat P1 with ten times more and ten times less magnetic pressure in the supply: $\beta_0=1$ and 100 instead of 10, so that the injected field is $\sqrt{10}$ times stronger and weaker, respectively (Table~\ref{tab:models}). P6 was evolved to $t=4870\,M$ and P7 to $t=5000\,M$. Figures~\ref{fig:jet_gallery}(e,f) and \ref{fig:post_gallery}(e,f) show the flows, Figure~\ref{fig:beta_time} compares the three runs, and Figure~\ref{fig:beta_trends} summarizes the trends.

\paragraph*{Flux accumulation.} The supply field reaches the hole with the gas: at $t=100$--$500\,M$ the horizon flux of P6 is 2.2--3.0 times and that of P7 0.32--0.33 times that of P1, close to the ratios $\sqrt{10}$ and $1/\sqrt{10}$ of the injected fields. Over the jet-phase windows of Table~\ref{tab:psummary}, the flux grows at 1.14 (P6), 0.91 (P1) and 0.285 (P7) per unit time, a factor of four over two decades in $\beta_0$, roughly as $\beta_0^{-0.30}$ (Figure~\ref{fig:beta_trends}a). In P1 and P7 the growth is almost linear; in P6 it slows from about 2 per unit time at $t=400\,M$ to 0.1 just before the stall. $\phi_{\rm BH}$ reaches 10 at $t=250$, 700 and $2000\,M$, and 15 at $t=450$, 1250 and $3000\,M$ (Figure~\ref{fig:beta_time}a,b). The stronger field also holds back the gas: in P6 the accretion rate at $6\,M$ stays below $1.8\times10^3$, about half that of P1 and P7, and it falls as the flux accumulates (Figure~\ref{fig:beta_time}c).

\paragraph*{Jet phases.} In all three runs the jet power follows the horizon flux (Figure~\ref{fig:beta_time}d). In P6, the power at $30\,M$ grows from 160 at $t=200\,M$ to $5.8\times10^3$ at $t=700\,M$, at 0.68--0.91 of $\PBZ$ over $400\le t\le700\,M$. Averaged over this window, $\Mdot=1.43\times10^3$ at $6\,M$ and the outgoing power is 4603, 4449 and 4151 at $r=6$, 12 and $30\,M$ (90\% reaches $30\,M$), so $\eta_6=3.2$. In P7 the jets grow slowly, from 250 at $t=1000\,M$ to $1.8\times10^3$ at $2000\,M$ and $5.5\times10^3$ at $3400\,M$, at 0.79--0.89 of $\PBZ$ over $2000\le t\le3400\,M$. Averaged over $2000\le t\le3500\,M$, $\Mdot=2.86\times10^3$ at $6\,M$ and the outgoing power is 3820, 3799 and 3750 (98\% reaches $30\,M$), so $\eta_6=1.34$, the same as in P1. The efficiency of P6 is higher because its flux is higher relative to its accretion rate: $\phi_{\rm BH}$ is 15--23 in its jet phase, against 12--17 in P1 and 10--19 in P7 (Table~\ref{tab:psummary}). In the jet phases of P6 and P7 the $\sigma>1$ region at $r=20\,M$ reaches $59^\circ$--$70^\circ$ from the axis, and the northern and southern jet powers agree to better than $3\times10^{-3}$.

\paragraph*{The stall.} The horizon flux peaks at $\PhiH=1077$ at $t=700\,M$ (P6), 1202 at $1350\,M$ (P1) and 1157 at $3600\,M$ (P7), and the accretion rate at the hole falls below half its jet-phase value at $t=728$, 1429 and $3571\,M$ (Figure~\ref{fig:beta_trends}b,c). The gas near the hole is then expelled: at $12\,M$, $\Mdot$ reaches $-1.2\times10^4$ (P6) and $-6.2\times10^3$ (P7). The supply field thus changes the time to the stall by a factor of five, but not the flux at which it occurs, which stays at $\PhiH\approx1080$--1200; the time to reach it is set by the mean growth rate up to the stall, $\PhiH/t_{\rm stall}=1.48$, 0.84 and 0.32 per unit time, which scales roughly as $\beta_0^{-0.33}$. Because the growth in P6 slows before the stall, its jet-phase rate in panel~(a) is lower than this mean rate. Together with the spin series (Section~\ref{sec:r_stall}), this shows that the stall occurs when the horizon has collected a critical flux, which depends on the spin but not on how fast the flux arrives. The feeding geometry changes it by up to 15\% (P8: $+13\%$, P9: $-15\%$; Section~\ref{sec:r_feedcmp}), and a supply that is partly supported by its rotation stalls earlier (P12, Section~\ref{sec:r_ell}).

\paragraph*{After the eruption.} In P6 the horizon flux falls to $\PhiH\approx5$--15 and the accretion rate at the hole to 0.07--0.55, of the order of the floor mass added inside $10\,M$. The equatorial edge of the evacuated region ($\sigma<1$ outside) lies at $36\,M$ at $t=1500\,M$ and recedes to $22\,M$ at $4800\,M$, while the equatorial density at $40\,M$ rises from 0.2 to 7.9: the gas returns towards the hole but does not reach it within $4100\,M$. In P7 the evacuated region is smaller. Its equatorial edge lies at $18\,M$ at $t=4000\,M$ and $11\,M$ at $5000\,M$, the equatorial density at $10\,M$ rises from 0.01 to 0.75, and the horizon keeps $\PhiH\approx20$--35 with an accretion rate of 0.9--2.5: in P7 the gas is close to refilling the magnetosphere when the run ends (Figure~\ref{fig:post_gallery}f).

\paragraph*{Numerical quality.} The relative divergence stays below $3.6\times10^{-13}$ (P6) and $1.9\times10^{-13}$ (P7), and the primitive recovery never fails. In the jet phase the floor bookkeeping beyond $10\,M$ records an energy loss of 68 (P6) and 85\% (P7) of the jet power at $30\,M$, as in the other runs. In P6, after the eruption, when the cavity is filled with low-density, strongly magnetized gas, it records instead a net gain of $\approx8\times10^2$ per unit time; this does not affect the jet-phase quantities.

\subsection{Feeding geometry: runs P8 and P9}\label{sec:r_feed}

\begin{figure}[!t]
\centering
\includegraphics[width=\columnwidth]{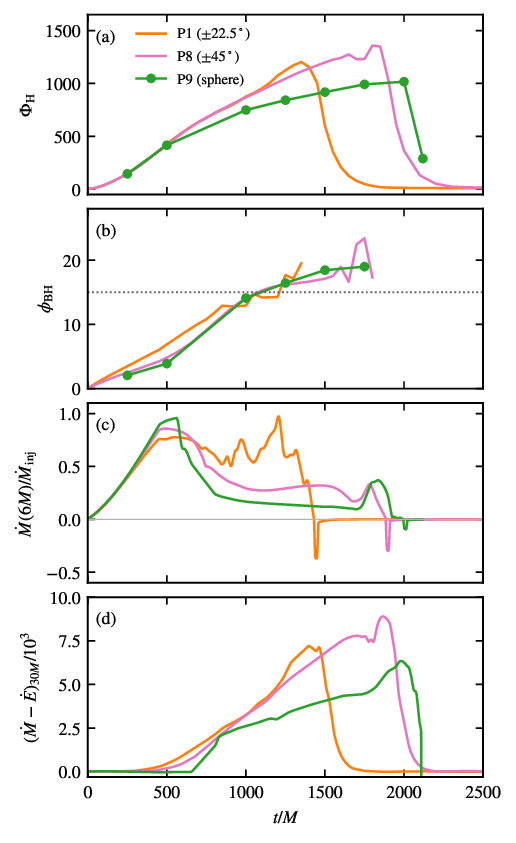}
\caption{Feeding geometry at $a=0.9$, $\beta_0=10$: P1 (window $\pm22.5^\circ$ about the equator, orange), P8 ($\pm45^\circ$, pink) and P9 (whole sphere, green; circles at the output times). (a)~Horizon flux; (b)~$\phi_{\rm BH}$ up to the eruption, with the \mbox{three-dimensional} MAD value (dotted); (c)~accretion rate at $6\,M$ as a fraction of the injection rate; (d)~outgoing power at $30\,M$. Running means over $20\,M$.}
\label{fig:feed_time}
\end{figure}

P1, P8 and P9 have the same spin ($a=0.9$), the same field strength ($\beta_0=10$) and the same gas at the outer boundary, and differ only in where the gas enters: through an equatorial window of half-width $22.5^\circ$ (P1) or $45^\circ$ (P8), or through the whole outer boundary (P9). Figure~\ref{fig:feed_time} compares the three runs and Figure~\ref{fig:feed_trends} summarizes the trends; the comparison is made in Section~\ref{sec:r_feedcmp}.

\subsubsection{A wider equatorial window: P8}\label{sec:r_p8}

P8 is fed through $45^\circ\le\theta\le135^\circ$, twice the half-width of the window of P1, at the same density, temperature, speed and field strength. Its injection rate, $\Mdot_{\rm inj}=8.83\times10^3$, is 1.85 times that of P1, the ratio of the solid angles of the two windows. P8 was evolved to $t=5040\,M$. Figures~\ref{fig:jet_gallery}(g) and \ref{fig:post_gallery}(g) show the flow in the jet phase and at the end, and Figure~\ref{fig:feed_time} (pink) its fluxes. The evolution has the four stages of P1, but the first ends with an arrest of the inflow, as in P9.

\paragraph*{Filling and arrest ($t\lesssim800\,M$).} The accretion rate at $6\,M$ rises to $7.6\times10^3$ at $t=490\,M$, 86\% of $\Mdot_{\rm inj}$ and twice that of P1 at the same time. The horizon flux, however, grows as in P1 ($\PhiH=421$ at $t=500\,M$; P1: 427), so $\phi_{\rm BH}$ is lower, 4.8. As the flux accumulates, the inflow is held back: $\Mdot$ at $6\,M$ falls below 90\% of its maximum at $t=647\,M$ and to $2.6\times10^3$ at $t=1000\,M$ (Figure~\ref{fig:feed_time}c). Jets form along both poles: the outgoing power at $30\,M$ exceeds $10^3$ at $t=694\,M$ (P1: $612\,M$), $\eta_{\rm H}$ exceeds 0.5 at $t=796\,M$ and unity at $975\,M$, and $\phi_{\rm BH}$ reaches 10 at $t=800\,M$ (P1: $700\,M$).

\paragraph*{Jets ($800\lesssim t\lesssim1850\,M$).} The horizon flux grows at 0.65 per unit time, from 718 at $t=800\,M$ to 1241 at $1600\,M$, and $\phi_{\rm BH}$ from 10 to 19; it passes 15 at $t=1100\,M$ (P1: $1250\,M$). Averaged over $800\le t\le1600\,M$, $\Mdot=4.01\times10^3$ at $1.1\,\rp$ and $2.76\times10^3$ at $6\,M$, only 31\% of the supply, and the outgoing power is 4921, 4843 and 4680 at $r=6$, 12 and $30\,M$, so 95\% of it reaches $30\,M$, $\eta_6=1.78$ and $\eta_{\rm H}=1.35$. The power at $30\,M$ grows from $1.8\times10^3$ at $t=800\,M$ to $6.8\times10^3$ at $1500\,M$; its ratio to $\PBZ$ rises from 0.64 at $t=800\,M$, while the jets form, to 0.85--0.89 after $t=1200\,M$. Over the window of P1, $800\le t\le1300\,M$, P8 gives $\eta_6=1.39$ (P1: 1.33): at the same horizon flux the two windows give the same efficiency, and the higher average of P8 comes from its longer jet phase, which reaches higher $\phi_{\rm BH}$. The jets are wide: at $t=1500\,M$ the $\sigma>1$ region reaches $67^\circ$ from the axis at $r=20\,M$ and $49^\circ$ at $50\,M$ (Figure~\ref{fig:jet_gallery}g), so the gas reaches the hole through an equatorial belt of half-width $23^\circ$, half the window. The gas that enters at higher latitudes is turned towards the equator or collects outside the barrier, where the equatorial density at $30\,M$ rises to $\rho=25$ at $t=1500\,M$ (P9: 12). The northern and southern jet powers at $30\,M$ agree to $3\times10^{-3}$.

\paragraph*{Eruption ($1800\lesssim t\lesssim2200\,M$).} The horizon flux peaks at $\PhiH=1358$ at $t=1800\,M$, 13\% above P1, and the accretion rate at the hole falls below half its jet-phase value at $t_{\rm stall}=1883\,M$. The outgoing power peaks at $9.9\times10^3$ at the hole ($t=1794\,M$) and $8.9\times10^3$ at $30\,M$ ($t=1866\,M$), and the gas near the hole is expelled: $\Mdot=-8.3\times10^3$ at $12\,M$ ($t=1924\,M$) and $-9.3\times10^3$ at $30\,M$ ($t=2005\,M$). At $t=2000\,M$ the northern and southern jet powers at $30\,M$ differ by 6\%. The horizon loses its flux, from 615 at $t=1950\,M$ to 52 at $2200\,M$.

\paragraph*{Evacuated magnetosphere ($t\gtrsim2200\,M$).} For the remaining $2800\,M$ the horizon keeps $\PhiH\approx12$--24 and the accretion rate at the hole is 0.35--1.1, and there is no jet. The equatorial edge of the evacuated region ($\sigma<1$ outside) lies at $18\,M$ at $t=2000\,M$, $22\,M$ at $3000\,M$, $16\,M$ at $4000\,M$ and $10\,M$ at $5000\,M$, and the equatorial density at $10\,M$ rises from 0.008 at $t=3000\,M$ to 0.75 at $5000\,M$: as in P7, the gas returns towards the hole but has not refilled the magnetosphere when the run ends.

\paragraph*{Numerical quality.} The relative divergence stays below $4.0\times10^{-13}$, and the primitive recovery never fails. At $t=1500\,M$, 76\% of the cells with $\rp<r<10\,M$ are at the magnetization ceiling ($\sigma>45$). Over $800\le t\le1600\,M$ the floors add mass at $3.1\times10^3$ per unit time in $r<2\,M$ and $6.3\times10^2$ in $2<r<10\,M$, and the floor bookkeeping beyond $10\,M$ records an energy loss of 77\% of the jet power at $30\,M$, as in the other runs.

\subsubsection{Spherical feeding: the control run P9}\label{sec:r_p9}

\begin{figure*}[!t]
\centering
\includegraphics[width=\textwidth]{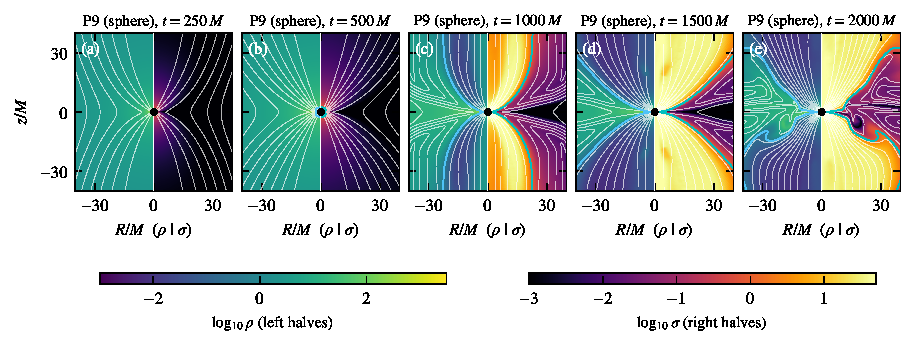}
\caption{Run P9 (spherical feeding, $a=0.9$, $\beta_0=10$) at (a)~$t=250$, (b)~500, (c)~1000, (d)~1500 and (e)~$2000\,M$, for $r\le40\,M$. Halves and lines as in Figure~\ref{fig:p1_maps}.}
\label{fig:p9_maps}
\end{figure*}

\begin{figure}[!t]
\centering
\includegraphics[width=\columnwidth]{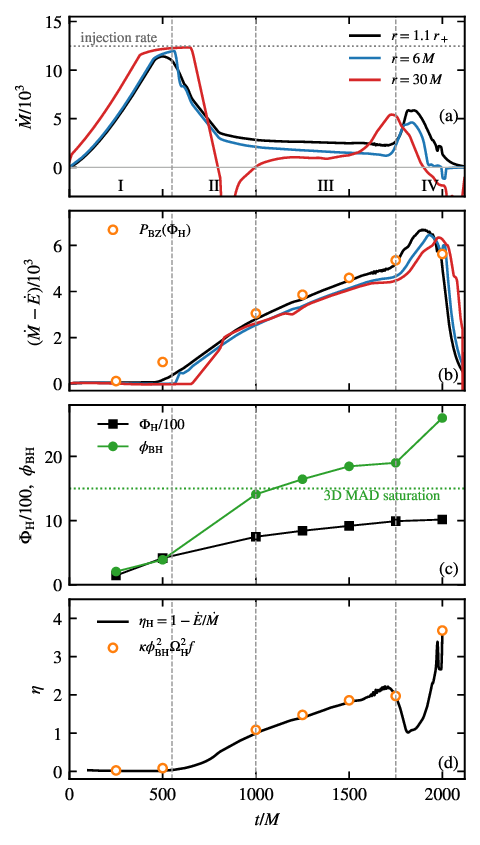}
\caption{Run P9. (a)~Accretion rate at $1.1\,\rp$, 6 and $30\,M$; the dotted line is the injection rate. (b)~Outgoing power $\Mdot-\Edot$ at the same radii, with $\PBZ$ from the horizon flux (circles). (c)~Horizon flux and $\phi_{\rm BH}$ at the output times; the dotted line is the three-dimensional MAD value. (d)~Efficiency at $1.1\,\rp$ and $\kappa\phi_{\rm BH}^2\OmH^2f$ (circles). Time series are running means over $20\,M$. Dashed lines separate the phases I--IV (Section~\ref{sec:r_p9}).}
\label{fig:p9_time}
\end{figure}

In P9 the gas enters through the whole outer boundary, at the same density, temperature, speed and field strength as in the window of P1 (Table~\ref{tab:models}). It is the control for the equatorial feeding of the other runs: the supply is a magnetized, Bondi-like inflow threaded by a vertical field, as in \citet{James:2024}, and, unlike the other runs, the polar parts of the outer boundary also inject gas, so the jets must propagate against the inflow. The injection rate through the outer boundary, $2\pi\int\smg\,\rho u^r\dd\theta$, is $\Mdot_{\rm inj}=1.25\times10^4$. P9 was evolved to $t=2119\,M$. Figure~\ref{fig:p9_maps} shows the density and magnetization, Figure~\ref{fig:p9_time} the fluxes, and Table~\ref{tab:p9} the horizon flux and power at the output times. The evolution has four phases.

\paragraph*{Phase I: filling ($t\lesssim550\,M$).} The injected gas reaches the hole and the accretion rate rises to $1.14\times10^4$ at $t=500\,M$, 91\% of $\Mdot_{\rm inj}$. The inflow drags the field lines inwards and compresses them onto the hole (Figure~\ref{fig:p9_maps}), so the horizon flux grows from $\PhiH=145$ at $t=250\,M$ to 415 at $500\,M$, and $\phi_{\rm BH}$ from 2.1 to 3.9. Equation~(\ref{eq:PBZ}) would give $\PBZ=940$ for this flux, but no energy leaves the hole: $|\Mdot-\Edot|$ stays below 1.5\% of $\Mdot$ up to $t=500\,M$ (Figure~\ref{fig:p9_time}b). The field lines that thread the horizon are loaded with infalling gas; $\sigma$ exceeds unity only in the polar regions within $r\approx5\,M$. This is the condition for the BZ process to switch on found by \citet{Barkov:2007us} and \citet{Komissarov:2009dn}: the magnetic energy must exceed the rest-mass energy of the infalling gas.

\paragraph*{Phase II: arrest ($550\lesssim t\lesssim1000\,M$).} The accretion rate then falls by a factor of four, to $2.8\times10^3$ at $t=1000\,M$. The drop starts near the hole and moves outwards: $\Mdot$ falls below 90\% of its maximum at $t=577\,M$ at $r=6\,M$, at $629\,M$ at $12\,M$ and at $670\,M$ at $30\,M$, so the arrest spreads outwards at about $0.25c$. Between $t=796$ and $996\,M$ the gas at $r=30\,M$ moves outwards on average ($\Mdot<0$; Figure~\ref{fig:p9_time}a). At the same time magnetically dominated funnels form along both poles and widen (Figure~\ref{fig:p9_maps}), and the hole starts to lose energy: $\eta_{\rm H}=1-\Edot/\Mdot$ at $1.1\,\rp$ exceeds 0.5 at $t=804\,M$ and unity at $t=1002\,M$ (Figure~\ref{fig:p9_time}d). At $t=1000\,M$, $\phi_{\rm BH}=14.1$, close to the saturation value $\approx15$ of three-dimensional MADs (Section~\ref{sec:diagnostics}).

\paragraph*{Phase III: jets ($1000\lesssim t\lesssim1750\,M$).} The flow is now quasi-steady. Averaged over $1000\le t\le1750\,M$, $\Mdot=2.54\times10^3$ at $1.1\,\rp$, i.e.\ 20\% of $\Mdot_{\rm inj}$, and $1.64\times10^3$ at $6\,M$. The outgoing power, $\Mdot-\Edot$, is $4.06\times10^3$ at $1.1\,\rp$ and 3.73, 3.70 and $3.65\times10^3$ at $r=6$, 12 and $30\,M$. It is thus conserved to 2\% between 6 and $30\,M$, and the time-averaged efficiency is $\eta_{\rm H}=1.59$: the hole loses more energy than the rest-mass energy it accretes. At $r=30\,M$, 87 (at $t=1000\,M$) to 99\% ($t=1750\,M$) of the power is carried by the $\sigma>1$ outflow.

The horizon flux keeps growing, from $\PhiH=748$ to 991, and $\phi_{\rm BH}$ from 14 to 19, beyond the three-dimensional saturation value (Table~\ref{tab:p9}). The power grows with it and follows Equation~(\ref{eq:PBZ}): the power at $30\,M$ is 0.84--0.89 of $\PBZ$ computed from the instantaneous $\PhiH$, within the range 0.69--0.95 found in the Wald tests (Section~\ref{sec:t_wald}). Equivalently, the efficiency follows $\eta_{\rm H}\simeq\kappa\,\phi_{\rm BH}^2\OmH^2f(\OmH)=5.45\times10^{-3}\,\phi_{\rm BH}^2$ to within 8\% (Figure~\ref{fig:p9_time}d). The jet power is therefore set by the flux on the horizon and the spin of the hole.

The jets are wide. At $r=20\,M$ the $\sigma>1$ region reaches $54^\circ$--$68^\circ$ from the axis, so the inflow is confined to an equatorial belt of half-width $22^\circ$--$36^\circ$; at $50\,M$ the jets reach $27^\circ$--$54^\circ$ from the axis and fill the polar regions out to the outer boundary, against the polar inflow (Figure~\ref{fig:p9_maps}). In the equatorial belt the inflow pinches the field lines into hairpins, so the radial field reverses across the equator and an equatorial current sheet forms. By $t=2000\,M$ closed field-line loops (magnetic islands) appear in it, as expected from reconnection in the current sheet \citep{Ripperda:2020bpz}. The northern and southern jet powers at $30\,M$ agree to 0.1\% up to $t=1500\,M$ and to 1.5\% at $1750\,M$.

Only a small fraction of the injected gas reaches $6\,M$ in this phase (13\%); the rest piles up outside the barrier, where the equatorial density rises to $\rho\approx12$--16 at $30\,M$, against $\rho_\infty=1$.

\paragraph*{Phase IV: accretion burst and stall ($t\gtrsim1750\,M$).} The accumulated gas breaks through. $\Mdot$ at $30\,M$ peaks at $5.4\times10^3$ at $t=1729\,M$, and at the hole at $5.9\times10^3$ at $t=1817\,M$. The outgoing power peaks at $6.7\times10^3$ at the hole ($t=1896\,M$) and at $6.3\times10^3$ at $30\,M$ ($t=1981\,M$). After the burst, the magnetosphere expands along the equator: the equatorial region with $\beta<1$ extends to $12\,M$ at $t=1750\,M$ and to $49\,M$ at $t=2000\,M$, and at $t=2000\,M$ the equatorial gas moves outwards at $r=3$ and $10\,M$. The accretion rate at 6, 12 and $30\,M$ becomes negative from $t\approx1900$--$2000\,M$, and at the hole it falls to $1.5\times10^3$ at $t=2000\,M$ and $1.6\times10^2$ at $t=2100\,M$. With the inflow stalled, the horizon loses most of its flux: $\PhiH$ falls from 1016 at $t=2000\,M$ to 289 at $t=2119\,M$. The mirror symmetry is also lost in this phase: at $50\,M$ the northern and southern jet edges differ by $7^\circ$ at $t=2000\,M$ (Figure~\ref{fig:p9_maps}). We stop P9 at $t=2119\,M$, when the safety check of the code (Section~\ref{sec:setup_inner}) is triggered in 29 cells at $r=33$--$38\,M$, $\theta=146^\circ$--$159^\circ$, where the expanding magnetosphere collides with the polar inflow of the southern hemisphere. This collision is specific to spherical feeding, in which the jets propagate against injected gas; the jet phase and the onset of the stall, which enter the comparison of Section~\ref{sec:r_feedcmp}, lie before it.

\paragraph*{Comparison and interpretation.} P9 is compared with the equatorially fed runs in Section~\ref{sec:r_feedcmp}. As in those runs, $\phi_{\rm BH}$ and $\eta_{\rm H}$ rise beyond their three-dimensional values because axisymmetry suppresses the interchange modes through which flux escapes in three dimensions (Section~\ref{sec:r_stall}); the efficiencies and fluxes of phase III are therefore upper limits for three-dimensional flows (Section~\ref{sec:r_3d}).

\paragraph*{Numerical quality.} The relative divergence $\max|\nabla\cdot B|\,\Delta x/|B|$ stays below $2.3\times10^{-13}$, and the primitive recovery never fails before $t=2119\,M$. Once the funnels form, the magnetization ceiling ($\sigma\le50$) acts over much of the region near the hole: 52--80\% of the cells with $\rp<r<10\,M$ have $\sigma>45$. Over $1000\le t\le1750\,M$ the floors add mass at $2.3\times10^3$ per unit time in $r<2\,M$ and $4.8\times10^2$ in $2<r<10\,M$. Part of $\Mdot$ at $1.1\,\rp$ is therefore floor material: the difference between $\Mdot$ at $1.1\,\rp$ and at $6\,M$ ($0.9\times10^3$) is mostly mass added inside $6\,M$. Measured at $6\,M$, $\phi_{\rm BH}$ would be 25\% larger and the efficiency $(\Mdot-\Edot)/\Mdot$ would be 2.3 instead of 1.6; the values quoted are thus conservative. Between 2 and $10\,M$ the floors change the energy flux by less than 1\% of the jet power (rest mass excluded); inside $2\,M$ they change it by an amount comparable to the jet power, which is why we quote powers at $r\ge6\,M$. The agreement of these powers with $\PBZ$ computed from $\PhiH$ shows that they are set by the flux on the horizon, not by the floors. Beyond $10\,M$ the floor bookkeeping records a loss of energy of $2.7\times10^3$ per unit time, comparable to the jet power that reaches the outer boundary, where the jets run into the imposed inflow. The non-rotating run P3, which has no jet, shows no such loss (Section~\ref{sec:r_stall}).

\begin{table}
\centering
\caption{P9 at the output times. $\PhiH$: flux through one hemisphere of the horizon; $\Mdot$: accretion rate at $1.1\,\rp$ averaged over $t\pm25\,M$; $\phi_{\rm BH}=\PhiH/\sqrt{\Mdot}$; $P_{30}$: outgoing power $2\pi\int(-\smg\,T^r{}_t-\smg\,\rho u^r)\dd\theta$ at $r=30\,M$; $\PBZ$: Equation~(\ref{eq:PBZ}) with $\PhiH$; $\eta_{\rm H}$: $1-\Edot/\Mdot$ at $1.1\,\rp$, running mean over $25\,M$; $\theta_{\rm j}$: largest angle from the axis with $\sigma>1$ at $r=20\,M$ (north/south); $r_\beta$: outer edge of the equatorial region with $\beta<1$.}
\label{tab:p9}
\setlength{\tabcolsep}{3pt}
\footnotesize
\resizebox{\columnwidth}{!}{%
\begin{tabular}{rrrrrrrcr}
\toprule
$t/M$ & $\PhiH$ & $\Mdot$ & $\phi_{\rm BH}$ & $P_{30}$ & $\PBZ$ & $\eta_{\rm H}$ & $\theta_{\rm j}$ & $r_\beta/M$\\
\midrule
250  & 145  & 4910  & 2.1  & 7    & 114  & 0.01 & --- & --- \\
500  & 415  & 11370 & 3.9  & $-28$ & 941  & 0.01 & --- & --- \\
1000 & 748  & 2820  & 14.1 & 2615 & 3052 & 1.00 & $54^\circ/54^\circ$ & --- \\
1250 & 841  & 2620  & 16.4 & 3297 & 3860 & 1.40 & $64^\circ/64^\circ$ & --- \\
1500 & 918  & 2470  & 18.5 & 4070 & 4591 & 1.81 & $68^\circ/68^\circ$ & --- \\
1750 & 991  & 2720  & 19.0 & 4470 & 5353 & 1.96 & $67^\circ/62^\circ$ & 12 \\
2000 & 1016 & 1530  & 26.0 & 6262 & 5629 & 3.32 & $60^\circ/57^\circ$ & 49 \\
\bottomrule
\end{tabular}}
\end{table}

\subsubsection{Comparison of the three feeding geometries}\label{sec:r_feedcmp}

\begin{figure*}[!t]
\centering
\includegraphics[width=\textwidth]{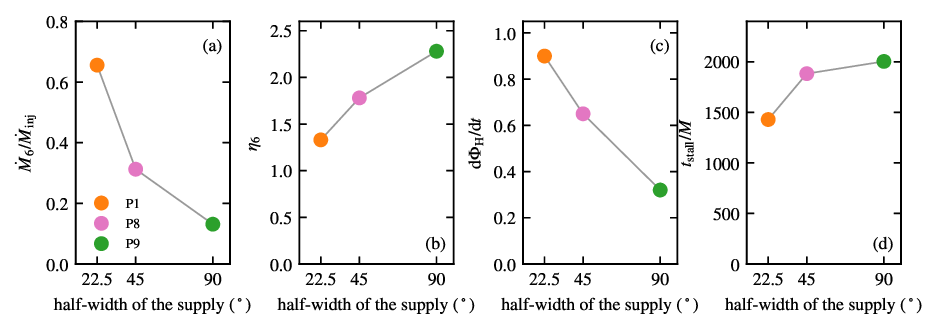}
\caption{Feeding-geometry trends for $a=0.9$, $\beta_0=10$, against the half-width of the supply about the equator: P1 ($22.5^\circ$), P8 ($45^\circ$) and P9 (whole sphere, $90^\circ$). (a)~Fraction of the injected gas that reaches $6\,M$ in the jet phase; (b)~$\eta_6$ in the jet phase; (c)~growth rate of the horizon flux in the jet phase; (d)~time at which the accretion rate at the hole falls below half its jet-phase value. Windows as in Table~\ref{tab:psummary}.}
\label{fig:feed_trends}
\end{figure*}

In all three runs the jets confine the inflow to an equatorial belt: at $r=20\,M$ the $\sigma>1$ region reaches $54^\circ$--$68^\circ$ from the axis in the jet phases of P8 and P9, so the gas reaches the hole within $\approx20^\circ$--$35^\circ$ of the equator however wide the supply is. The wider the supply, the more of it enters outside this belt, and the smaller the fraction that reaches the hole: 66 (P1), 31 (P8) and 13\% (P9) of the injected gas reaches $6\,M$ in the jet phase (Figure~\ref{fig:feed_trends}a). The rest is turned towards the equator or collects outside the barrier ($\rho=25$ and 12 at $30\,M$ in P8 and P9). Since the injection rate grows with the solid angle of the supply, the accretion rates at $6\,M$ differ less: $3.13\times10^3$ (P1), $2.76\times10^3$ (P8) and $1.64\times10^3$ (P9).

The conversion of horizon flux into jet power does not depend on the feeding: the power at $30\,M$ is 0.75--0.86 (P1), 0.85--0.89 (P8, after the jets have formed) and 0.84--0.89 (P9) of $\PBZ$, and the mean powers at $30\,M$ are similar, 3836, 4680 and 3654 (Table~\ref{tab:psummary}). The efficiency rises with the width of the supply, $\eta_6=1.33$, 1.78 and 2.28 (Figure~\ref{fig:feed_trends}b), because less gas reaches the hole for a similar power. The horizon flux, on the other hand, grows more slowly the wider the supply, at 0.91, 0.65 and 0.32 per unit time (Figure~\ref{fig:feed_trends}c), so the stall comes later: $t_{\rm stall}=1429$, 1883 and $2004\,M$ (Figure~\ref{fig:feed_trends}d).

The flux at the eruption depends somewhat on the feeding geometry: P8 erupts at $\PhiH=1358$, 13\% above P1 (1202), and its $t_{\rm stall}$ is this flux divided by its jet-phase growth rate to within 11\%. P9 erupts at a lower flux ($\PhiH=1016$), when the gas collected outside the barrier breaks through (phase IV). The feeding geometry thus sets how much of the supply reaches the hole and how fast the flux accumulates, while the jet power is set by the horizon flux and the spin, as in the spin and field-strength series.

\subsection{Angular momentum of the supply: runs P10, P11 and P12}\label{sec:r_ell}

\begin{figure}[!t]
\centering
\includegraphics[width=\columnwidth]{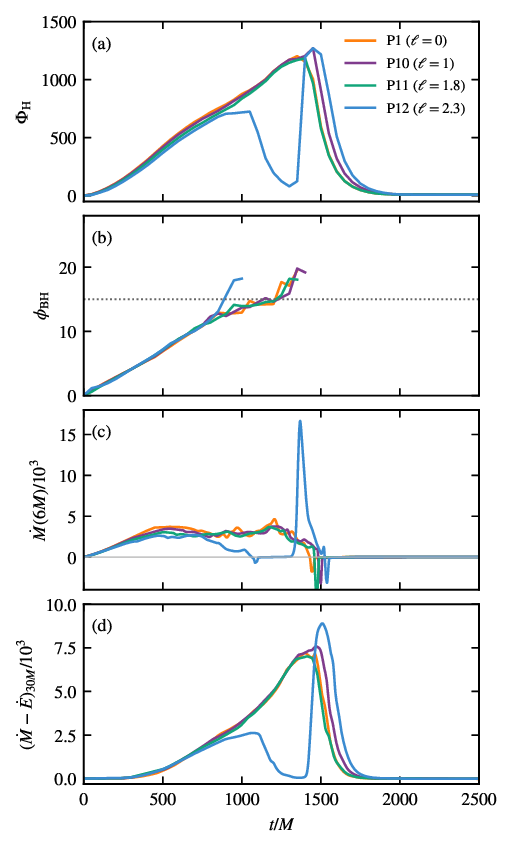}
\caption{Angular momentum of the supply: P1 ($\ell=0$, orange), P10 ($\ell=1$, purple), P11 ($\ell=1.8$, green) and P12 ($\ell=2.3$, blue). (a)~Horizon flux; (b)~$\phi_{\rm BH}$ up to the (first) eruption, with the three-dimensional MAD value (dotted); (c)~accretion rate at $6\,M$; (d)~outgoing power at $30\,M$. Running means over $20\,M$.}
\label{fig:ell_time}
\end{figure}

\begin{figure*}[!t]
\centering
\includegraphics[width=\textwidth]{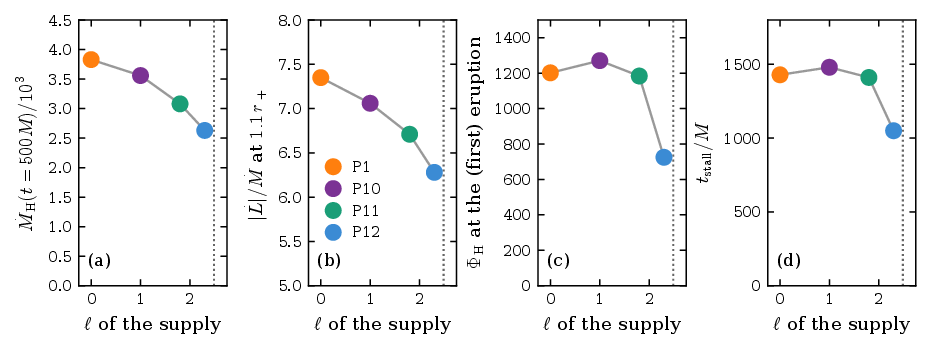}
\caption{Angular-momentum trends for $a=0.9$, $\beta_0=10$: P1, P10, P11 and P12 against the specific angular momentum $\ell$ of the supply. The dotted line marks $\ell_{\rm ISCO}\approx2.49\,M$, the specific angular momentum of a circular orbit at the innermost stable orbit. (a)~Accretion rate at the hole at $t=500\,M$; (b)~angular-momentum flux per unit accreted mass at $1.1\,\rp$ in the jet phase; (c)~horizon flux at the (first) eruption; (d)~time at which the accretion rate at the hole first falls below half its jet-phase value. Jet phases as in Table~\ref{tab:psummary}.}
\label{fig:ell_trends}
\end{figure*}

P10, P11 and P12 repeat P1 with a rotating supply: the gas enters through the same window with $\ell=-u_\phi/u_t=1.0$, 1.8 and 2.3 on the equator (Section~\ref{sec:setup_feed}). The specific angular momentum $\ell=-u_\phi/u_t$ of a circular orbit at the innermost stable orbit of an $a=0.9$ hole is $\ell_{\rm ISCO}\approx2.49\,M$, so the supply of P10 carries 40\% of it, that of P11 72\% and that of P12 92\%. P10 was evolved to $t=4350\,M$, P11 to $4420\,M$ and P12 to $4170\,M$. Figures~\ref{fig:jet_gallery}(i--l) and \ref{fig:post_gallery}(i--l) show the flows, Figure~\ref{fig:ell_time} compares them with P1, and Figure~\ref{fig:ell_trends} summarizes the trends.

\paragraph*{The rotating inflow.} The gas keeps the angular momentum it was given. Within $20^\circ$ of the equator, the density-weighted $\ell$ at $t=1000\,M$ is 0.9--1.3 between 60 and $6\,M$ in P10, and 1.7--1.9 down to $10\,M$ and 1.6 at $6\,M$ in P11. Neither supply is held up by a centrifugal barrier: the gas keeps falling in, with $u^r=-0.21$ (P10) and $-0.16$ (P11) at $6\,M$ in the equatorial belt. Rotation slows only the filling. At $t=500\,M$ the accretion rate at the hole is $3.83\times10^3$, $3.56\times10^3$ and $3.08\times10^3$ for $\ell=0$, 1 and 1.8, and the horizon flux 427, 418 and 396; in P11 the gas collects briefly near $10\,M$, where the equatorial density reaches 220 at $t=500\,M$, against 60 at $6\,M$. In all three runs $\phi_{\rm BH}$ reaches 10 at $t=700\,M$.

\paragraph*{Jet phase.} The jet phases are almost the same as in P1 (Figure~\ref{fig:ell_time}). Between $t=300$ and $1250\,M$ the horizon flux of P10 agrees with that of P1 to 3\% and that of P11 to 9\%. Averaged over the jet phase of P1, $800\le t\le1300\,M$, the accretion rate at $6\,M$ is $3.10\times10^3$ (P10) and $2.99\times10^3$ (P11), 1 and 4\% below P1, and the outgoing power is 4174, 4065 and 3853 (P10) and 4080, 3968 and 3748 (P11) at $r=6$, 12 and $30\,M$, within 3\% of P1. Thus $\eta_6=1.35$ and 1.36 and $\eta_{\rm H}=1.16$ in both runs (P1: 1.33 and 1.13). The horizon flux grows at 0.95 (P10) and 0.96 (P11) per unit time (P1: 0.91), and the power at $30\,M$ is 0.80--0.86 (P10) and 0.81--0.89 (P11) of $\PBZ$. The jets are as wide as in the other equatorially fed runs: at $t=1000\,M$ the $\sigma>1$ region reaches $57^\circ$ from the axis at $r=20\,M$ in both runs, and the northern and southern jet powers agree to $2\times10^{-4}$ (P10) and $7\times10^{-4}$ (P11). The angular-momentum flux through $1.1\,\rp$ is dominated by the field: per unit accreted mass, $|\Ldot|/\Mdot=7.35$ in P1, whose supply carries no angular momentum, and it falls to 7.06 (P10) and 6.71 (P11) as the accreted gas brings in angular momentum of its own.

\paragraph*{Eruption and after.} The horizon flux peaks at $\PhiH=1271$ at $t=1450\,M$ (P10) and 1184 at $1400\,M$ (P11), against 1202 at $1350\,M$ in P1, and the accretion rate at the hole falls below half its jet-phase value at $t_{\rm stall}=1480$ (P10) and $1411\,M$ (P11), against $1429\,M$: neither the critical flux nor the time of the stall changes systematically with $\ell$, and both stay within 7\% of P1. The outgoing power peaks at $8.4\times10^3$ (P10) and $7.6\times10^3$ (P11) at the hole, and the gas near the hole is expelled ($\Mdot=-1.07\times10^4$ and $-1.23\times10^4$ at $12\,M$). During the eruption of P10 the two hemispheres differ: at $t=1500\,M$ the $\sigma>1$ region at $20\,M$ reaches $74^\circ$ from the axis in the north and $66^\circ$ in the south. The horizon then keeps $\PhiH\approx8$--18 (P10) and 9--21 (P11), with an accretion rate at the hole of 0.14--0.69 and 0.17--0.94. The equatorial edge of the evacuated region ($\sigma<1$ outside) recedes from $27\,M$ at $t=2000\,M$ to $17\,M$ at $4300\,M$ in P10, and from $26\,M$ to $15\,M$ at $4400\,M$ in P11, while the equatorial density at $20\,M$ rises from 0.02--0.03 to 2.7 (P10) and 8.7 (P11): as in P1 and P7, the gas returns towards the hole but does not reach it before the runs end.

\paragraph*{Numerical quality.} The relative divergence stays below $3.5\times10^{-13}$ (P10) and $2.6\times10^{-13}$ (P11), and the primitive recovery never fails. In the jet phase the floor bookkeeping beyond $10\,M$ records an energy loss of 74 (P10) and 73\% (P11) of the jet power at $30\,M$, as in P1.

A supply with $\ell$ up to 1.8, 72\% of that of the innermost stable orbit, thus changes the accretion rates, jet powers and efficiencies of P1 by less than 5\%, the growth of the horizon flux by less than 7\% and the time of the stall by less than 4\%; its main effect is a slower filling.

\paragraph*{P12: a rotating supply collects in a ring.} With $\ell=2.3$, 92\% of the angular momentum of the innermost stable orbit, the evolution changes (Figures~\ref{fig:jet_gallery}(k,l), \ref{fig:post_gallery}(k,l) and \ref{fig:ell_time}). The gas reaches the hole more slowly: at $t=500\,M$ the accretion rate at the hole is $2.63\times10^3$, 31\% below P1 (Figure~\ref{fig:ell_trends}a). From $t\approx800\,M$ the gas collects between about 10 and $30\,M$. At $t=1000\,M$ the equatorial gas at $15$--$20\,M$ moves inwards at only $u^r\approx-0.01$ to $-0.02$, with $\ell=1.9$--2.6, while inside $10\,M$, where it has lost angular momentum to the field, $\ell=1.0$--1.6. Rotation alone cannot stop this gas: no circular orbit exists for $\ell<\ell_{\rm ISCO}$, and even the gas at 15--$20\,M$, whose angular momentum has been raised by the field above that of the supply, rotates at only 0.4--0.6 of the Keplerian value ($\ell_{\rm K}=4.3$--4.8), so the centrifugal force balances only 15--40\% of gravity. The rest is balanced mainly by the pressure of the compressed gas. At $t=1000\,M$ the ring ($\rho\approx25$--45) has a median $\beta\approx4$ (10--90\% range 0.2--20), and it is confined to $46^\circ\lesssim\theta\lesssim134^\circ$ by the magnetically dominated funnels above and below it ($\beta\approx10^{-4}$--$10^{-3}$). Because rotation carries part of the weight of the gas, a smaller pressure suffices to halt the inflow. Over $700\le t\le1000\,M$, $\Mdot=2.78\times10^3$ reaches $30\,M$ but only $1.40\times10^3$ passes $12\,M$. The rest collects in a ring: the mass on the grid grows by $1.6\times10^6$ between $t=700$ and $1350\,M$, against $0.3\times10^6$ in P11.

\paragraph*{First jet phase and stall.} Jets form as in the other runs, and $\phi_{\rm BH}$ reaches 10 at $t=700\,M$ and 15 at $900\,M$. Averaged over $700\le t\le1000\,M$, $\Mdot=2.32\times10^3$ at $1.1\,\rp$ and $1.60\times10^3$ at $6\,M$, and the outgoing power is 2196, 2152 and 2036 at $r=6$, 12 and $30\,M$, so $\eta_6=1.37$ and $\eta_{\rm H}=1.05$; the power at $30\,M$ is 0.82--0.89 of $\PBZ$. Over the same window P1 accretes $2.97\times10^3$ at $6\,M$ and its power at $30\,M$ is $2.37\times10^3$. The jets are narrower than in the other runs, because the thick ring confines them: at $t=1000\,M$ the $\sigma>1$ region at $r=20\,M$ reaches $45^\circ$ from the axis (P10 and P11: $57^\circ$). The inflow at $12\,M$ stops at $t\approx900\,M$, and the accretion rate at the hole falls below half its jet-phase value at $t=1050\,M$, when the horizon flux peaks at only $\PhiH=725$ ($\phi_{\rm BH}=20$), against $\approx1200$ in the other runs with $a=0.9$ and $\beta_0=10$ (Figure~\ref{fig:ell_trends}c). This stall therefore comes before the critical flux is reached: the rotation of the gas lowers the magnetic and thermal pressure needed to halt the inflow. The horizon loses its flux, to $\PhiH=80$ at $t=1300\,M$.

\paragraph*{Burst and second jet phase.} The ring then drains onto the hole. The accretion rate reaches $7.8\times10^3$ at $12\,M$ ($t=1366\,M$), $1.67\times10^4$ at $6\,M$ ($t=1369\,M$) and $2.40\times10^4$ at the hole ($t=1386\,M$). The gas brings field with it: the horizon flux rises from 80 to 1196 between $t=1300$ and $1400\,M$ and peaks at $\PhiH=1271$ at $t=1450\,M$, close to the critical flux of the other runs. The outgoing power peaks at $1.03\times10^4$ at the hole ($t=1386\,M$) and $8.9\times10^3$ at $30\,M$ ($t=1509\,M$); at $t=1500\,M$ the power of the $\sigma>1$ outflow at $30\,M$ is 0.92 of $\PBZ$, and the $\sigma>1$ region at $20\,M$ reaches $69^\circ$ from the axis. After the burst the equatorial gas at 10--$20\,M$ has $\ell=2.5$--2.6, and $3.4$ at $30\,M$, more than the supply: angular momentum has been carried outwards. By $t\approx1480\,M$ the accretion rate at the hole has fallen below a fifth of its burst peak, and the gas near the hole is expelled ($\Mdot=-7.1\times10^3$ at $12\,M$ and $-5.8\times10^3$ at $30\,M$). The horizon flux falls to 10 by $t=2000\,M$.

\paragraph*{After the second eruption.} For the remaining $2200\,M$ the horizon keeps $\PhiH\approx8$--11 and the accretion rate at the hole is 0.13--0.27, among the lowest of all the runs. The equatorial edge of the evacuated region ($\sigma<1$ outside) lies at $30\,M$ at $t=2000\,M$ and $23\,M$ at $4100\,M$, and the equatorial density at $30\,M$ rises from 0.15 to 4.7: the gas stays further from the hole than in P10 and P11.

\paragraph*{Numerical quality of P12.} The relative divergence stays below $2.6\times10^{-13}$, and the primitive recovery never fails. In the first jet phase the floor bookkeeping beyond $10\,M$ records an energy loss of 71\% of the jet power at $30\,M$, as in the other runs.

\paragraph*{Trends.} Figure~\ref{fig:ell_trends} summarizes the series. The rotation of the supply slows the filling at all $\ell$ (panel~a). The angular-momentum flux at the hole is dominated by the field, and the accreted gas reduces it steadily, from $|\Ldot|/\Mdot=7.35$ ($\ell=0$) to 7.06, 6.71 and 6.28 (panel~b). Up to $\ell=1.8$ the flux at the eruption and the time of the stall do not change; at $\ell=2.3$ the gas, partly supported by its rotation, collects in a ring, and the first stall comes $380\,M$ earlier and at 60\% of the flux (panels~c and~d). The conversion of flux into jet power is the same in all four runs: the power at $30\,M$ is 0.75--0.92 of $\PBZ$ throughout.


\subsection{Comparison with three-dimensional simulations}\label{sec:r_3d}

Magnetized inflow with little or no angular momentum onto a rapidly spinning hole has been followed in three dimensions by four groups (Table~\ref{tab:3d}). \citet{Ressler:2021jjr} start from non-rotating gas in a uniform field tilted by $0^\circ$--$90^\circ$ to the spin axis ($a=0.9375$). \citet{Lalakos:2022qhl,Lalakos:2023ean} feed a hole with $a\approx0.94$ from outside a Bondi radius of $10^3\,M$, with and without rotation. \citet{Kwan:2022cnw} vary the circularization radius of the supply at $a=0.9$, and \citet{Galishnikova:2024nsk} vary the Bondi radius, the field strength and the angular momentum at $a=0.95$. Two conventions must be matched first. These works quote $\phi$ in Gaussian units, which we divide by $\sqrt{4\pi}$ (Section~\ref{sec:diagnostics}). Most normalize it by the accretion rate at 5--$8\,M$, outside their floors; \citet{Narayan:2021qfw} use the horizon rate, which in their steady state is nearly independent of radius. We therefore compare $\phi_6\equiv\Phi_{\rm H,rms}/\sqrt{\langle\Mdot_6\rangle}$, with the rms of $\PhiH$ over the jet phase. Because our floors add mass inside $2\,M$, $\phi_6$ is 14--30\% larger than the $\phi_{\rm BH}$ of Table~\ref{tab:psummary}.

\begin{table}
\centering
\caption{Horizon flux and outflow efficiency in three-dimensional GRMHD simulations and in the jet phases of our runs. $\phi$ is given in the units of this paper (Gaussian values divided by $\sqrt{4\pi}$) and is normalized by the accretion rate outside the floors (horizon in \citealt{Narayan:2021qfw}); $\eta$ is the outflow efficiency at 5--$8\,M$, averaged in time. Where two values are separated by a slash, they refer to the two states or parameters named in the second column. For our runs, $\phi_6=\Phi_{\rm H,rms}/\sqrt{\langle\Mdot_6\rangle}$ over the jet phase of Table~\ref{tab:psummary}, and the value in brackets is $\eta_6(\phi_{\rm 3D}/\phi_6)^2$, the efficiency rescaled to the saturated flux $\phi_{\rm 3D}$ of three-dimensional MADs \citep[17.9 and 15.9 for $a=0.5$ and 0.9, and 14.7 from their fit for $a=0.99$;][]{Narayan:2021qfw}. $r_{\rm b}=2M/c_s^2$ in the convention of \citet{Galishnikova:2024nsk}; it is $800\,M$ for our supply.}
\label{tab:3d}
\setlength{\tabcolsep}{3pt}
\footnotesize
\resizebox{\columnwidth}{!}{%
\begin{tabular}{llccc}
\toprule
Simulation & Supply / state & $a$ & $\phi$ & $\eta$\\
\midrule
\citet{Narayan:2021qfw} & torus, MAD & 0.5 & 17.9 & 0.34\\
 & torus, MAD & 0.9 & 15.9 & 1.31\\
\citet{Tchekhovskoy:2011zx} & torus, MAD & 0.99 & --- & 1.4\\
\citet{Ressler:2021jjr} & $\ell=0$, field tilt $0^\circ$--$90^\circ$ & 0.9375 & 6--23 & 0.1--3\\
\citet{Lalakos:2022qhl} & $R_{\rm circ}=30\,M$, MAD & 0.9375 & 14 & 1.5\\
\citet{Lalakos:2023ean} & $\ell=0$, MAD / late & 0.94 & $\gtrsim14$ / 5 & 1.9 / 0.11\\
\citet{Kwan:2022cnw} & $R_{\rm c}=0$, 10, $50\,M$ & 0.9 & 7.6, 6.5, 12.7 & 0.20, 0.11, 0.76\\
\citet{Galishnikova:2024nsk} & $\ell=0$, $r_{\rm b}=100$ / $\ge500\,M$ & 0.95 & $\approx14$ / $<14$ & $>1$ / $\approx0.01$\\
\midrule
 & & & $\phi_6$ & $\eta_6$ [rescaled]\\
P5 & equatorial & 0.5 & 24.7 & 0.54 [0.28]\\
P1 & equatorial & 0.9 & 16.8 & 1.33 [1.19]\\
P6 & equatorial, $\beta_0=1$ & 0.9 & 25.4 & 3.21 [1.26]\\
P9 & spherical & 0.9 & 21.7 & 2.28 [1.22]\\
P4 & equatorial & 0.99 & 15.9 & 2.05 [1.75]\\
\bottomrule
\end{tabular}}
\end{table}

\paragraph*{Flux and jet power.} Every three-dimensional flow that becomes magnetically arrested saturates at $\phi\approx14$--18, whether it is fed by a torus \citep{Narayan:2021qfw} or from the Bondi scale \citep{Lalakos:2022qhl,Lalakos:2023ean,Galishnikova:2024nsk}. In our jet phases $\phi_6=16$--17 in P1, P2, P4, P7 and P10--P12, close to this value, but 19--25 in P5, P6, P8 and P9. The conversion of flux into power, on the other hand, is the same in two and three dimensions. Once established, our jets carry 0.75--0.89 of $\PBZ$ (Section~\ref{sec:r_spin}), and in the arrested phase of \citet{Lalakos:2022qhl} the jet power is $\approx0.9$ of the BZ value; \citet{Narayan:2021qfw} reproduce their $\eta(a)$ from Equation~(\ref{eq:PBZ}) with their saturated flux. Since $\eta\propto\phi^2$ at fixed spin, $\eta_6(\phi_{\rm 3D}/\phi_6)^2$ estimates the efficiency of our jets at the three-dimensional flux, provided $P_{30}/\PBZ$ is the same in three dimensions. This rescaling collapses the nine runs with $a=0.9$, whose $\eta_6$ ranges from 1.33 to 3.21, onto 1.19--1.29, just below the value 1.31 of three-dimensional MADs. At $a=0.5$ and 0.99 it gives 0.28 and 1.75, against 0.34 and 1.4 \citep{Narayan:2021qfw,Tchekhovskoy:2011zx}. The rescaled efficiencies thus agree with the three-dimensional ones to within 10\% at $a=0.9$; they are 17\% lower at $a=0.5$ and 25\% higher at $a=0.99$, within our 20--35\% resolution uncertainty (Appendix~\ref{app:amr}). The axisymmetric jets are BZ jets of the three-dimensional kind; their efficiencies are higher only because the flux exceeds the saturation value, by factors $(\phi_6/\phi_{\rm 3D})^2=1.1$--2.6.

\paragraph*{Onset of the jets.} When the inflow engulfs the hole from all directions, three-dimensional jets start weak: before the arrested state, the jets of \citet{Lalakos:2022qhl} carry $\lesssim0.25$ of the BZ power and are repeatedly disrupted. The spherically fed P9 behaves in the same way: no energy leaves the hole in phase~I although $\PBZ=940$, until $\sigma$ exceeds unity above the hole \citep{Barkov:2007us,Komissarov:2009dn}. With equatorial feeding the poles are free of infalling gas, and the jets of P1 already carry 0.46 of $\PBZ$ at $t=500\,M$. This earlier onset with open poles is a prediction that a three-dimensional run of the same set-up can test.

\paragraph*{Critical flux and stall.} In three dimensions, flux above the saturation value escapes in non-axisymmetric eruptions, $\phi$ fluctuates about saturation and accretion continues \citep{Tchekhovskoy:2011zx,Chatterjee:2022mxg}. In our runs the flux overshoots instead. At the onset of the eruption $\phi_{\rm BH}\approx21$--23, 23--26, 19.5 and 15 for $a=0$, 0.5, 0.9 and 0.99, i.e.\ 1.5--1.6, 1.3--1.5, 1.2 and 1.0 times the three-dimensional values 14.1, 17.9, 15.9 and 14.7 \citep{Narayan:2021qfw}, and 14--20\% more with the normalization of $\phi_6$. The overshoot that axisymmetry allows thus shrinks as the spin grows, as expected if the pressure of the jets, which grows as $\OmH^2\PhiH^2$, stops the inflow before the field alone does (Section~\ref{sec:r_stall}).

Three-dimensional holes fed with little angular momentum also lose their jets, but in other ways and much later. In \citet{Lalakos:2023ean} the arrested state lasts $3.4\times10^4\,M$; the disk then shrinks and precesses, the jets are destroyed, and the efficiency falls to 0.11 at $\phi\approx5$. In the runs of \citet{Kwan:2022cnw} with $R_{\rm c}\le10\,M$, $\phi$ falls below the arrested value after $\approx2\times10^4\,M$ and the jets become episodic, with $\eta=0.1$--0.2. In the runs of \citet{Galishnikova:2024nsk} with $r_{\rm b}\ge500\,M$, eruptions drive turbulence that mixes the polarity of the inflowing field, and $\eta\approx0.01$ except when the inflow temporarily gains angular momentum. Our set-up excludes two ingredients of these outcomes by construction: non-axisymmetric modes, and the region between the hole and the Bondi radius where the eruptions reorganize the supplied field. Our outer boundary lies at $r_{\rm B}/4$ and imposes a coherent vertical field at every step. In the convention of \citet{Galishnikova:2024nsk} our supply has $r_{\rm b}=800\,M$, in the range where their jets are weak, so a three-dimensional domain that reaches beyond $r_{\rm B}$ may give weaker jets than our jet phases. The complete eruption, the evacuated magnetosphere and the stall times of $0.7$--$3.6\times10^3\,M$ are therefore not predictions for three-dimensional flows. What our runs share with the three-dimensional ones is the conclusion that a supply with little angular momentum does not keep a hole in a steady arrested state indefinitely.

\paragraph*{Angular momentum and field strength.} \citet{Kwan:2022cnw} find that a sustained arrested state needs a supply that circularizes between 10 and $30\,M$, i.e.\ $\ell\approx3.6$--5.8 for $a=0.9$, or 1.5--2.3 times $\ell_{\rm ISCO}$. All our supplies ($\ell\le2.3=0.92\,\ell_{\rm ISCO}$) lie below this threshold. Below it, their runs with $R_{\rm c}=0$ and $10\,M$ behave alike, and the runs of \citet{Galishnikova:2024nsk} with $r_{\rm c}=2$ and $5\,M$ ($\ell\approx1.4$ and 2.2) pass through an arrested phase with $\eta>1$, as does their non-rotating run. This agrees with our finding that $\ell\le1.8$ changes the jet-phase accretion rates, powers and efficiencies by less than 5\% (Section~\ref{sec:r_ell}). In both sets of simulations the hole itself spins up the inflow: in three dimensions frame dragging and magnetic torques bring the gas near the horizon to about half the Keplerian rotation \citep{Ressler:2021jjr}, and in our runs the angular-momentum flux at the hole is dominated by the field ($|\Ldot|/\Mdot\approx7$ for every $\ell$). \citet{Galishnikova:2024nsk} also find that their results do not depend on $\beta_0$ once $\beta_0\gtrsim10$; in our runs the critical flux does not change with $\beta_0$ either (1077--1202 for $\beta_0=1$--100), and the field strength sets only the time to reach it.

\paragraph*{What carries over to three dimensions.} We expect three results to hold in three dimensions: the jet power, $(0.75$--$0.9)\,\PBZ$ for the instantaneous horizon flux and spin, with no jet from a non-rotating hole; the efficiencies at the three-dimensional flux, $\eta\approx0.3$, 1.2--1.3 and 1.75 for $a=0.5$, 0.9 and 0.99; and, as long as the supply stays coherent, a rate of flux accumulation set by the supply field and nearly independent of the spin. The flux above $\phi\approx15$, the efficiencies above these values, the complete eruption and the evacuated magnetosphere are properties of the axisymmetric problem. A three-dimensional MUCUR run of P1 is the direct test.


\section{Conclusions}\label{sec:conclusions}
We have presented the meridional-plane code of the MUCUR family of GRMHD codes, verified it in the plane in which it is used, and applied it to jets from Kerr black holes fed by magnetized gas through an equatorial window. Our main conclusions are the following.

\paragraph*{The code.} (i)~Split-monopole magnetospheres reach 0.94--0.98 of the Blandford--Znajek power for $a=0.5$--0.99, constant in radius and continuous through the horizon, and the measured spin dependence requires the high-spin correction of \citet{Tchekhovskoy:2009ba}. (ii)~Michel accretion converges at second order near the horizon ($p=1.96$ and 2.15), with no help from floors, and Bondi inflow onto a Kerr hole conserves mass to 0.3\% and energy per unit mass to $2\times10^{-5}$. (iii)~In conducting Wald magnetospheres the hole extracts energy at 0.85--0.95 of the BZ rate for $a=0.9$ and 0.99, and at 0.69--0.81 for the weakly magnetized $a=0.5$ case, and the horizon flux at $a=0.99$ keeps 81\% of its value at $a=0$, against 14\% in vacuum: there is no Meissner effect. (iv)~Over $500\le t\le2000\,M$, magnetized tori reproduce the energy accreted per unit mass of \citet{McKinney:2004ka} to 3\% and the angular momentum to about 5\%, except at $a=0.9375$, where the angular momentum is 18\% higher; at late times the spin-up parameter changes sign between $a=0.9$ and 0.9375, as in their runs. (v)~With adaptive mesh refinement the accretion rate and horizon flux of the fiducial jet run change by less than 3\%.

\paragraph*{Jets from equatorially fed black holes.} (i)~The inflow drags the vertical field of the supply onto the hole. The horizon flux grows almost linearly, at a rate set by the supply field (roughly $\propto\beta_0^{-0.30}$) and nearly independent of the spin. (ii)~The spin decides whether this flux makes a jet. Every spinning hole launches jets whose power at $30\,M$ is 0.64--0.92 of $\PBZ$ for the instantaneous horizon flux, so the power scales as $\PhiH^2\OmH^2f(\OmH)$; a non-rotating hole with the same flux launches none. The efficiencies are $\eta_6=0.54$, 1.33 and 2.05 for $a=0.5$, 0.9 and 0.99, and 90--98\% of the power reaches $30\,M$. (iii)~In axisymmetry the flux grows beyond the saturation value of three-dimensional MADs, to $\phi_{\rm BH}\approx20$, until a magnetic eruption expels the gas near the hole and leaves an evacuated magnetosphere. The eruption occurs at a critical horizon flux (2007, 1751, 1202 and 1118 for $a=0$, 0.5, 0.9 and 0.99), which does not depend systematically on the field strength of the supply (1077--1202 for $\beta_0=1$--100); the field strength sets only the time to reach it, which changes by a factor of five. (iv)~A wider supply delivers a smaller fraction of its gas to the hole (66, 31 and 13\% for half-widths of $22.5^\circ$, $45^\circ$ and the whole sphere), so its efficiency is higher (1.33, 1.78 and 2.28) and its flux grows more slowly, while the conversion of flux into jet power is unchanged. (v)~A supply with $\ell\le1.8$ (up to 72\% of the angular momentum of the innermost stable orbit) changes the jet-phase accretion rates, powers and efficiencies by less than 5\%. With $\ell=2.3$ ($92\%$ of $\ell_{\rm ISCO}$) the gas collects in a ring at 10--$30\,M$, supported partly by its rotation and mainly by gas pressure: the first jet phase ends at 60\% of the critical flux, and a burst of accretion restores the flux and drives a second jet phase.

These results separate the roles of the hole and of its supply: the supply sets how much flux reaches the horizon and when, and the horizon flux and the spin set the jet power. Because axisymmetry suppresses the interchange modes through which flux escapes in three dimensions, the fluxes of the jet phases exceed the three-dimensional saturation value and the efficiencies are upper limits; rescaled to that flux they become 0.28, 1.19--1.29 and 1.75 for $a=0.5$, 0.9 and 0.99, within 25\% of three-dimensional MADs (Section~\ref{sec:r_3d}). The complete eruption is a property of the axisymmetric problem. The three-dimensional MUCUR code shares the metric module and the cell-level physics tested here, so the meridional results serve as reference solutions for three-dimensional runs of the same set-ups. The common metric interface will also allow the same problem to be posed for the non-Kerr space-times that the code supports.

\section*{Data Availability}
The data underlying this article will be shared on reasonable request to the corresponding author. The MUCUR codes (meridional, equatorial, three-dimensional and adaptive-mesh) are described on the author's web page, \url{https://orhandonmez.com/}, and are available from the author on request.

\begin{acknowledgments}
All numerical simulations were performed using the Phoenix High Performance Computing facility at the American University of the Middle East (AUM), Kuwait. This research was funded by the National Natural Science Foundation of China (NSFC) under Grant No. U2541210 and 12505238.
\end{acknowledgments}

\appendix

\section{Metric derivatives in Kerr--Schild coordinates}\label{app:metric}

The source terms~(\ref{eq:Ssj})--(\ref{eq:Stau}) require the $r$- and $\theta$-derivatives of the metric~(\ref{eq:ks}). With $s=\sin\theta$, $c=\cos\theta$, $\partial_r\Sigma=2r$, $\partial_\theta\Sigma=-2a^2sc$ and
\begin{equation}
\partial_r z=\frac{2}{\Sigma}-\frac{4r^2}{\Sigma^2},\qquad
\partial_\theta z=\frac{4ra^2sc}{\Sigma^2},
\end{equation}
the non-vanishing derivatives are
\begin{align}
\partial_k g_{tt}&=\partial_k z, & \partial_k g_{tr}&=\partial_k z,\nonumber\\
\partial_k g_{rr}&=\partial_k z, & \partial_k g_{\theta\theta}&=\partial_k\Sigma,\nonumber\\
\partial_r g_{t\phi}&=-as^2\,\partial_r z, & \partial_r g_{r\phi}&=-as^2\,\partial_r z,
\end{align}
\begin{align}
\partial_\theta g_{t\phi}&=-a\left(s^2\partial_\theta z+2scz\right),\nonumber\\
\partial_\theta g_{r\phi}&=-a\left[s^2\partial_\theta z+2sc(1+z)\right],
\end{align}
where $k\in\{r,\theta\}$, and
\begin{align}
\partial_r g_{\phi\phi}&=s^2\left(2r+a^2s^2\partial_r z\right),\nonumber\\
\partial_\theta g_{\phi\phi}&=2sc\left(r^2+a^2+2a^2zs^2\right)\nonumber\\
&\quad+a^2s^4\partial_\theta z .
\end{align}
The derivatives of the lapse follow from $\partial_k\alpha=-\tfrac{1}{2}(1+z)^{-3/2}\partial_k z$. In the code these closed forms agree with centered finite differences of the metric to $2\times10^{-10}$.

\section{Adaptive mesh refinement}
\label{app:amr}

All runs in the main text use a uniform grid. The adaptive-mesh version of the meridional code uses adaptive mesh refinement (AMR) through the block-structured \textsc{paramesh} library \citep{MacNeice:2000}. Here we describe how the scheme of Section~\ref{sec:numerics} carries over to a refined grid, and we repeat the fiducial run P1 with AMR.

\paragraph*{Method.} The grid is built from blocks of $32\times32$ cells with two guard cells. A refined block is split into four, with half the cell size in $r$ and $\theta$, and neighboring blocks differ by at most one level. At faces between levels, the coarse fluxes of $D$, $S_i$, $\tau$ and $\tilde B^\phi$ are replaced by the sum of the fine-face fluxes \citep{Berger:1989}, so these quantities are conserved to round-off. All blocks advance with the same global time step, with no subcycling.

The poloidal field is stored as the vector potential $A_\phi$ at the cell corners, and $\tilde B^r$, $\tilde B^\theta$ are its discrete curl. On a uniform grid this is exactly the flux-CT scheme of Section~\ref{sec:ct}, since the corner EMF is $\partial_t A_\phi$. On a refined grid each corner has a single owner, so the composite field is divergence free and the flux through a coarse face equals the sum through its two fine faces. When blocks are derefined, the coarse corners take the fine values (injection). When blocks are refined, the new corners are filled by cubic interpolation with weights $(-1,9,9,-1)/16$, continued evenly across the axis. A bilinear interpolation, which we used first, turns the field into a staircase. In the polar regions, where $\beta\ll1$, the resulting pressure ripples triggered refinement after refinement, until every block was at the finest level.

Blocks are marked for refinement with the estimator of \citet{Lohner:1987}, a normalized second difference applied separately in $r$ and $\theta$ to $\rho$, to the total pressure $p+B^2/2$ and to $B^2$. A block is refined if the estimator exceeds $0.8$ anywhere in it, and derefined if it stays below $0.2$ everywhere (noise filter $0.01$). The test is applied every 20 steps. Three rules based on radius are added:

\begin{itemize}
\item blocks within $r<10\,M$ (horizon, ergosphere and jet base) are always at the finest level;
\item the finest level allowed drops by one each time $r$ doubles beyond $20\,M$;
\item no refinement takes place in the absorbing layer, $r\ge90\,M$.
\end{itemize}

\paragraph*{Set-up.} Run P1-AMR uses the physics, boundaries and floors of P1 (Tables~\ref{tab:setup} and \ref{tab:models}). Only the grid changes, and it has four levels. The base level has $512\times64$ cells ($\Delta r=0.193$, $\Delta\theta=2.8^\circ$). The finest level has $4096\times512$ cells ($\Delta r=0.024$, $\Delta\theta=0.35^\circ$). This is 2.7 times finer in $r$ and 2 times finer in $\theta$ than P1 ($1536\times256$). With the same $r_{\min}$, P1-AMR has $N_{\rm in}=18$, against 7 in P1. Both runs were compared up to $t=250\,M$.

\begin{figure*}
\centering
\includegraphics[width=\textwidth]{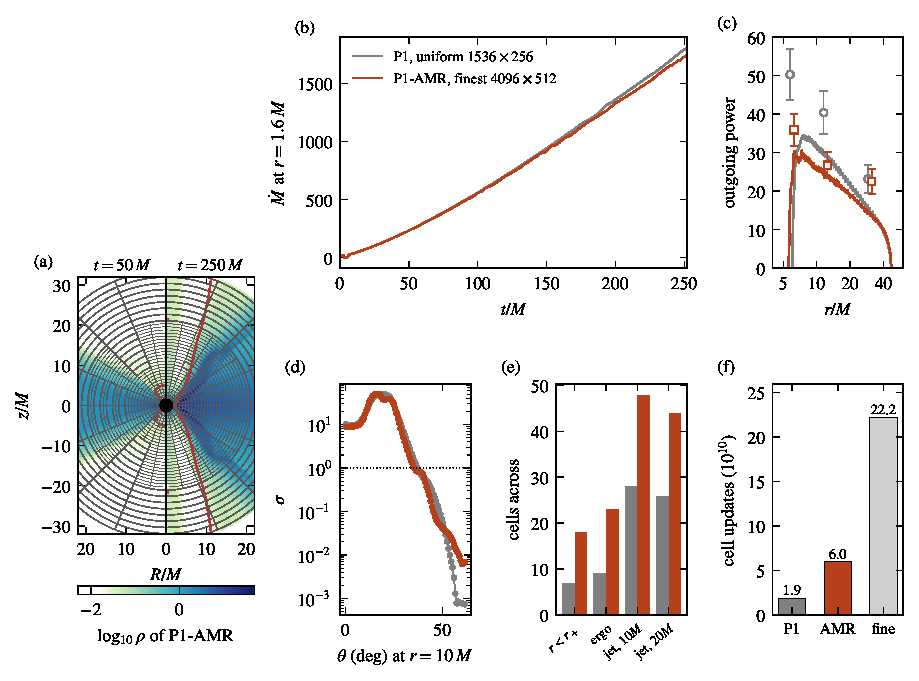}
\caption{Run P1 on a uniform $1536\times256$ grid (gray) and with AMR, four levels from $512\times64$ to $4096\times512$ cells (orange). (a)~Density $\log_{10}\rho$ of P1-AMR at $t=50\,M$ (mirrored, $R<0$) and $t=250\,M$ ($R>0$), with the leaf blocks drawn in gray (thin: finest level, thick: next level; the coarser levels lie at $r>41\,M$, outside the panel) and the $\sigma=1$ surface in red; black disk: horizon. (b)~Accretion rate at $r=1.6\,M$. (c)~Lines: jet power at $t=250\,M$, $2\pi\int(-\sqrt{-g}\,T^r{}_t-\sqrt{-g}\,\rho u^r)\,d\theta$ over the outflow with $\sigma>1$ and $u^r>0$, against radius. Symbols: net outgoing energy flux $\dot M-\dot E$ through the sphere at $r=6$, 12 and $30\,M$, averaged over $200\le t\le250\,M$; the bars are the standard deviations in time (circles: P1, squares: P1-AMR; shifted slightly in $r$ for clarity). (d)~$\sigma$ across the jet at $r=10\,M$, $t=250\,M$; the markers are the cells of the output images (the AMR image is written one level below the finest). (e)~Number of cells between $r_{\min}$ and $r_+$, across the ergosphere on the equator ($r_+<r<2\,M$), and across the $\sigma>1$ outflow at $r=10$ and $20\,M$. For P1-AMR the outflow width is measured on the output image and divided by the finest $\Delta\theta$. (f)~Cell updates to $t=250\,M$ for P1, P1-AMR and a uniform $4096\times512$ grid (``fine'') advanced with the AMR time steps.}
\label{fig:amr}
\end{figure*}

\paragraph*{Results.}
\begin{itemize}
\item \emph{The grid adapts and stays stable.} All four levels are present throughout. The grid changed 737 times, and the number of leaf blocks grew from 458 to 575. At $t=50\,M$, before the jet forms, the finest level fills $r<10\,M$ and 63\% of the area in $10<r<20\,M$ (Figure~\ref{fig:amr}a, left). Once the jet has formed, it covers 98\% of $10<r<20\,M$ (right).
\item \emph{Accretion is unchanged.} After $t=20\,M$ the two accretion histories differ by less than 4\% at every output, with a mean difference of $-1.5$\% (Figure~\ref{fig:amr}b). Averaged over $200\le t\le250\,M$:
\begin{itemize}
\item $\dot M$ at $r=1.6\,M$ differs by 3\% (1526 vs 1569);
\item $\eta$ is 0.044 vs 0.049;
\item at $t=250\,M$, $\Phi_H$ differs by 0.7\% (148.7 vs 147.6), so that $\phi_{\rm BH}$ is 3.58 vs 3.49.
\end{itemize}
\item \emph{The jet is better resolved, and slightly narrower and weaker.} With AMR there are 48 cells across the $\sigma>1$ outflow at $r=10\,M$ (28 in P1) and 44 at $20\,M$ (26 in P1), and 2.6 times more cells inside the horizon and across the ergosphere (Figure~\ref{fig:amr}e). The $\sigma(\theta)$ profile has the same shape and the same peak in both runs (Figure~\ref{fig:amr}d), but its outer edge moves towards the axis: at $r=10\,M$ the outflow spans $18.6^\circ$--$34.8^\circ$ with AMR and $17.9^\circ$--$36.9^\circ$ in P1, so it is about 15\% narrower. The jet power follows (Figure~\ref{fig:amr}c, lines). At $t=250\,M$, P1-AMR gives 18\% less at $r=10\,M$ and 12--16\% less at $20\,M$ (shell average and point value). At $40\,M$, where the two grids have nearly the same cell size, the powers agree to 3\%.
\item \emph{The difference is systematic, not a snapshot effect.} The net outgoing energy flux through the whole sphere, $\dot M-\dot E$, averaged over $200\le t\le250\,M$ is lower with AMR by 29\% at $r=6\,M$ ($35.9\pm4.2$ vs $50.3\pm6.7$) and by 34\% at $12\,M$ ($26.8$ vs $40.4$), where the errors are the standard deviations in time (Figure~\ref{fig:amr}c, symbols). These differences are 2--3 times larger than the scatter. At $30\,M$ the two runs agree to 3\% ($22.5$ vs $23.2$). We read the 20--35\% difference near the jet base as the resolution uncertainty of the jet power, and of $\eta$, in P1.
\item \emph{Constraint and robustness.} $\nabla\cdot B$ stays at round-off ($\lesssim2\times10^{-14}$) through every change of the grid. There were no failures of the primitive recovery. In $r<2\,M$ the floors add 1.7\% (P1) and 2.0\% (P1-AMR) of $\dot M$, and in $2<r<10\,M$ about 0.4\% in both runs. Beyond $10\,M$ the floors act more often with AMR: the entropy floor is applied about seven times as often, and the energy it adds there (rest mass excluded) rises from 1.8 at $t=50\,M$ to $\simeq15$ per unit time over $200\le t\le250\,M$, against 0.3 in P1. This is comparable to the jet power at $40\,M$, so the agreement there should be taken as approximate. The floor settings are the same in both runs, so the extra activity comes from the grid.
\item \emph{Cost.} To $t=250\,M$ the AMR run needed $6.0\times10^{10}$ cell updates. This is 3.2 times the cost of P1 ($1.9\times10^{10}$) and 27\% of a uniform $4096\times512$ grid ($2.2\times10^{11}$), since on average only 549 of the 2048 blocks of the finest grid are needed (Figure~\ref{fig:amr}f).
\end{itemize}

\paragraph*{Limitations.} The comparison covers one model up to $t=250\,M$. The costs are counted in cell updates and do not include the overhead of regridding and guard cells. Beyond $r\simeq40\,M$ the AMR grid is, by construction, no finer than P1, and there the floors add more energy with AMR than in P1. For these reasons the science runs in this paper use uniform grids, and we quote a 20--35\% resolution uncertainty on the jet power and $\eta$ of the P runs near the jet base. Long AMR runs of the full model set are left for future work.

\bibliographystyle{aasjournalv7}
\bibliography{references}

\end{document}